\documentclass[12pt,a4paper]{article}

\usepackage[flushleft]{threeparttable}

\usepackage{setspace}
\usepackage[a4paper,hmargin=2.5cm,textheight=664pt]{geometry}
\usepackage[utf8]{inputenc}
\usepackage[T1]{fontenc}
\usepackage{lmodern}
\usepackage{amsmath,amssymb,amsthm,bm}
\newcommand{\WOV}{\text{\normalfont WOV}}
\newcommand{\VAPPI}{\text{\normalfont VA-PPI}}
\usepackage{booktabs}
\usepackage{graphicx}
\usepackage{longtable}
\usepackage{algorithm}
\usepackage{algpseudocode}

\usepackage{etoc}
\usepackage[authoryear,round]{natbib}

\usepackage[colorlinks=true,allcolors=blue]{hyperref}

\newcommand{\Prb}{\mathbb{P}}
\newcommand{\R}{\mathbb{R}}

\theoremstyle{plain}
\newtheorem{assumption}{Assumption}
\newtheorem{theorem}{Theorem}
\newtheorem{lemma}{Lemma}
\newtheorem{corollary}{Corollary}
\newtheorem{proposition}{Proposition}
\newtheorem{definition}{Definition}
\theoremstyle{remark}
\newtheorem{remark}{Remark}

\theoremstyle{plain}
\input{math_commands}

\def\spacingset#1{\renewcommand{\baselinestretch}{#1}\small\normalsize} \spacingset{1}

\makeatletter
\newcommand{\itemlabel}[2]{\item[#1]\protected@edef\@currentlabel{#1}\label{#2}}
\makeatother

\usepackage{pifont}
\newcommand{\cmark}{\ding{51}}
\newcommand{\xmark}{\textcolor{red}{\ding{55}}}

\makeatletter
\g@addto@macro\normalsize{%
  \setlength\abovedisplayskip{4pt plus 2pt minus 2pt}%
  \setlength\belowdisplayskip{4pt plus 2pt minus 2pt}%
  \setlength\abovedisplayshortskip{0pt plus 2pt}%
  \setlength\belowdisplayshortskip{2pt plus 2pt minus 1pt}}
\renewcommand\paragraph{\@startsection{paragraph}{4}{\z@}{1.5ex \@plus .5ex \@minus .2ex}{-1em}{\normalfont\normalsize\bfseries}}
\makeatother
\begin{document}
\etocdepthtag.toc{mtmain}

\title{\bf Longitudinal Prediction-Powered Inference}
\author{
  Kexin Li, Xingran Chen, and Zhenke Wu\thanks{Address for correspondence: \href{mailto:zhenkewu@umich.edu}{\texttt{zhenkewu@umich.edu}}.}\\
  Department of Biostatistics, University of Michigan
}
\date{}
\maketitle

\bigskip

\begin{abstract}

Machine learning models trained on external data increasingly impute intermittently missing longitudinal outcomes. Treating predictions of unknown quality as observed outcomes can invalidate inference. Existing prediction-based methods, designed to gain precision from predictions while preserving validity, treat visits or subjects as units of analysis: the first ignores within-subject dependence and history-dependent missingness; the second relies on complete trajectories. We turn this dichotomy into a spectrum. Under sequential missingness at random, we exploit visit-set additivity in general Z-estimation, keeping subjects as independent units but weighting data and using predictions on visit sets. At one end, single-visit analysis, when feasible, uses every observed outcome; at the other, whole-trajectory analysis recovers existing subject-level methods. We show that weights formed from products of per-visit observation probabilities along the realized history recover full-data expectations, so incomplete trajectories contribute. Prediction contrasts, centered for any prediction quality, augment a prediction-free base estimator. The resulting estimator is asymptotically normal and, with optimal augmentation, never less efficient than the base estimator. We provide its augmented inverse-probability-weighted representation and a doubly robust extension. Simulations show near-nominal coverage and shorter intervals with better predictions and finer visit sets. An application examines depressive symptom changes in US first-year physicians.
\end{abstract}


\vfill

\newpage
\spacingset{1.2}
\setlength{\abovedisplayshortskip}{2pt plus 2pt}
\setlength{\belowdisplayshortskip}{6pt plus 2pt minus 2pt}

\section{Introduction}
\label{sec:intro}

Longitudinal studies measure outcomes repeatedly on the same subjects to learn how the outcomes change over time and what modifies that change, usually through the parameters of a model fitted by solving estimating equations, as in marginal mean regression, quantile regression, or likelihood or pseudo-likelihood-based regression. However, outcomes are often missing intermittently: a subject may miss a scheduled assessment and return at a later visit, leaving many incomplete outcome trajectories. Indeed, many outcomes are costly, burdensome, or invasive to measure.
Modern machine learning models increasingly predict such outcomes at every visit from inexpensive inputs recorded whether or not the outcome is missing, such as wearable-sensor summaries, routine laboratory tests, images or text. A natural and practically appealing use of these predictions is to supplement outcome collection. The models are trained on external data:  earlier cohorts of a similar population with a standardized study protocol, as in our application where a machine learning model trained on the 2021-2023 cohorts of the Intern Health Study (IHS) predicts depressive symptoms in the 2024 cohort (Section~\ref{sec:real-data}); other sites, health systems, or biobanks. Alternatively, the prediction models can be ported from public model repositories, such as foundation models of wearable biosignals \citep[e.g.,][]{abbas2024iclr}. In ecological momentary assessments frequently used in behavioral science and psychology, models from earlier studies predict unanswered reports of stress \citep{hovsepian2015cstress}, drinking \citep{bae2018mobile}, and suicidal thoughts \citep{czyz2023ecological} from passively sensed data and earlier responses, with widely varying accuracy.

Common to these settings, the predictions are available at every visit, but their quality in the analytic population is unknown, because its composition, care setting, or measurement protocol may differ from those of the training data \citep[e.g.,][]{wong2021external}.  Treating the predictions as observed outcomes carries their errors into the estimates and inferential conclusions \citep{wang2020methods}, and the resulting bias does not diminish as the sample size of the local data increases. Ignoring the predictions preserves validity but forgoes potential precision that could otherwise be gained only by recruiting more subjects or measuring outcomes more often. As predictions become abundant and cheap, the first failure threatens the validity of conclusions from longitudinal studies, and the second risks wasting potential information in the predictions.

\paragraph{Related literature.}
Without external outcome predictions, classical approaches to missing-data inference model the outcome distribution, the observation process, or both.
Likelihood-based methods and multiple imputation (MI) use partially observed trajectories, and, under missingness at random (MAR), need not model the observation process, but their validity rests on a correctly specified outcome model \citep{rubin1976inference, rubin1987multiple, schafer1997}; multiple imputation by chained equations (MICE) further requires imputation models compatible with the analysis model \citep{van2011mice}. Inverse-probability weighting (IPW) methods instead model the observation process, and augmented IPW (AIPW) adds a mean-zero term that can reduce the variance and, when built from an outcome model, makes the estimator doubly robust \citep{robins1994estimation, bang2005, tsiatis2006semiparametric}.
For longitudinal mean regression, \citet{robins1995analysis} developed weighted estimating equations for dropout, with an extension to intermittent missingness through pattern-specific augmentation under a restriction stronger than MAR; \citet{sun2018inverse} weighted by probabilities of nonmonotone missingness patterns; \citet{liu2022} studied weighted generalized estimating equations with nonmonotone missing responses and covariates; and \citet{lin2004} weighted each observed outcome by the inverse intensity of a history-dependent visit process. None of these methods uses external predictions.

In cross-sectional settings, prediction-based inference uses predictions to improve precision while preserving validity \citep[e.g.,][]{wang2020methods,motwani2023valid}.
Prediction-powered inference (PPI) corrects predictions on the unlabeled data, the analogue of missing outcomes, with a rectifier estimated from the labeled subset to correct the prediction errors  \citep{angelopoulos2023ppi}, and later work improves its efficiency drawing connections to the classical statistical literature \citep{angelopoulos2023ppipp,miao2023assumption,ji2025predictions,gronsbell2024another}.
Equivalently, the PPI estimator can be viewed as augmenting the labeled-data base estimator with the difference between prediction-based estimates on the unlabeled and the labeled data \citep{chen2025}.
This difference converges to zero whatever the quality of the predictions and is correlated with the labeled-data estimator, so it can reduce the variance without changing the inferential target.
Imputation-powered inference (IPI) and the Restricted ANOVA hierarchY (RAY) extend this idea to blockwise or nonmonotone missingness, primarily under MCAR \citep{zhao2025ipi,xu2025ray}. None of these methods accounts for missingness that depends on the observed variables.
\citet{kluger2025prediction} allow nonuniform sampling with probabilities known by design.
Under MAR and general missingness patterns, pattern-stratified PPI \citep[PS-PPI,][]{chen2025} uses the complete cases as the labeled sample: weighted by the inverse probability of being complete, they give a weighted complete-case (WCC) base estimator, which is augmented with one contrast per missingness pattern that compares the complete cases, masked to mimic the pattern and filled in with predictions, with the subjects who have that missingness pattern. Incomplete trajectories thus contribute only through the augmentation.

Applied to longitudinal data, existing methods sit at one of two poles. Treating visits as independent units uses every observed outcome but ignores within-subject dependence and history-dependent missingness. Treating subjects as units, as PS-PPI does, accounts for both, but only complete trajectories enter the base estimator, which becomes unstable or undefined if they are few or nonexistent. Incomplete trajectories, often most of the data, contribute only through the augmentation terms whose number grows with the number of missingness patterns, up to $2^T-1$ for $T$ visits, leading to further numerical instability and interval undercoverage (Section~\ref{sec:sim1}). The central question is therefore how to use predictions of unknown quality for valid and more precise inference that uses partially observed trajectories and accounts for history-dependent missingness and within-subject dependence.

\paragraph{Our approach.}

Our inferential target is the parameter that the analyst's estimating equation would estimate had every outcome been observed. We bridge the two poles by exploiting the visit-set additive structure of the estimating function: subjects remain the independent units, while the estimating function is decomposed, weighted, and augmented over sets of visits.
Specifically, our approach has three ingredients. 1) Decomposition: many estimating functions are  sums of terms that each involves a few visits, such as single visits for working-independence generalized estimating equations and pairs of visits for within-subject covariances, a property we call visit-set additivity; 2) Weighting: each term is evaluated on the subjects observed at its visits and weighted by the inverse of a product of per-visit observation probabilities along each subject's realized history. This product is not the probability of observing the visit set, yet weighting by its inverse preserves expectations under the full-data distribution, which gives the weighted observed visit-set (WOV) base estimator; for singleton visit sets and marginal mean models, it is the discrete-time counterpart of the inverse-intensity weighting of \citet{lin2004};
3) Augmentation: each term is also recomputed with some observed outcomes masked and replaced by predictions formed as for outcomes that are actually missing. Weighted versions computed on subjects with observed and with missing outcomes at the masked visits estimate the same quantity, so their contrast converges to zero for predictions of any quality.
Adding the contrasts to the WOV base estimator with estimated coefficient matrices gives the proposed visit-set additive PPI (VA-PPI).
The decomposition places VA-PPI between the two poles: finer visit sets use more of the observed outcomes, the number of contrasts depends on the sizes of the visit sets rather than on the number of visits, and with the whole trajectory as the only visit set VA-PPI includes PS-PPI as a special case (Section~\ref{sec:combined}).

\paragraph{Scope.} Each ingredient in the proposed framework requires one condition with practical relevance. First, the decomposition requires the target defined by an estimating function, including marginal mean regression, quantile regression, transition models, pairwise composite likelihoods, and robust slope estimators (see Section~\ref{sec:examples}).
Second, the weighting requires sequential MAR  (Assumption~\ref{def:seq_mar}): whether an outcome is observed at a visit may depend on current and earlier covariates, earlier observed outcomes, and earlier response indicators, but not on unobserved values or on current and future outcomes. This is narrower than MAR, but \citet{robins1997non} argue that plausible mechanisms generating nonmonotone MAR data are sequential, in which each decision to observe depends only on what has already been observed.
Third, the augmentation requires only that the predictions be computed by an externally trained, possibly proprietary model applied to information in the local analytic data with a mild condition on prediction inputs (Assumption~\ref{assump:prediction-inputs}); no condition is imposed on their accuracy.
We also assume a common visit schedule and fully observed covariates; Section~\ref{sec:discussion} discusses relaxing these assumptions.

\paragraph{Main contributions.}
Methodologically, VA-PPI provides prediction-based inference for general Z-estimation with longitudinal data that uses partially observed trajectories and allows history-dependent missingness.
Theoretically, we show that the products of per-visit observation probabilities along the realized history give unbiased weights for any visit set (Lemma~\ref{lem:ipw}), and that the masked contrasts are centered for predictions of any quality (Lemma~\ref{lem:centered-contrasts}). As the main result, we establish consistency and asymptotic normality and derive the asymptotic variance that accounts for estimated observation probabilities (Theorem~\ref{thm:vappi}), and derive the optimal linear augmentation, under which predictions cannot increase asymptotic variance relative to the prediction-free WOV base estimator (Corollary~\ref{cor:optimalW}).
We also characterize VA-PPI as an AIPW estimator that is optimal within an explicit class (Proposition~\ref{prop:aipw}) and develop a doubly robust extension (Theorem~\ref{thm:dr-vappi}).
Empirically, we evaluate VA-PPI with different choices of visit sets and show clear advantages by comparing it with alternative methods in simulations.
We demonstrate the framework with an application to depressive-symptom changes among first-year resident physicians in the United States, showing approximately $33$--$52\%$ shorter confidence intervals across sex and specialty groups than a weighted analysis using only complete outcome trajectories, $14$--$24\%$ shorter than those of MICE, $2$--$16\%$ shorter than those of whole-trajectory VA-PPI, and $3$--$7\%$ shorter than those of the WOV estimator.
Table~\ref{tab:method-comparison} compares VA-PPI with existing methods.
\begin{table}[!htbp]
\centering
\begin{threeparttable}
  \caption{Comparison of VA-PPI with existing methods.
  }
  \label{tab:method-comparison}
  \footnotesize
  \setlength{\tabcolsep}{4pt}
  \begin{tabular}{@{}lcccc@{}}
  \toprule
  & \multicolumn{2}{c}{Missingness} & & \\
  \cmidrule(lr){2-3}
  Method &
  Assumption &
  Intermittent &
  \makecell{External\\Predictions} &
  \makecell{Partial\\trajectories}\\
  \midrule
  \makecell[l]{PPI, PPI++, PSPA \\
\citep{angelopoulos2023ppi,angelopoulos2023ppipp, miao2023assumption}} & \textcolor{red}{MCAR} & \xmark & \cmark & \xmark\\\addlinespace
  \makecell[l]{IPI, RAY\\\citep{zhao2025ipi,xu2025ray}} & \textcolor{red}{MCAR} & \cmark & \cmark & \xmark\\\addlinespace
  \addlinespace
  WCC \citep{sun2018inverse} & MAR & \cmark & \xmark & \xmark\\
  IPW-GEE\tnote{*}~\citep{robins1995analysis} & Sequential MAR & \textcolor{red}{Dropout}\tnote{$\ddagger$} & \xmark & \cmark\\\addlinespace
  IIW\tnote{*}~\citep{lin2004} & \makecell{Sequential\\ ignorability\tnote{$\dagger$}} & \cmark & \xmark & \cmark\\\addlinespace
  MI \citep{rubin1987multiple} & MAR & \cmark & \xmark &
  \cmark\\
  \addlinespace
  PS-PPI \citep{chen2025} & MAR & \cmark & \cmark & \xmark\\
  \textbf{VA-PPI (proposed)} & Sequential MAR & \cmark & \cmark & \cmark\\
  \bottomrule
  \end{tabular}
  \begin{tablenotes}
    \scriptsize
    \item
    \textcolor{red}{Red} entries indicate more restrictive assumptions or scenarios.
    \item[*] Applies to marginal mean models only, not to general Z-estimation.
    \item[$\dagger$] The response indicator at each visit is independent of the current outcome given the observed history; this is implied by sequential MAR but does not imply MAR, and it identifies the outcome distribution at each visit but not the dependence across visits.
    \item[$\ddagger$] Intermittent missingness is handled by truncating each trajectory at the first missed visit, with later visits entering only through an augmentation term.
  \end{tablenotes}
\end{threeparttable}
\end{table}

\paragraph{Paper organization.} Section~\ref{sec:setup} introduces the notation and problem setup.
Section~\ref{sec:va-ppi} introduces the VA-PPI framework.
Section~\ref{sec:variance} develops its asymptotic theory.
Sections~\ref{sec:simulations} and \ref{sec:real-data} report simulation studies and an analysis of the Intern Health Study data.
Section~\ref{sec:discussion} concludes the paper by discussing limitations and future directions.

\section{Notation and Problem Setup}
\label{sec:setup}

Let $\bY_i=(Y_{i1},\ldots,Y_{iT})^\top$ denote the outcome trajectory subject to missingness, and $\Xb_i=\{\bX_{it}=(X_{it}^{(1)},\ldots,X_{it}^{(\kappa)})^\top\}_{t=1}^T$ the collection of $\kappa$ variables fully observed at common scheduled visits $t\in\mathcal T=\{1,\ldots,T\}$ for independent subjects $i=1, \ldots, n$.

\paragraph{Inferential target.}
Let $P_0$ be the true distribution of $(\bY_i,\Xb_i)$ and $\Psi_i(\theta)=\Psi(\bY_i,\Xb_i;\theta)\in\R^d$ a pre-specified full-data estimating function.
We assume the target $\theta_0\in\R^d$ is the unique solution of the \emph{target estimating equation} $\EE\{\Psi_i(\theta)\}=0$, where ``$\EE$'' denotes expectation under $P_0$.
With full data, the Z-estimator $\widehat\theta_{\mathrm{full}}$ solving $\sum_{i=1}^n\Psi_i(\theta)=0$ is consistent and asymptotically normal under standard regularity conditions \citep[Theorems~5.9 and~5.21]{van2000asymptotic}.
See Supplementary Assumptions~\ref{supp-ass:identification} and \ref{supp-ass:regularity} for the regularity conditions  and their extension to estimated nuisance parameters in Supplementary Lemma~\ref{supp-lem:z-estimation-nuisance}. Supplementary Corollary~\ref{supp-cor:full-data} provides the asymptotic variance of $\widehat\theta_{\mathrm{full}}$.

\paragraph{Observation process.}
Let $\bR_i=(R_{i1},\ldots,R_{iT})^\top\in\{0,1\}^T$, where $R_{it}=\II(Y_{it}\text{ is observed})$ is the response indicator at visit $t$ for subject $i$, and let $\mathcal H_{it}^{\mathrm{obs}}=\bigl\{\{\bX_{is}\}_{s\leq t}, \{R_{is}, R_{is}Y_{is}\}_{s \leq t-1}\bigr\}$ be the observed history at visit $t$ which collects the covariates up to and including visit $t$ and earlier response indicators and observed outcomes.
We partition the visits as $\mathcal{T}=\mathcal{T}_1\sqcup \mathcal{T}_\ast$ where $\mathcal T_1$ is the set of structurally observed visits with $R_{it}=1$ almost surely, and $\mathcal T_*$ is the set of visits with outcome possibly missing. For example, $\mathcal{T}_1=\{1\}$ if the baseline is always measured by design, and outcomes at the visits $\cT_\ast$ may be missing. We make the following assumption on the observation process.

\begin{assumption}[Sequential MAR and positivity]\label{def:seq_mar}
For every $t\in\mathcal T$, the probability of observing $Y_{it}$ depends only on the observed history $\mathcal H_{it}^{\mathrm{obs}}$, that is,
\[
\Prb(R_{it}=1\mid\bY_i,\Xb_i,R_{i1},\ldots,R_{i,t-1})=\Prb(R_{it}=1\mid\mathcal H_{it}^{\mathrm{obs}})=:p_{it}.
\]
Moreover, $p_{it}=1$ almost surely for $t\in\mathcal T_1$, and there exists a constant $c>0$ such that $c\le p_{it}\le 1-c$ almost surely for every $t\in\mathcal T_*$.
\end{assumption}

For example, an abnormal outcome may prompt an assessment at the next visit, but whether $Y_{it}$ is observed cannot depend on the value of $Y_{it}$ itself, on later outcomes, or on earlier outcomes that were not observed. Assumption~\ref{def:seq_mar} is condition (14) of \citet{robins1995analysis} and implies MAR:
$\Prb(\bR_i=\br \mid \bY_i, \Xb_i) = \prod_{t=1}^T \Prb(R_{it}=r_t \mid \cH^{\mathrm{obs}}_{it})$ for any $\br=(r_1, \ldots, r_T)\in \{0,1\}^T$, a function of the observed variables. Positivity fails by design if, say, subjects must be withdrawn after two consecutive missed visits or subjects with extreme outcomes cannot be assessed; our framework does not cover such cases.

\paragraph{Auxiliary outcome predictions.}
Predictions $\widetilde{\bY}_i=(\widetilde Y_{i1},\ldots,\widetilde Y_{iT})^\top$ are available at all visits, whether or not $Y_{it}$ is observed.
They come from a rule trained on external data and applied to the analytic data, whose inputs must be recorded in both the local and the external datasets.
The information that may enter the predictions used in our construction is specified in Assumption~\ref{assump:prediction-inputs} (Section~\ref{sec:augmentation}); otherwise no condition is imposed, and the predictions may be biased, inaccurate, and black-box.

\section{Proposed Framework}
\label{sec:va-ppi}

This section builds VA-PPI in three steps: a decomposition of the estimating function into visit-set contributions (Section~\ref{sec:ass}), inverse-probability weights that make any fully observed visit set usable (Section~\ref{sec:p_it}), and the prediction-free base estimator $\widehat\theta_{\WOV}$ (Section~\ref{sec:baseline}) improved by prediction-based augmentation (Section~\ref{sec:augmentation}). Proofs are relegated to Supplementary Section~\ref{supp-sec:supp-main-proofs}.

\subsection{Visit-Set Additivity}\label{sec:ass}

Although the full-data estimating function $\Psi_i(\theta)$ cannot be evaluated on an incomplete outcome trajectory, it can often be split into terms that can be evaluated.

\begin{definition}\label{def:visit_additive}
Let $\mathcal I_1,\ldots,\mathcal I_J\subseteq\mathcal T$ be distinct nonempty sets of visits.
The full-data estimating function is \emph{visit-set additive} with respect to $\{\mathcal I_j\}_{j=1}^{J}$, if, for any $\theta$,
\begin{equation}
\Psi_i(\theta)
=\sum_{j=1}^J\psi_{ij}(\theta)+\psi_i^{\mathrm{nv}}(\theta),
\label{eq:visit-additivity}
\end{equation}
where each visit-set contribution $\psi_{ij}(\theta)$ is a fixed function of the outcomes at the visits in $\mathcal I_j$ and of fully observed information, and the non-visit contribution $\psi_i^{\mathrm{nv}}(\theta)$ involves no outcome and can therefore be evaluated for every subject.
We call $\psi_{ij}$ \emph{response-pattern stable}: it is the same whatever the subject's response pattern, so it can be evaluated whenever the outcomes in $\mathcal I_j$ are observed.
\end{definition}

In practice, the visit sets are specified after the inferential target is defined through an estimating function and need not be disjoint or of equal size.
For a visit set $\cI_j=\{t_1<\cdots<t_{c_j}\}$ of size $c_j$, let $\bY_i^{(j)}=(Y_{it_1},\ldots,Y_{it_{c_j}})$ and $\bR_i^{(j)}=(R_{it_1},\ldots,R_{it_{c_j}})$ be the outcomes and response pattern at its visits;  $\psi_{ij}$ can be evaluated using the observed outcomes whenever every entry of $\bR_i^{(j)}$ equals one.

The decomposition sets the position of VA-PPI between the two poles as described in Section~\ref{sec:intro}. The coarsest has the whole trajectory as its only visit set, i.e., $J=1$ and $\cI_1 = \cT$, and is the subject pole. In the finest, no term can be  split further by visit; for many estimating functions, it uses singleton visit sets, $\cI_j = \{t\}, j=1, \ldots, T$, as the visit pole. An intermediate decomposition results when two or more visit sets in \eqref{eq:visit-additivity} are combined.
Section~\ref{sec:aipw} discusses the choice of decomposition, and Section~\ref{sec:sim2} compares the inferential efficiency numerically.

\subsubsection{Examples of visit-set additivity}\label{sec:examples}

We illustrate visit-set additivity with three common decompositions by singletons, by doubletons (pairs of visits), and by the whole trajectory, and call the resulting estimators single-visit, pairwise, and whole-trajectory VA-PPI estimators.

\paragraph{Singleton visit sets.} Single-visit additivity,  with $J=T$ and $\mathcal I_t=\{t\}$ for $t\in\mathcal T$, gives $\Psi_i(\theta)=\sum_{t\in\mathcal T}\psi_{it}(\theta)+\psi_i^{\mathrm{nv}}(\theta)$.
Most marginal regression analyses of longitudinal data take this form under a working independence covariance, as detailed below.

\emph{GEE for marginal mean models.}
With mean vector $\boldsymbol\mu_i(\theta)$, its Jacobian $D_i(\theta)=\partial\boldsymbol\mu_i(\theta)/\partial\theta^\top$, and working covariance matrix $V_i(\theta)$, the full-data GEE decomposes as $\Psi_i^{\mathrm{GEE}}(\theta)=D_i(\theta)^\top V_i(\theta)^{-1}\{\bY_i-\boldsymbol\mu_i(\theta)\}=\sum_{t\in\mathcal T}\boldsymbol a_{it}(\theta)\{Y_{it}-\mu_{it}(\theta)\}$, where $\boldsymbol a_{it}(\theta)=[D_i(\theta)^\top V_i(\theta)^{-1}]_{\cdot,t}$ denotes the $t$-th column of $D_i(\theta)^\top V_i(\theta)^{-1}$.
With missing outcomes, GEE fitted on the observed visits  $\mathcal O_i=\{t:R_{it}=1\}$ uses the corresponding submatrices, i.e., $D_{i,\mathcal O_i}(\theta)^\top V_{i,\mathcal O_i}(\theta)^{-1}$, which with a nondiagonal $V_i(\theta)$ may differ from the $\ba_{it}(\theta)$ coefficients of the observed outcomes $Y_{it}$, $t\in \cO_i$, in the original decomposition. The contribution of visit $t$ is not response-pattern stable (Definition~\ref{def:visit_additive}).
Under working independence,  $V_i(\theta)=\operatorname{diag}\{A_{i1}(\theta),\ldots,A_{iT}(\theta)\}$ with the working variances that depend only on fully observed information, $\psi_{it}(\theta)=\{\partial\mu_{it}(\theta)/\partial\theta\}A_{it}(\theta)^{-1}\{Y_{it}-\mu_{it}(\theta)\}$ is response-pattern stable: it is computable when $Y_{it}$ is observed and identical under full-grid and observed-submatrix inversion. Within-subject dependence enters the inference through a cluster-robust sandwich variance.
Working independence is also the default  choice to avoid a potential bias that a nondiagonal working covariance can induce when earlier outcomes affect later covariates despite correctly specified mean models \citep{pepe1994}. Also see Simulation I in Section~\ref{sec:sim1}.

\emph{Other examples.}
Quantile regression and smooth penalized estimation are also single-visit additive.
A non-visit contribution $\psi_i^{\mathrm{nv}}$ arises when part of the estimating function involves no outcome, such as a fixed penalty on $\theta$ or the estimating equation for the mean of a fully observed covariate estimated jointly with $\theta$; it uses every subject without weighting (Supplementary Section~\ref{supp-sec:supp-examples}).

\paragraph{Doubleton visit sets.}
Some estimating functions are sums of contributions that each involves a pair of visits.
For example, with $T=4$ visits, known visit means $\mu_t$, and a common within-subject covariance $\sigma$ estimated from $\Psi_i(\sigma)=\sum_{1\le t<s\le 4}\{(Y_{it}-\mu_t)(Y_{is}-\mu_s)-\sigma\}$, the six pairs are the visit sets: $\mathcal I_1=\{1,2\}, \mathcal I_2=\{1,3\}, \ldots, \mathcal I_6=\{3,4\}$, with $J=6$ and contribution $\psi_{ij}(\sigma)=(Y_{it}-\mu_t)(Y_{is}-\mu_s)-\sigma$ for $\mathcal I_j=\{t,s\}$.
On a pair, the incomplete response patterns $(1,0)$, $(0,1)$, and $(0,0)$ miss the later visit, the earlier visit, or both. The robust slope estimator of Simulation~II is another example (Section~\ref{sec:sim2}).

\paragraph{Whole trajectory.}
Every estimating function is visit-set additive with the whole trajectory as its only visit set, $J=1$ and $\mathcal I_1=\mathcal T$; a subject then contributes only if its whole trajectory is observed.

Across the above three levels of decomposition, a subject observed at visits 1, 2, and 4 of $T=4$ thus contributes the single-visit terms of $\{1\}$, $\{2\}$, and $\{4\}$, the pairwise terms of $\{1,2\}$, $\{1,4\}$, and $\{2,4\}$, and no whole-trajectory term; finer decompositions therefore use more of the observed outcomes.

\subsection{Observation Process and Inverse-Probability Weights}\label{sec:p_it}

The temporal nature of sequential MAR (Assumption~\ref{def:seq_mar}) motivates per-visit observation models, with weighting needed only at visits $\mathcal T_*$ subject to missingness.

\paragraph{Per-visit observation models.}
For each $t\in\mathcal T_*$, we model $p_{it}=\Prb(R_{it}=1\mid\mathcal H_{it}^{\mathrm{obs}})$ by $p_{it}(\alpha_t)$ with a $q_t$-dimensional parameter $\alpha_t$, whose true value $\alpha_{0t}$ satisfies $p_{it}=p_{it}(\alpha_{0t})$ under correct specification; for $t\in\mathcal T_1$, $p_{it}=1$.
The estimator $\widehat\alpha$ of the stacked parameter vector $\alpha\in\mathbb R^q$, with $q=\sum_{t\in\mathcal T_*}q_t$, solves $\sum_{i=1}^n\mathcal S_i(\alpha)=0$, where $\mathcal S_i(\alpha)$ stacks the visit-specific estimating functions $s_{it}(\alpha_t)\in\mathbb R^{q_t}$, and $\widehat\alpha\xrightarrow{p}\alpha_0$ under standard regularity conditions for Z-estimation.
For a logistic model, $\operatorname{logit}\{p_{it}(\alpha_t)\}=h_{it}^\top\alpha_t$, where $h_{it}\in\mathbb R^{q_t}$ is constructed from $\mathcal H_{it}^{\mathrm{obs}}$ and $s_{it}(\alpha_t)=h_{it}\{R_{it}-p_{it}(\alpha_t)\}$.
Each model is fitted to all subjects, giving $\widehat p_{it}=p_{it}(\widehat\alpha_t)$.

\paragraph{Weight for fully observed visit set.}
The weight of a fully observed visit set $\mathcal I_j$ is
\begin{equation}
w_{ij}^{\mathrm{obs}}=\prod_{t\in\mathcal I_j}\frac{R_{it}}{p_{it}},
\label{eq:set-weights}
\end{equation}
written as $w_{ij}^{\mathrm{obs}}(\alpha)$ when $p_{it} = p_{it}(\alpha_t)$; $p_{it}$ does not depend on $\alpha$ if outcomes are observed by design with known probabilities \citep{garnier2014two}.
The weight is nonzero only when every visit in $\mathcal I_j$ is observed, and it equals one when every visit in $\mathcal I_j$ is structurally observed and is at most $c^{-|\mathcal I_j|}$ by positivity.
Because each $p_{it}$ is evaluated on the realized history, for $t<s$ the product $p_{it}p_{is}$ is not the joint probability $\Prb(R_{it}=R_{is}=1\mid\bY_i,\Xb_i)$ of observing both visits, but the probability of observing both visits with the response indicators $R_{it'}$ at earlier ($t'<t$) and intermediate visits ($t<t'<s$) held at their observed values. Given $(\bY_i, \Xb_i)$ and earlier response indicators, the factor $R_{it}/p_{it}$ of the latest visit of $\cI_j$ has conditional mean one by Assumption~\ref{def:seq_mar}, and every other factor in the weight is fixed by the following conditioning scheme: removing the factors one at a time, from the latest visit backward, proves the following lemma without using the probability of observing the visit set.

\begin{lemma}[Recovery of full-data expectation]\label{lem:ipw}
Under Assumption~\ref{def:seq_mar}, for every visit set $\mathcal I_j$ and $(\bY_i,\Xb_i)$-measurable random vector $\xi_i$ with finite expectation, $\EE\{w_{ij}^{\mathrm{obs}}\xi_i\}=\EE(\xi_i)$.
\end{lemma}

\subsection{The Proposed Estimator \texorpdfstring{$\widehat{\theta}_{\VAPPI}$}{VA-PPI}}
\label{sec:estimator}

\subsubsection{Base estimator \texorpdfstring{$\widehat{\theta}_{\WOV}$}{theta-hat WOV}: weighted observed visit sets}
\label{sec:baseline}

Without predictions, only the terms $\psi_{ij}$ in \eqref{eq:visit-additivity} of fully observed visit sets can be evaluated. More terms can be evaluated with predictions (see Section~\ref{sec:augmentation}). The prediction-free weighted observed visit-set (WOV) estimator harvests as much information as possible from such terms with proper weighting by \eqref{eq:set-weights} to account for selective observation.

The WOV estimator $\widehat{\theta}_{\WOV}$ solves $\sum_{i=1}^n\Psi_i^{\mathrm{WOV}}(\theta,\widehat\alpha)=0$, where
\begin{equation}
\Psi_i^{\mathrm{WOV}}(\theta,\alpha)=\sum_{j=1}^J w_{ij}^{\mathrm{obs}}(\alpha)\,\psi_{ij}(\theta)+\psi_i^{\mathrm{nv}}(\theta),
\label{eq:wov}
\end{equation}
and $\widehat\alpha$ is the observation-model estimator of Section~\ref{sec:p_it}. Under correctly specified observation models, $\widehat\alpha$ is consistent for the true parameter $\alpha_0$, so $\widehat\theta_{\WOV}$ converges to the root of $\EE\{\Psi_i^{\mathrm{WOV}}(\theta,\alpha_0)\}=0$, and the variability of $\widehat\alpha$ enters only the asymptotic variance (Proposition~\ref{prop:wov} below). At $\alpha_0$,
Lemma~\ref{lem:ipw} implies correct recovery of full-data population expectations. For any $\theta$,
\begin{equation}
\EE\{\Psi_i^{\mathrm{WOV}}(\theta,\alpha_0)\}
=
\sum_{j=1}^J\EE\{\psi_{ij}(\theta)\}+\EE\{\psi_i^{\mathrm{nv}}(\theta)\}
=
\EE\{\Psi_i(\theta)\},
\label{eq:wov-recovery}
\end{equation}
which further implies that, at $\alpha_0$, the WOV population equation has the same root $\theta_0$ as the full-data equation, although  each subject contributes only through its  fully observed visit sets. Unless some $\mathcal I_j=\mathcal T$, no complete outcome trajectories are required in $\Psi_i^{\mathrm{WOV}}(\theta,\alpha)$, a practically appealing feature for general Z-estimation.
The WOV estimator uses no predictions and can be used on its own. It is also the base estimator that the proposed VA-PPI will improve upon. For singleton visit sets and marginal mean models, it is the discrete-time counterpart of the inverse-intensity weighting of \citet{lin2004}; the proposed product weights here extend it to larger visit sets and to general estimating functions.
For singleton visit sets whose contributions depend only on $Y_{it}$ and the covariates up to visit $t$, the weaker sequential ignorability of \citet{lin2004}, under which $R_{it}$ need only be conditionally independent of $Y_{it}$ given the observed history, suffices. A larger visit set also involves the outcomes at its later visits, so the response at an earlier visit must be conditionally independent of them as well, as the stronger Assumption~\ref{def:seq_mar} requires (Supplementary Section~\ref{supp-sec:supp-recovery}).

\begin{proposition}[Consistency and asymptotic normality of $\widehat{\theta}_{\WOV}$]\label{prop:wov}
Under Assumption~\ref{def:seq_mar}, correctly specified observation models, the integrability required by Lemma~\ref{lem:ipw} for the terms in \eqref{eq:wov-recovery}, and the regularity conditions for $\Psi_i^{\mathrm{WOV}}$ with nuisance $\alpha$,
\[
\widehat\theta_{\WOV}\xrightarrow{p}\theta_0,
\qquad
\sqrt{n}(\widehat\theta_{\WOV}-\theta_0)\rightsquigarrow N_d(0,\Sigma_{\theta\theta}),
\]
where $\Sigma_{\theta\theta}=\EE\{\varphi_{i,\theta}\varphi_{i,\theta}^\top\}$, and the influence function $\varphi_{i,\theta}$, given in \eqref{eq:if-nuisance}, accounts for the estimation of $\alpha$.
\end{proposition}
The proof is provided in Supplementary Section~\ref{supp-sec:supp-wov}.

\begin{remark}[Structurally missing visits]
Positivity excludes visits at which the outcome is never observed, for example because all outcome measurements at that visit were mishandled and lost.
Visit sets containing such visits are never fully observed, so WOV omits them.
Supplementary Section~\ref{supp-sec:supp-structurally-missing} shows that WOV and VA-PPI constructed in the next section remain valid under additional assumptions.

\end{remark}

\subsubsection{Centered prediction-based contrasts: \texorpdfstring{$\widehat\Delta_{\mathrm F}$}{Delta-hat F} and \texorpdfstring{$\widehat\Delta_{\mathrm M}$}{Delta-hat M}}
\label{sec:augmentation}

\paragraph{Rationale.}
Predictions enter VA-PPI only through contrasts that estimate zero and are correlated with $\widehat{\theta}_{\WOV}$, so that they act as control variates that reduce the overall variance with optimal coefficients. Masking observed outcomes of a visit set, that is, replacing them by predictions formed as for missing outcomes, gives a masked contribution that can be computed whether or not the masked outcomes are observed. Solving the analysis estimating equation with masked contributions on three groups of subjects, each weighted by \eqref{eq:set-weights} or \eqref{eq:weights_for_refs} to represent the population, gives the observed, filtered, and missing-exact reference estimators. They share a target, which depends on the predictions and need not equal $\theta_0$, so their differences are centered (Lemma~\ref{lem:centered-contrasts}); the observed reference uses the same subjects and weights as WOV, so their differences from the filtered or the missing-exact reference estimators are correlated with $\widehat{\theta}_{\textrm{WOV}}$.

A critical operation in constructing these contrasts is masking. In the following, we first define a masking operation over a fully or partially observed outcome vector.

\paragraph{Visit-set level admissible masking patterns.}
For visit set $\cI_j$,
let $\cR_j^*=\{(r_1,\ldots,r_{c_j})\in\{0,1\}^{c_j}:\sum_{s=1}^{c_j}r_s\le c_j-1 \text{ and } r_s=1 \text{ if } t_s\in\mathcal T_1\}$ be its incomplete patterns that keep the structurally observed visits, and let
$\cR_j\subseteq\cR_j^*$ be a pre-specified set of patterns used for masking on $\cI_j$; its choice is discussed below. Let $\cR=\bigcup_j\cR_j$.
We say $\br$ is admissible for $\cI_j$ if $\br\in\cR_j$. An entry of zero (one) in $\br$ is said to be masked (unmasked).
Two patterns in $\cR_j^*$ are said to be nested, denoted as $\br\preceq \br'$, when $r_s-r'_s\leq 0$ for every $s$; because not all pairs can be compared, e.g., $(1,0)$ and $(0,1)$, ``$\preceq$'' is a partial ordering.
The pattern $\underline{\br}_{j}=(\II\{t_s \in \cT_1\}: s=1, \ldots, c_j)$, which masks every partially observed visit of $\mathcal I_j$, is the unique least element of $\cR^*_j$, and also of $\cR_j$ when $\underline{\br}_{j}\in\cR_j$.
The sets $\cR_j^*$ and $\cR_j$ can differ across visit sets. For singleton visit sets, $\cR_t^*=\{(0)\}$ for $t\in\mathcal T_*$, and $\cR_t^*=\varnothing$ for $t\in\mathcal T_1$. For doubleton visit sets without structurally observed visits, $\cR_j^*=\{(1,0), (0,1), (0,0)\}$; if the earlier visit is a structurally observed baseline visit, $\cR_j^*=\{(1,0)\}$. In these and the following examples, we take $\cR_j=\cR_j^*$.

\paragraph{Overall masking rules.}

A masking rule $\mfr$ specifies the mask for every visit set $\cI_j$. The mask serves three purposes: it indicates which outcomes are masked and imputed by prediction (e.g., Table~\ref{tab:masking-example}(a)); it helps determine the weight used in the contributing term in the reference estimating equations (e.g., Table~\ref{tab:masking-example}(b)); and, as a by-product, it selects who contributes a term over this visit set via subjects with non-zero weights  (e.g., Table~\ref{tab:masking-example}(b)).

Formally, $\mfr=(\mfr_1,\ldots, \mfr_J)$, where, for each visit set $\cI_j$, $\mfr_j$ is obtained by trying a candidate masking pattern $\br\in \cR$: $\mfr_j$ equals the candidate if it belongs to $\cR_j$, i.e., is admissible; otherwise, $\mfr_j$ is inadmissible, in which case all the outcomes in $\cI_j$ are predicted for every subject.
We distinguish an inadmissible $\mfr_j$ from an all-zero mask because they are associated with different weights in the reference estimating equations \eqref{eq:set-ref-obs} and \eqref{eq:set-ref-M}: one for the former, and $w_{ij}^{\mathrm{obs}}$ in \eqref{eq:set-weights} or $w_{ij,\mathrm M}^{(\br)}$ in \eqref{eq:weights_for_refs} for the latter.
In this paper, we focus on masking rules whose candidate is the same pattern $\br\in\mathcal R=\bigcup_j\mathcal R_j$ for every visit set, because the same mask is often admissible for all the visit sets, e.g., $\mfr_j=(0)$ for all singleton visit sets. These rules compare the same kind of missingness on every visit set where it can occur; together they use every admissible pattern of every visit set, with the benefit that the number of contrasts does not grow with the number of visit sets.
To retain the option of masking all the outcomes except over structurally observed visits in $\cT_1$, we also include the masking rule $\mfr^\circ=(\mfr^\circ_1, \ldots, \mfr^\circ_J)$ whose candidate for $\cI_j$ is $\underline{\br}_j$, the unique least element in $\cR^*_j$, so that $\mfr^\circ_j=\underline{\br}_j$ if $\underline{\br}_j\in\cR_j$ and $\mfr^\circ_j$ is inadmissible otherwise. Let $\mfM$ collect the distinct masking rules with at least one admissible $\mfr_j$, and let $K$ be its cardinality. For singleton visit sets without structurally observed visits, $\mfM$ contains only the rule $((0),\ldots,(0))$, so $K=1$.
Table~\ref{tab:masking-example}(a) gives the rules for doubleton visit sets with $T=3$, with and without a structurally observed first visit.

\paragraph{Masked contributions.}
With the masking rule defined, we proceed to impute masked outcomes by predictions. For any visit set $\cI_j$ and admissible masking pattern $\br\in \cR_j$, we construct $\widetilde\psi_{ij}^{(\br)}(\gamma)$ for subject $i$, referred to as ``masked contribution'', from the original contributing term $\psi_{ij}(\theta)$.
We use a different argument $\gamma$ because, with imperfect predictions, $\widetilde\psi_{ij}^{(\br)}$ need not have mean zero at $\theta_0$, so the reference estimators constructed from it need not target $\theta_0$.
The masked contribution $\widetilde\psi_{ij}^{(\br)}(\gamma)$ is calculated using observed outcomes $Y_{it}$ and  predictions $\widetilde Y_{it}$ at unmasked and masked visits under $\br$, respectively.

\begin{assumption}[Prediction inputs]\label{assump:prediction-inputs}
For a visit set $\cI_j$ and $\br\in\cR_j$, let $u^\dagger$ be the earliest visit masked under $\br$ and $\mathcal F_{iu^\dagger}=\{\bY_i,\Xb_i,R_{i1},\ldots,R_{i,u^\dagger-1}\}$.
We assume each prediction in $\widetilde\psi_{ij}^{(\br)}$ is a function of $\mathcal F_{iu^\dagger}$ and of variables independent of $\bR_i$ given $(\bY_i,\Xb_i)$.
In practice, where the predictions must be computable for every subject that can be masked to $\br$, a sufficient condition is that the predictions at masked entries depend on the data only through $\Xb_i$, $\cH^{\mathrm{obs}}_{iu^\dagger}$, $\{Y_{it_s}: r_s=1, t_s\in\cI_j\}$, and $\{Y_{it}: t\in\mathcal T_1\}$.
\end{assumption}

The input variables for predictions must be shared for every subject that can be masked to $\br$, i.e., with $\br\preceq\bR_i^{(j)}$. For singleton visit sets, the prediction at visit $t$ may thus use $\mathcal H_{it}^{\mathrm{obs}}$, $\Xb_i$, and the outcomes at structurally observed visits, and for the whole trajectory, $\Xb_i$ and the outcomes at the unmasked visits.
For the visit set $\{1,3\}$ and $T=4$ without structurally observed visits, under masking pattern $\br=(1,0)$, $\widetilde Y_{i3}$ may use what is observed at visits 1 and 2 but not the outcome or response indicator at visit 3 or 4; under masking pattern $\br=(0,1)$, $\widetilde Y_{i1}$ may use $Y_{i3}$ but not the outcomes or response indicators at visit 1, 2, or 4; and under $(0,0)$, $\widetilde Y_{i1}$ and $\widetilde Y_{i3}$ may use only the covariates.
Predictions of the same outcome may therefore differ across masking patterns (as for $\widetilde Y_{i3}$ under $(1,0)$ and $(0,0)$ above) and visit sets; we suppress this dependence in the notation for simplicity.

\paragraph{Weights for masked contributions.}
For a visit set $\mathcal I_j$ and an admissible masking pattern $\br\in\mathcal R_j$, the masked contribution is evaluated on three reference groups, each weighted to represent the whole population.
The observed reference uses the subjects fully observed at all visits of $\mathcal I_j$, masked to $\br$ and weighted by $w_{ij}^{\mathrm{obs}}$ in \eqref{eq:set-weights}.
It is compared with one of two references that contain the subjects whose outcomes at the masked visits are actually missing.
In particular, the filtered reference uses all subjects that can be masked to $\br$, namely those observed at every visit unmasked under $\br$, whatever their response at the other visits of $\mathcal I_j$; and the missing-exact reference uses only the subjects whose pattern on $\mathcal I_j$ is exactly $\br$.
To achieve this, we design the weights as:
\begin{equation}
\label{eq:weights_for_refs}
{w_{ij,\mathrm F}^{(\br)}=\prod_{1\le s\le c_j:\,r_s=1}\frac{R_{it_s}}{p_{it_s}},
\qquad
w_{ij,\mathrm M}^{(\br)}=\prod_{s=1}^{c_j}\left(\frac{R_{it_s}}{p_{it_s}}\right)^{r_s}\left(\frac{1-R_{it_s}}{1-p_{it_s}}\right)^{1-r_s},}
\end{equation}
where, as in Section~\ref{sec:ass}, $t_s$ is the $s$-th temporally ordered element of $\cI_j$; the former is defined as $1$ if all entries of $\br$ are $0$, and for the latter we use the convention $0^0=1$. In sum, $w_{ij}^{\mathrm{obs}}$ is nonzero only when $R_{it}=1$ for all $t\in \cI_j$; $w_{ij,\mathrm F}^{(\br)}$ is nonzero only when $\br \preceq \bR_i^{(j)}$; $w_{ij,\mathrm M}^{(\br)}$ is nonzero only when $\br = \bR_i^{(j)}$.
For the common case of singleton visit sets without structurally observed visits, only a single admissible masking pattern exists at each visit ($\cR_j=\{(0)\}$); the three weights are $w_{ij}^{\mathrm{obs}}=R_{it}/p_{it}$, $w_{ij,\mathrm F}^{(\br)}=1$, and $w_{ij,\mathrm M}^{(\br)}=(1-R_{it})/(1-p_{it})$ (Figure~\ref{fig:vappi-workflow}(c)). Table~\ref{tab:masking-example}(b) gives the three weights for the visit set $\{1,3\}$ in Table~\ref{tab:masking-example}(a).

\begin{table}[htbp]
\centering
\caption{Doubleton visit sets with $T=3$ and $\cR_j=\cR_j^*$. (a) Masking rules in $\mfM$ for the visit sets $\{1,2\}$, $\{1,3\}$, and $\{2,3\}$; each row is a rule, labelled by its candidate masking pattern (first column), and gives the pattern it assigns to each visit set. (b) Weights of the three references (column 2-4) for the visit set $\cI_j=\{1,3\}$ under $\br=(1,0)$, which masks visit 3, by the actual response pattern $(R_{i1},R_{i3})$.}
\label{tab:masking-example}
\footnotesize
\renewcommand{\arraystretch}{1.25}
\setlength{\tabcolsep}{4pt}
\begin{tabular}{@{}l ccc @{\hspace{2.4em}} c ccc@{}}
\toprule
\multicolumn{4}{@{}l}{(a) Masking rules}
  & \multicolumn{4}{l@{}}{(b) Weights for $\{1,3\}$ under $\bm{r}=(1,0)$}\\
\cmidrule(r){1-4}\cmidrule(l){5-8}
  & \multicolumn{3}{c}{Visit Set} & &  \multicolumn{3}{c}{Reference Set} \\
  \cmidrule(r){2-4}\cmidrule(l){6-8}
  & $\{1,2\}$ & $\{1,3\}$ & $\{2,3\}$
  & & Observed & Filtered & Missing-exact\\
\cmidrule(r){1-4}\cmidrule(l){5-8}
$\br$ (candidate) & $\mfr$=($\mfr_1$ & $\mfr_2$ & $\mfr_3$) & $(R_{i1},R_{i3})$ & & &\\
\multicolumn{4}{@{}c}{\textsf{No structurally observed visit}} & & & & \\
$(1,0)$ & $(1,0)$ & $(1,0)$ & $(1,0)$
  & \multirow{2}{*}{$(1,1)$} & \multirow{2}{*}{$\dfrac{1}{p_{i1}p_{i3}}$}
  & \multirow{2}{*}{$\dfrac{1}{p_{i1}}$} & \multirow{2}{*}{$0$}\\
$(0,1)$ & $(0,1)$ & $(0,1)$ & $(0,1)$ & & & & \\
$(0,0)$, i.e., $\mathfrak{r}^\circ$ & $(0,0)$ & $(0,0)$ & $(0,0)$
  & \multirow{3}{*}{$(1,0)$} & \multirow{3}{*}{$0$}
  & \multirow{3}{*}{$\dfrac{1}{p_{i1}}$} & \multirow{3}{*}{$\dfrac{1}{p_{i1}(1-p_{i3})}$}\\
\addlinespace[3pt]
\multicolumn{4}{@{}c}{\textsf{Visit 1 structurally observed}} & & & & \\
$(1,0)$ & $(1,0)$ & $(1,0)$ & $(1,0)$ & & & & \\
$(0,1)$ & inadmissible & inadmissible & $(0,1)$
  & \multirow{2}{*}{$(0,\cdot)$} & \multirow{2}{*}{$0$}
  & \multirow{2}{*}{$0$} & \multirow{2}{*}{$0$}\\
$(0,0)$ & inadmissible & inadmissible & $(0,0)$ & & & & \\
$\mathfrak{r}^\circ$ & $(1,0)$ & $(1,0)$ & $(0,0)$ & & & & \\
\bottomrule
\end{tabular}
\end{table}

\paragraph{Reference estimating functions.}

For a rule $\mfr$, the three reference estimating functions aggregating contributions over all visit sets are:
\begin{subequations}\label{eq:set-references}
\begin{eqnarray}
{\text{for}}~\widehat\gamma_{\mathfrak r,\mathrm{obs}}: &
\widetilde\Psi_{i\mathfrak r}^{\mathrm{obs}}(\gamma,\alpha)
&=\sum_{j:\,\mathfrak r_j\in\mathcal R_j}\widetilde\Psi_{ij\mathfrak r_j}^{\mathrm{obs}}(\gamma,\alpha)+\sum_{j:\,\mathfrak r_j\text{ inadmissible}}\widetilde\psi_{ij}(\gamma)+\psi_i^{\mathrm{nv}}(\gamma);\label{eq:set-ref-obs}\\
{\text{for}}~\widehat\gamma_{\mathfrak r,\text{F}}:  & \widetilde\Psi_{i\mathfrak r}^{\mathrm F}(\gamma,\alpha)
&=\sum_{j:\,\mathfrak r_j\in\mathcal R_j}\widetilde\Psi_{ij\mathfrak r_j}^{\mathrm F}(\gamma,\alpha)+\sum_{j:\,\mathfrak r_j\text{ inadmissible}}\widetilde\psi_{ij}(\gamma)+\psi_i^{\mathrm{nv}}(\gamma);\label{eq:set-ref-F}\\
{\text{for}}~\widehat\gamma_{\mathfrak r,\text{M}}:  & \widetilde\Psi_{i\mathfrak r}^{\mathrm M}(\gamma,\alpha)
&=\sum_{j:\,\mathfrak r_j\in\mathcal R_j}\widetilde\Psi_{ij\mathfrak r_j}^{\mathrm M}(\gamma,\alpha)+\sum_{j:\,\mathfrak r_j\text{ inadmissible}}\widetilde\psi_{ij}(\gamma)+\psi_i^{\mathrm{nv}}(\gamma);\label{eq:set-ref-M}
\end{eqnarray}
\end{subequations}
where masked contributions under $\mfr_j=\br$ are
$\widetilde\Psi_{ij\br}^{\mathrm{obs}}(\gamma,\alpha)=w_{ij}^{\mathrm{obs}}(\alpha)\,\widetilde\psi_{ij}^{(\br)}(\gamma)$,
$\widetilde\Psi_{ij\br}^{\ell}(\gamma,\alpha)=w_{ij,\ell}^{(\br)}(\alpha)\,\widetilde\psi_{ij}^{(\br)}(\gamma)$, $\ell \in \{\mathrm F,\mathrm M\}$; in addition, $\widetilde\psi_{ij}(\gamma)$ evaluates $\psi_{ij}(\gamma)$ with all outcomes in $\mathcal I_j$ predicted; it is available for every subject and therefore has unit weight.

\paragraph{Contrasts.}
For each masking rule $\mfr\in \mfM$, let $\widehat\gamma_{\mathfrak r,\mathrm{obs}}$ and $\widehat\gamma_{\mathfrak r,\ell}$, $\ell \in \{\mathrm F,\mathrm M\}$ solve the  empirical versions of \eqref{eq:set-references} at $\alpha=\widehat\alpha$, and let $\gamma_{\mathfrak r,0}$ denote the unique root of $\EE\{\widetilde\Psi_{i\mathfrak r}^{\mathrm F}(\gamma,\alpha_0)\}=0$, which need not equal $\theta_0$.
Define the contrasts $\widehat\Delta_{\mathfrak r,\ell}=\widehat\gamma_{\mathfrak r,\mathrm{obs}}-\widehat\gamma_{\mathfrak r,\ell}$, and stack them over $\mathfrak r\in\mathfrak M$ into $\widehat\Delta_\ell\in\R^{dK}$.
The contrasts are useful only if they converge to zero whatever the quality of the predictions.
The following lemma shows that they do, without prediction quality requirements, because for each masked contribution the three weighted versions have the same expectation; we therefore call the contrasts $\widehat\Delta_{\mathfrak r,\ell}$ \emph{centered}.

\begin{lemma}[Centered contrasts]\label{lem:centered-contrasts}
Suppose Assumptions~\ref{def:seq_mar} and~\ref{assump:prediction-inputs} hold, the observation models are correctly specified, and the masked contributions are integrable.
Then, for any visit set $\cI_j$, any admissible masking pattern $\br\in\mathcal R_j$, and any $\gamma$,
\[
\EE\{\widetilde\Psi_{ij\br}^{\mathrm{obs}}(\gamma,\alpha_0)\}
=\EE\{\widetilde\Psi_{ij\br}^{\mathrm F}(\gamma,\alpha_0)\}
=\EE\{\widetilde\Psi_{ij\br}^{\mathrm M}(\gamma,\alpha_0)\}.
\]
Summing over $j$, for every $\mathfrak r\in\mathfrak M$, the three population estimating equations \eqref{eq:set-references} share a root $\gamma_{\mathfrak r,0}$ which need not equal $\theta_0$.
Under the regularity conditions for the three reference equations, which ensure convergence of $\widehat\gamma_{\mathfrak r,\mathrm{obs}}$, $\widehat\gamma_{\mathfrak r,\mathrm F}$, and $\widehat\gamma_{\mathfrak r,\mathrm M}$ to $\gamma_{\mathfrak r,0}$, $\widehat\Delta_{\mathrm F}\xrightarrow{p}0$ and $\widehat\Delta_{\mathrm M}\xrightarrow{p}0$.

\end{lemma}

\paragraph{Choice of masking rules in applications.}
Any fixed choice of the sets $\cR_j$ and of the masking rules in $\mfM$ yields valid inference and affects only efficiency.
Taking $\cR_j=\cR_j^*$ uses every possible pattern, but in finite samples some patterns may be followed by no or few subjects, which leaves the missing-exact reference of that pattern empty or unstable.
In practice, $\cR_j$ can collect the patterns observed in the data, or only those followed by at least a fixed number of subjects; as a result, rule $\mfr^\circ$ may be excluded from $\mfM$, as in our application (Section~\ref{sec:real-data}).

\subsubsection{VA-PPI estimators via optimal  augmentation}\label{sec:combined}

The proposed estimators are $\widehat\theta_{\mathrm{VA\mbox{-}PPI},\ell}=\widehat{\theta}_{\WOV}-\widehat W_\ell\widehat\Delta_\ell$ for $\ell\in\{\mathrm F,\mathrm M\}$, called VA-PPI-F and VA-PPI-M after the filtered and missing-exact references used in their contrasts.
The $d\times dK$ matrix $\widehat W_\ell$, which combines the $K$ contrasts, may be fixed or estimated, with $\widehat W_\ell\xrightarrow{p}W_\ell$ for a finite $W_\ell$.
Because $\widehat\Delta_\ell\xrightarrow{p}0$, any such ${\widehat W_\ell}$ preserves consistency for $\theta_0$, and because the observed references use the same subjects and weights as the WOV estimating function, $\widehat\Delta_\ell$ is correlated with $\widehat\theta_{\WOV}$ and a suitable $W_\ell$ reduces the asymptotic variance; Section~\ref{sec:variance} derives the optimal choice.
Figure~\ref{fig:vappi-workflow} illustrates the construction for singleton visit sets (see Supplementary Section~\ref{supp-sec:supp-schematic} for a walk-through).
With the whole trajectory as the only visit set, $\widehat\theta_{\WOV}$ is the WCC estimator, and VA-PPI-M, which compares the masked complete trajectories with the subjects whose trajectories follow each pattern exactly, is PS-PPI \citep{chen2025} applied to longitudinal outcomes with nonmonotone missingness (Supplementary Section~\ref{supp-sec:supp-psppi}).

\begin{figure}[htbp]
\centering
\includegraphics[width=\textwidth,alt={Schematic of the VA-PPI construction for three subjects and three visits: the data in wide and long format, the weighted observed visit-set estimator, the observed, filtered, and missing-exact reference estimators computed from predictions, and the resulting contrasts and VA-PPI estimators.}]{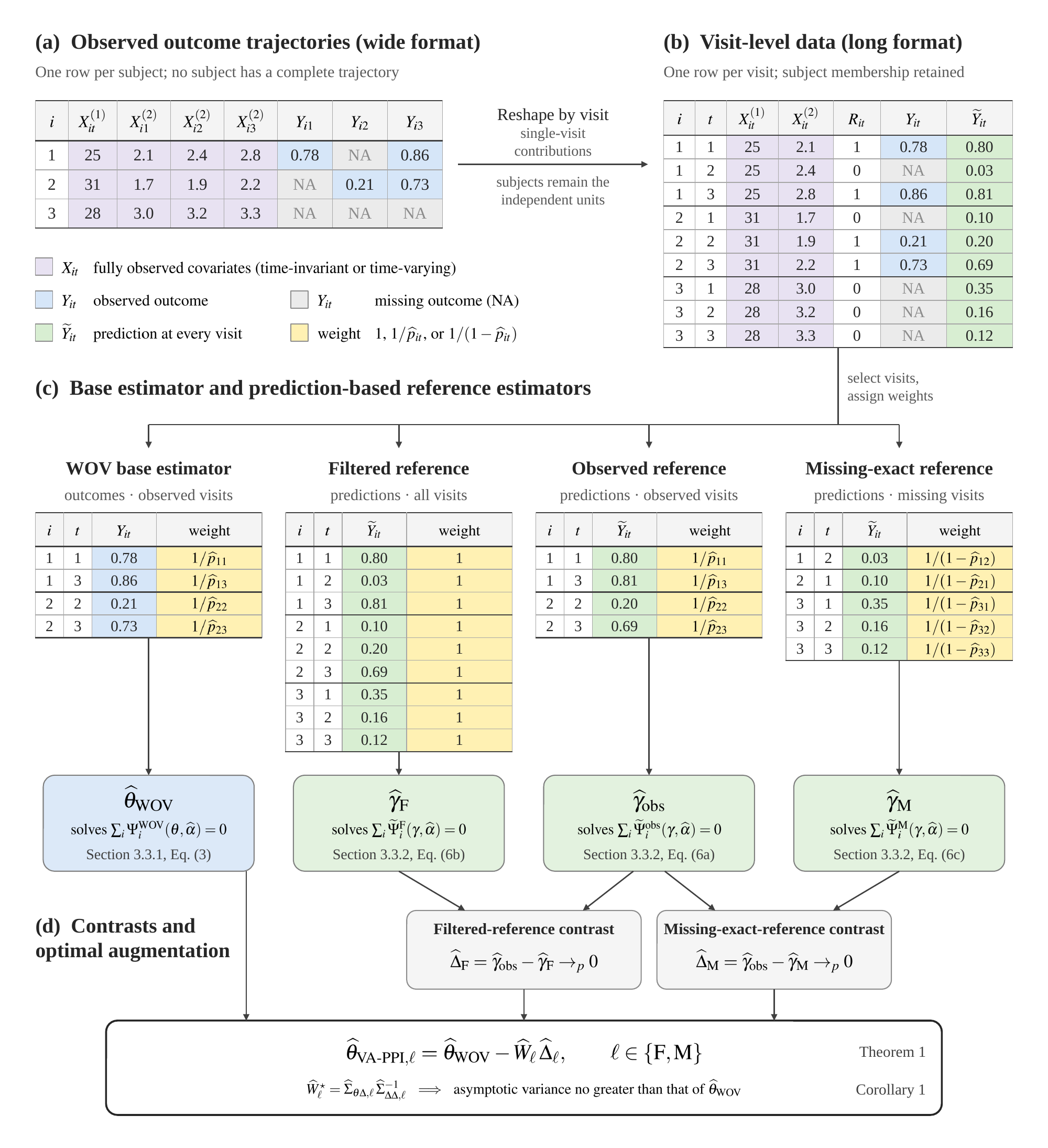}
\caption{
Schematic of VA-PPI for three subjects with $T=3$, $\kappa=2$ covariates, and singleton visit sets; no visit is structurally observed, and subject 3 misses all outcomes. Covariate $X_{it}^{(1)}$ is time-invariant and $X_{it}^{(2)}$ is time-varying.
Panels (\textbf{a}) and (\textbf{b}) show the same outcome trajectories in wide and long format, respectively.
(\textbf{c}) From left to right, the WOV estimator uses the observed outcomes, and the  filtered, observed, and missing-exact reference estimators use predictions at all, observed, and missing visits with the weights in \eqref{eq:set-weights} and \eqref{eq:weights_for_refs}.
(\textbf{d}) VA-PPI-F and VA-PPI-M combine WOV with filtered and missing-exact reference contrasts.
}
\label{fig:vappi-workflow}
\end{figure}

\section{Theory}\label{sec:variance}

The main theoretical results concern the large-sample properties of VA-PPI (Theorem~\ref{thm:vappi}) and its optimal linear augmentation (Corollary~\ref{cor:optimalW}). We first derive and build on the joint large-sample behavior of $\widehat\theta_{\WOV}$ and the reference estimators, all of which solve estimating equations that share the estimated observation-model parameter $\widehat\alpha$, so we account for its estimation by analyzing them jointly with the observation-model equations of Section~\ref{sec:p_it}.
Influence functions are defined at the subject level, which allows dependence among visits and visit sets within the same subject.

For a generic parameter vector $\vartheta\in\{\theta, \gamma_{\mathfrak r,\mathrm{obs}},\gamma_{\mathfrak r,\mathrm F},\gamma_{\mathfrak r,\mathrm M}:\mathfrak r\in\mathfrak M\}$, let $\mathcal Z_{i,\vartheta}$ denote the corresponding subject-level estimating function, namely $\Psi_i^{\mathrm{WOV}}$ for $\theta$, $\widetilde\Psi_{i\mathfrak r}^{\mathrm{obs}}$ for $\gamma_{\mathfrak r,\mathrm{obs}}$, and $\widetilde\Psi_{i\mathfrak r}^{\ell}$ for $\gamma_{\mathfrak r,\ell}$.
Let $\vartheta_0=\theta_0$ be the target for the WOV estimator $\widehat\theta_{\WOV}$ and $\vartheta_0=\gamma_{\mathfrak r,0}$ the target for the reference estimators constructed by applying the masking rule $\mathfrak r$.
All functions and derivatives below are evaluated at $(\vartheta_0,\alpha_0)$.
Define $\mathcal A_{\vartheta} = \EE\left\{\frac{\partial\mathcal Z_{i,\vartheta}}{\partial\vartheta^\top}\right\},
\mathcal B_{\vartheta} = \EE\left\{\frac{\partial\mathcal Z_{i,\vartheta}}{\partial\alpha^\top}\right\},
\mathcal J = \EE\left\{\frac{\partial\mathcal S_i}{\partial\alpha^\top}\right\}$.
In Supplementary Section~\ref{supp-sec:supp-influence-functions}, we show that under the regularity conditions for each component of the stacked system, with $\mathcal A_{\vartheta}$ and $\mathcal J$ nonsingular, each estimator satisfies
\begin{equation}
\sqrt n(\widehat\vartheta-\vartheta_0)
=\frac{1}{\sqrt n}\sum_{i=1}^n\varphi_{i,\vartheta}+o_p(1),
\qquad
\varphi_{i,\vartheta}
=-\mathcal A_{\vartheta}^{-1}
\left\{
\mathcal Z_{i,\vartheta}
-
\mathcal B_{\vartheta}\mathcal J^{-1}\mathcal S_i(\alpha_0)
\right\},
\label{eq:if-nuisance}
\end{equation}
where the term involving $\mathcal S_i$ accounts for estimating the observation probabilities from the same subjects and is absent when they are known.
The contrasts have influence functions $\varphi_{i,\Delta_{\mathfrak r,\ell}}=\varphi_{i,\gamma_{\mathfrak r,\mathrm{obs}}}-\varphi_{i,\gamma_{\mathfrak r,\ell}}$, and $\varphi_{i,\Delta_\ell}$ stacks them over $\mathfrak r\in\mathfrak M$.

\begin{theorem}[Large-sample properties of VA-PPI]\label{thm:vappi}
Under the assumptions of Lemma~\ref{lem:centered-contrasts} and the regularity conditions for each component of the stacked system, if $\widehat W_\ell\xrightarrow{p}W_\ell\in\R^{d\times dK}$ for $\ell\in\{\mathrm F,\mathrm M\}$, then $\widehat\theta_{\mathrm{VA\mbox{-}PPI},\ell}\xrightarrow{p}\theta_0$ and $\sqrt n(\widehat\theta_{\mathrm{VA\mbox{-}PPI},\ell}-\theta_0)\rightsquigarrow N_d\{0,\Sigma_\ell(W_\ell)\}$, with influence function $\varphi_{i,\theta}-W_\ell\varphi_{i,\Delta_\ell}$ and asymptotic covariance
\[
\Sigma_\ell(W_\ell)
=
\Sigma_{\theta\theta}
-
W_\ell\Sigma_{\theta\Delta,\ell}^{\top}
-
\Sigma_{\theta\Delta,\ell}W_\ell^\top
+
W_\ell\Sigma_{\Delta\Delta,\ell}W_\ell^\top,
\]
where $\Sigma_{\theta\theta}=\EE(\varphi_{i,\theta}\varphi_{i,\theta}^{\top})$, $\Sigma_{\theta\Delta,\ell}=\EE(\varphi_{i,\theta}\varphi_{i,\Delta_\ell}^{\top})$, and $\Sigma_{\Delta\Delta,\ell}=\EE(\varphi_{i,\Delta_\ell}\varphi_{i,\Delta_\ell}^{\top})$.
\end{theorem}

Any $\widehat W_\ell$ with a probability limit $W_\ell$ yields a valid estimator; the following result identifies the one that minimizes the asymptotic covariance.

\begin{corollary}[Optimal linear augmentation]\label{cor:optimalW}
Under the conditions of Theorem~\ref{thm:vappi}, suppose $\Sigma_{\Delta\Delta,\ell}$ is positive definite (Supplementary Remark~\ref{supp-rem:singular-augmentation} treats the singular case).
Then $W_\ell^\star=\Sigma_{\theta\Delta,\ell}\Sigma_{\Delta\Delta,\ell}^{-1}$ minimizes $\Sigma_\ell(W_\ell)$ in the positive-semidefinite order, with
\(
\Sigma_\ell(W_\ell^\star)
=
\Sigma_{\theta\theta}
-
\Sigma_{\theta\Delta,\ell}
\Sigma_{\Delta\Delta,\ell}^{-1}
\Sigma_{\theta\Delta,\ell}^{\top},
\) and $\Sigma_{\theta\theta}-\Sigma_\ell(W_\ell^\star)$ is positive semidefinite.
\end{corollary}

Corollary~\ref{cor:optimalW} is the main efficiency improvement guarantee. The optimal $W_\ell^\star$ is the coefficient of the population least-squares regression of $\varphi_{i,\theta}$ on $\varphi_{i,\Delta_\ell}$, so the optimal augmentation removes part of the WOV estimation error that the contrasts predict, and predictions of any quality cannot make VA-PPI asymptotically less efficient than the WOV base estimator. With uninformative predictions, $W_\ell^\star$ is close to zero and VA-PPI is close to WOV.
In practice, $W_\ell^\star$ and the variance of VA-PPI are estimated from empirical covariances of the estimated influence functions via a subject-level sandwich estimator (see Supplementary Algorithm~\ref{supp-alg:vappi} and Supplementary Section~\ref{supp-sec:supp-covariance-estimation} for explicit formulas and procedures).

\begin{remark}[Filtered or missing-exact reference]\label{rem:F-vs-M}
Neither VA-PPI-F nor VA-PPI-M dominates the other in general; their relative efficiency depends on the observation probabilities and their relationships with the outcomes and predictions. Under MCAR with a common known observation probability and singleton visit sets, the two optimally augmented estimators have the same first-order influence function. Supplementary Section~\ref{supp-sec:supp-augmentation-remarks} gives details on theoretical comparisons. Section~\ref{sec:simulations} provides further numerical comparisons.
\end{remark}

\subsection{Connection to augmented inverse-probability weighting}\label{sec:aipw}

Semiparametric theory for missing data characterizes estimators through AIPW estimators (\citealp{robins1994estimation}; \citealp[Chapters~7--9]{tsiatis2006semiparametric}), called augmented inverse-probability weighted complete-case estimators by \citet[Chapter~9]{tsiatis2006semiparametric}.
An AIPW estimator adds to the WCC estimating function an augmentation term, a square-integrable function of the observed data, including the predictions, with mean zero given the full data $(\bY_i,\Xb_i)$; such a term is computable and leaves the population root unchanged.
We write $\Lambda_2$ for the set of augmentation terms.
The best augmentation term attains the semiparametric efficiency bound, but under intermittent missingness it generally has no closed form and requires iterative computation \citep[Chapters~10--11]{tsiatis2006semiparametric}.

VA-PPI belongs to this class, with augmentation terms built from the predictions.
By Lemma~\ref{lem:ipw}, at $(\theta_0,\alpha_0)$ the WOV estimating function equals the WCC estimating function $w_i^{\mathrm{cc}}\Psi_i(\theta_0)$, with $w_i^{\mathrm{cc}}=\prod_{t\in\mathcal T_*}R_{it}/p_{it}$, plus an augmentation term $L_i^0$, through which incomplete trajectories contribute without predictions.
By Lemma~\ref{lem:centered-contrasts}, each centered contrast is built from an augmentation term, the difference between its observed and its filtered or missing-exact reference estimating functions.
The observation-model estimating function $\mathcal S_i(\alpha_0)$, which enters the influence functions through $\widehat\alpha$ in \eqref{eq:if-nuisance}, is also an augmentation term, since each of its components $h_{it}(R_{it}-p_{it})$ has mean zero given the full data under Assumption~\ref{def:seq_mar}.
Linear combinations of these terms form a subspace of the linear space $\Lambda_2$,
\[
\Lambda_{\mathrm{VA\mbox{-}PPI},\ell}=\Bigl\{\textstyle\sum_{\mathfrak r\in\mathfrak M}\mathbf K_{\mathfrak r}\bigl(\widetilde\Psi_{i\mathfrak r}^{\mathrm{obs}}-\widetilde\Psi_{i\mathfrak r}^{\ell}\bigr)(\gamma_{\mathfrak r,0},\alpha_0)+\mathbf K_\alpha\mathcal S_i(\alpha_0):\ \mathbf K_{\mathfrak r}\in\R^{d\times d},\ \mathbf K_\alpha\in\R^{d\times q}\Bigr\}
\subseteq\Lambda_2.
\]

\begin{proposition}[VA-PPI as an AIPW estimator]\label{prop:aipw}
Suppose the conditions of Theorem~\ref{thm:vappi} hold, with observation models as in Section~\ref{sec:p_it}, and let $\ell\in\{\mathrm F,\mathrm M\}$.
\begin{enumerate}
\item[(i)] For any $W_\ell$, $\widehat\theta_{\mathrm{VA\mbox{-}PPI},\ell}$ has influence function $-\mathcal A_\theta^{-1}\{w_i^{\mathrm{cc}}\Psi_i(\theta_0)+L_i^0+L_i\}$ for the $L_i\in\Lambda_{\mathrm{VA\mbox{-}PPI},\ell}$ with $\mathbf K_{\mathfrak r}=-\mathcal A_\theta W_{\ell,\mathfrak r}\mathcal A_{\gamma_{\mathfrak r,\mathrm{obs}}}^{-1}$, where $W_{\ell,\mathfrak r}$ is the $d\times d$ block of $W_\ell$ for masking rule $\mathfrak r$, and $\mathbf K_\alpha$ determined by $W_\ell$, so VA-PPI is an AIPW estimator.
\item[(ii)] If $\widehat\alpha$ is the maximum likelihood estimator of correctly specified observation models, and differentiation in $\alpha$ can be interchanged with expectation, then $\widehat\theta_{\mathrm{VA\mbox{-}PPI},\ell}$ with $W_\ell^\star$ has the smallest asymptotic covariance among all such influence functions with $L_i\in\Lambda_{\mathrm{VA\mbox{-}PPI},\ell}$, namely $\mathcal A_\theta^{-1}[\operatorname{var}\{\Psi_i(\theta_0)\}+\operatorname{var}\{e_i^{\mathrm{WOV}}-\Pi(e_i^{\mathrm{WOV}}\mid\Lambda_{\mathrm{VA\mbox{-}PPI},\ell})\}]\mathcal A_\theta^{-\top}$, where $e_i^{\mathrm{WOV}}=\Psi_i^{\mathrm{WOV}}(\theta_0,\alpha_0)-\Psi_i(\theta_0)$ is the missing-data variation of WOV and $\Pi(\cdot\mid\Lambda_{\mathrm{VA\mbox{-}PPI},\ell})$ is the $L_2$ projection onto $\Lambda_{\mathrm{VA\mbox{-}PPI},\ell}$.
\item[(iii)] If the predictions equal the true outcomes, $\mfr^\circ\in\mfM$, and $\underline{\br}_j\in\cR_j$ for every visit set $\cI_j$ that contains a partially observed visit, the augmentation term of VA-PPI-F with $W_{\mathrm F}^\star$ is the best term in $\Lambda_2$.
\end{enumerate}
\end{proposition}

Note that $L_i^0$ is fixed and involves no predictions, and only the coefficient matrices in $\Lambda_{\mathrm{VA\mbox{-}PPI},\ell}$ are free tuning parameters; VA-PPI sets them through $W_\ell$, and under maximum likelihood estimation of $\alpha$, $W_\ell^\star$ chooses them optimally.
In (ii), the first term is the covariance of the full-data estimator and the second is the part of the missing-data variation that the best term in $\Lambda_{\mathrm{VA\mbox{-}PPI},\ell}$ cannot remove.
VA-PPI is therefore generally not semiparametric efficient, except as in (iii), where the masking rule $\mathfrak r^\circ$ lets the predictions supply a term equal to $e_i^{\mathrm{WOV}}$.
In exchange, its augmentation is finite-dimensional, built from fixed predictions, and tuned by an estimated  $\widehat{W}_\ell$, so poor predictions cannot make VA-PPI less efficient than WOV, whereas AIPW with a poor outcome model can be less efficient than IPW \citep{gronsbell2024another}.
Proofs and the explicit forms of $L_i^0$ and $\mathbf K_\alpha$ are given in Supplementary Section~\ref{supp-sec:supp-aipw}.

\paragraph{Choice of decomposition.}
Every decomposition yields valid inference, and by Proposition~\ref{prop:aipw}(ii) it affects efficiency only through $e_i^{\mathrm{WOV}}$ and how much of it the contrasts explain.
With perfect predictions, VA-PPI-F is as efficient as the full-data estimator under any decomposition that satisfies the conditions of Proposition~\ref{prop:aipw}(iii). With uninformative predictions, VA-PPI is close to WOV, which typically gains from finer decompositions because they use more observed outcomes. No decomposition is uniformly most efficient.
We use the finest decomposition by default, because it uses the most observed data and has the fewest admissible masking patterns per visit set, which mitigates the instability of the estimated $W_\ell^\star$.
Since every decomposition is valid and its variance is estimable, candidate decompositions can also be compared through their estimated variances.

\subsection{A doubly robust (DR) extension}\label{sec:dr}

VA-PPI relies on correctly specified observation models: misspecified weights can shift the root of the WOV estimating equation away from $\theta_0$.
Following the AIPW principle, an extension, which we call DR-VA-PPI,  subtracts an estimate of this shift (see its full construction in Supplementary Section~\ref{supp-sec:supp-dr-construction}); related methods for moment condition models are developed by \citet{chaudhuri2016gmm}. We provide the overall rationale and theoretical guarantee below.
For each visit set $\cI_j$, let $\mathcal G_{ij}$ be the fully observed information and the observed history before the first non-structurally observed visit of $\cI_j$, which is available for every subject.
DR-VA-PPI fits a working model for the conditional mean of $\psi_{ij}$ given $\mathcal G_{ij}$. Because the fitted means can be evaluated for every subject, their estimating equation can be solved both with and without the working weights of WOV, and the difference between the two roots estimates the shift.
We call the predictions calibrated if they use only $\mathcal G_{ij}$ and each masked contribution has conditional mean zero at the root of its reference equations, $\EE\{\widetilde\psi_{ij}^{(\mfr_j)}(\gamma_{\mfr,0})\mid\mathcal G_{ij}\}=0$; this does not require accurate predictions.

\begin{theorem}[Double robustness of DR-VA-PPI]\label{thm:dr-vappi}
Under Assumptions~\ref{def:seq_mar} and~\ref{assump:prediction-inputs} and the regularity conditions in Supplementary Theorem~\ref{supp-thm:supp-dr-formal}, DR-VA-PPI is consistent for $\theta_0$ and asymptotically normal if either
(i) the observation models are correctly specified, whatever the conditional-mean models and the predictions; or
(ii) the conditional-mean models are correctly specified, the predictions are calibrated, and the true and working observation probabilities of the visits in each visit set $\cI_j$ depend only on $\mathcal G_{ij}$.
\end{theorem}

The requirement on the observation probabilities in (ii) adds no restriction for singleton visit sets but is restrictive for larger ones.
Supplementary Section~\ref{supp-sec:supp-dr} gives the construction of DR-VA-PPI, the formal conditions, and the proof, and a simulation study in Supplementary Section~\ref{supp-sec:supp-dr-simulation} evaluates DR-VA-PPI under misspecified observation models.

\section{Simulation Studies}
\label{sec:simulations}

We conduct simulation studies to evaluate the empirical validity and efficiency of VA-PPI and compare it with alternatives (1) under common singleton additivity sets with varying quality of prediction (Section~\ref{sec:sim1}); and (2) under doubleton visit sets to compare inferential performance under user-specified choices of finer and coarser decompositions of the same estimating equation (Section~\ref{sec:sim2}).
Supplementary Section~\ref{supp-sec:supp-dr-simulation} evaluates the DR extension under misspecified observation models.

Each study uses $1{,}000$ Monte Carlo replications and includes an oracle full-data benchmark.
To control prediction quality directly, we construct predictions by adding perturbations to the full outcomes.
Such predictions use unobserved outcomes and are not available in practice, but they satisfy Assumption~\ref{assump:prediction-inputs}: they are functions of the full data and of perturbations independent of the response indicators given $(\bY_i,\Xb_i)$, so the theory applies to them.
Observation probabilities are estimated by correctly specified visit-specific models, and inference accounts for their estimation.
We also include two MI comparators that do not use the predictions, MICE with predictive mean matching (PMM) and MI with a correctly specified imputation model, each using $20$ imputations. We report average $95\%$ confidence interval (CI) width, empirical coverage, and relative bias, defined for coefficient $k$ as $100(\overline{\widehat\theta}_k-\theta_{0k})/|\theta_{0k}|$, where $\overline{\widehat\theta}_k$ is the Monte Carlo mean.
Full simulation specifications, observation-model fitting, and the MI procedures are given in Supplementary Section~\ref{supp-sec:supp-simulation-application}.

\subsection{Simulation I: single-visit additivity} \label{sec:sim1}

\paragraph{Design.}
We evaluate the validity and efficiency of VA-PPI as prediction quality varies through random noise or covariate-dependent bias.
We generate $n=5{,}000$ subjects with $T=5$ visits and independent covariates $X_{it}^{(1)},X_{it}^{(2)}\sim N(0,4)$.
The outcomes follow $Y_{it}=0.5+0.4t+X_{it}^{(1)}-0.7X_{it}^{(2)}+b_i+\varepsilon_{it}$,
with true regression parameter $\theta_0=(0.5,0.4,1,-0.7)^\top$.
Here $b_i\sim N(0,0.5^2)$ and $\boldsymbol\varepsilon_i=(\varepsilon_{i1},\ldots,\varepsilon_{i5})^\top\sim N_5(0,0.75I_5+0.25\mathbf 1_5\mathbf 1_5^\top)$, where $\mathbf 1_5$ is the vector of ones.
Observation is sequentially MAR, depending on current covariates, their within-subject averages up to visit $t$, and the availability and value of the most recently observed outcome.
Averaged over replications, 54.9\% of outcomes were observed, with visit-specific rates of 76.8\%, 62.1\%, 54.2\%, 44.3\%, and 36.8\% at visits 1--5, respectively, and 5.5\% of subjects had complete trajectories.

Predictions are generated as $\widetilde Y_{it}=Y_{it}+\lambda\{2\II(X_{it}^{(1)}>0)-1\}+e_{it}^{\mathrm{pred}}$, with $e_{it}^{\mathrm{pred}}\overset{\mathrm{iid}}{\sim}N(0,\sigma_{\mathrm{pred}}^2)$.
The random-noise scenario sets $\lambda=0$ and varies $\sigma_{\mathrm{pred}}$ from 0 to 5, compared with the residual standard deviation $\{\operatorname{var}(b_i+\varepsilon_{it})\}^{1/2}\approx1.1$ of the outcome model.
The conditional-bias scenario fixes $\sigma_{\mathrm{pred}}=0.5$ and varies $\lambda$ from 0 to 5; for $\lambda>0$, predictions are shifted up when $X_{it}^{(1)}>0$ and down otherwise.
These shifts average to zero marginally but depend on $X_{it}^{(1)}$, allowing the prediction-based regression target to differ from $\theta_0$.

WOV (pink dashed line), VA-PPI-F (red circles), and VA-PPI-M (orange triangles) use the single-visit decomposition and working independence; MICE with PMM (green dashed line), the correctly specified MI (grey dashed line), and an oracle full-data GEE benchmark (black dash-dotted line) use exchangeable working correlation.
GEE-based variance estimation uses the Mancl--DeRouen sandwich correction \citep{mancl2001}. Whole-trajectory estimators are reported in Supplementary Section~\ref{supp-sec:supp-simulation1}: with up to $2^T-1=31$ incomplete patterns and only $5.5\%$ complete cases, their estimated augmentation matrices are unstable and their intervals undercover.
Additional analyses vary the sample size.
The full design, including the observation model and prediction grids, is given in Supplementary Section~\ref{supp-sec:supp-simulation1}.

\begin{figure}[htp]
\centering
\includegraphics[width=0.95\textwidth,alt={Line plots of average 95 percent confidence interval width, empirical coverage, and relative bias for the time slope and covariate effects against the prediction-noise standard deviation in Simulation I, comparing VA-PPI-F, VA-PPI-M, WOV, two multiple imputation methods, and the full-data oracle.}]{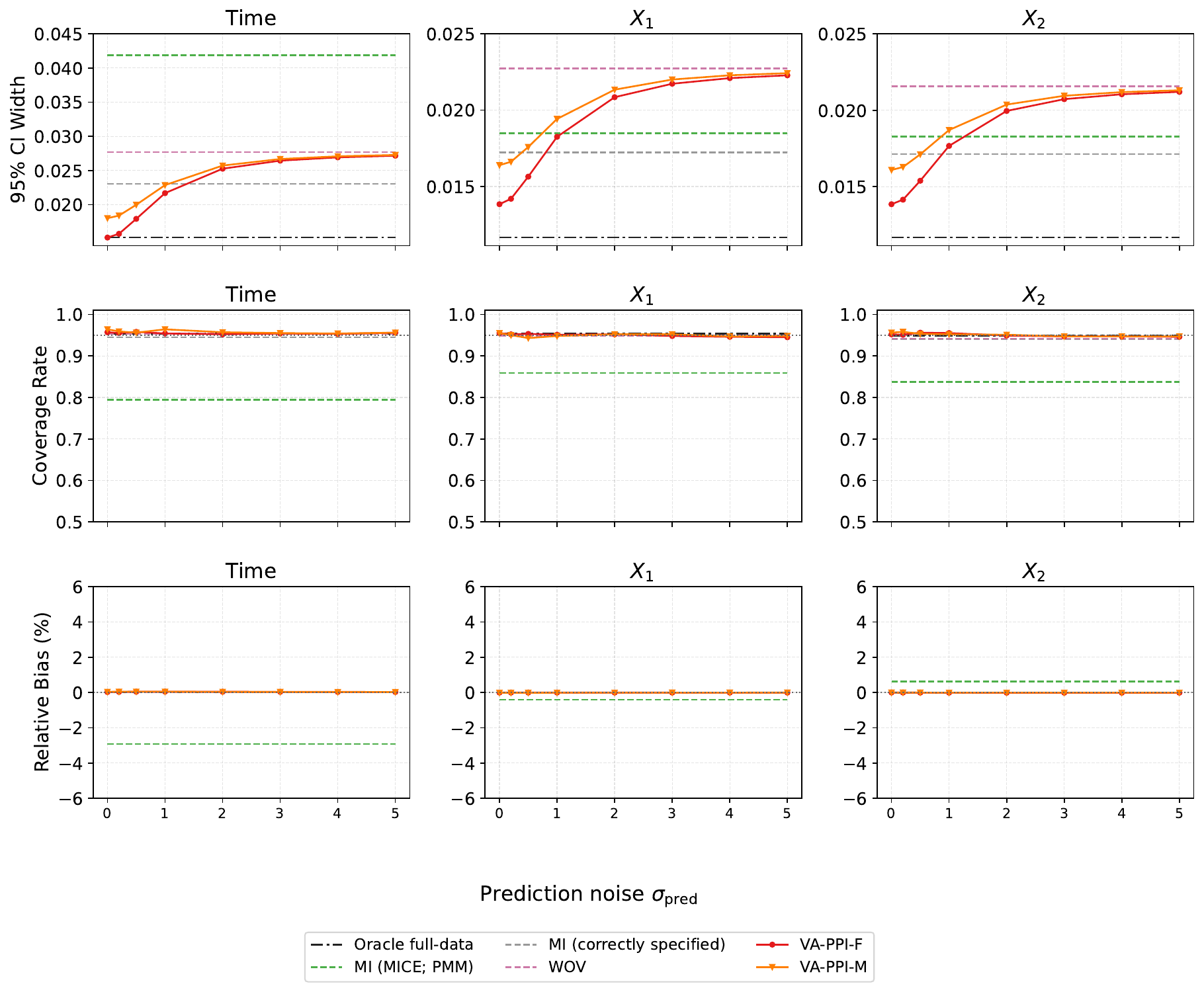}
\caption{Simulation I results by prediction noise level ($\sigma_{\mathrm{pred}}$).
Rows show average $95\%$ CI width, empirical coverage, and relative bias.
Methods that do not use predictions appear as horizontal lines.}
\label{fig:sim1}
\end{figure}

\paragraph{Results.}
Two main take-aways follow from Figure~\ref{fig:sim1}. First, simulation results corroborate our theoretical studies. We observe negligible relative bias (bottom row) and nominal $95\%$ coverage (second row) for VA-PPI estimators under distinct levels of $\sigma_{\mathrm{pred}}$. On efficiency gain, the top row of Figure~\ref{fig:sim1} shows that VA-PPI-F achieves a maximum of $36$--$45\%$ CI width reduction relative to the WOV base estimator that does not use any predictions; the CIs shorten by up to $25$--$35\%$ for VA-PPI-M relative to WOV estimators. The gap between VA-PPI and WOV estimators narrows as prediction quality deteriorates.
Second, compared to the correctly specified MI (not using predictions), VA-PPI estimators have lower variances under good predictions.
With poor predictions, VA-PPI can have wider CIs than the correctly specified MI because the augmentation becomes ineffective and VA-PPI approaches WOV, which ignores $\bX_{it}$ at visits where $Y_{it}$ is missing, whereas the correctly specified MI has the lowest theoretical variance without external information.
In practice, MI under misspecified or restrictive imputation models, such as the commonly used MICE with PMM, is biased, unlike VA-PPI estimators. Under conditionally biased predictions (Supplementary Figure~\ref{supp-fig:va-bias}), both VA-PPI estimators retain negligible  bias and near-nominal $95\%$ coverage across the examined values of $\lambda$, and their intervals approach those of WOV as $\lambda$ increases while remaining shorter. As $n$ increases, bias approaches zero and coverage approaches the nominal $95\%$ level, and the gains over WOV persist (Supplementary Figure~\ref{supp-fig:va-n}).

\subsection{Simulation II: performance under different decompositions} \label{sec:sim2}

\paragraph{Design.}
Simulation II focuses on evaluating VA-PPI for non-singleton visit set decomposition and compares two user-specified decompositions during analysis based on VA-PPI.
Mimicking a chronic kidney disease cohort, the target is the annual decline of the estimated glomerular filtration rate (eGFR) and how this decline differs by a treatment $A_i\sim\operatorname{Bernoulli}(0.5)$ and a baseline risk factor $Z_i\sim N(0,1)$.
We generate $n=50{,}000$ patients with a baseline measurement at $t=1$, observed by design, and four annual follow-up visits at $t=2,\ldots,5$.
With $\bm x_i=(1,A_i,Z_i)^\top$, the outcomes follow $Y_{it}=90-5Z_i+(t-1)\bm x_i^\top\theta_0+b_i+\varepsilon_{it}$ with $\theta_0=(-2,0.8,-0.5)^\top$ and $b_i\sim N(0,5^2)$: the reference decline is two units per year, treatment attenuates it by $0.8$, and a one-standard-deviation increase in baseline risk accelerates it by $0.5$.
To mimic occasional aberrant measurements, the errors $\varepsilon_{it}$ follow a contaminated normal distribution, in which about $5\%$ of the errors have four times the standard deviation of the others.
Follow-up visits are observed under sequential MAR, depending on treatment, baseline risk, and the previously observed eGFR.
Predictions are $\widetilde Y_{it}=Y_{it}+e_{it}^{\mathrm{pred}}$ with independent $e_{it}^{\mathrm{pred}}\sim N(0,\sigma_{\mathrm{pred}}^2)$, with $\sigma_{\mathrm{pred}}$ from 0 to 8, against a  marginal standard deviation $4$ of $\varepsilon_{it}$.

To limit the influence of aberrant measurements, we estimate $\theta_0$ by a smoothed median regression of the within-subject pairwise slopes $S_{its}=(Y_{is}-Y_{it})/(s-t)$ on $\bm x_i$,
\(
\Psi_i(\theta)=\sum_{1\le t<s\le 5}\bm x_i\left[2\Phi\left\{\frac{S_{its}-\bm x_i^\top\theta}{h_{\mathrm{bw}}}\right\}-1\right],
\)
with $h_{\mathrm{bw}}=0.75$, where $\Phi$ is the standard normal distribution function.
The patient-specific level $90-5Z_i+b_i$ cancels in $S_{its}$, and $\Psi_i$ is visit-set additive with the ten pairs of visits as visit sets, but not single-visit additive.

We compute WOV, VA-PPI-F, and VA-PPI-M under two decompositions of $\Psi_i$: 1) doubleton visit sets, giving pairwise WOV (pink dashed line), VA-PPI-F (red circles), and VA-PPI-M (orange triangles); and 2) the whole trajectory, under which WOV is the WCC estimator (brown dashed line), with VA-PPI-F (dark blue circles) and VA-PPI-M (light blue triangles).
We write i) and ii) for VA-PPI-F and VA-PPI-M, so that, for example, (1-i) is pairwise VA-PPI-F.
We compare them with MICE with PMM (green dashed line), the correctly specified MI (grey dashed line), and an oracle full-data benchmark (black dash-dotted line).
Under doubleton visit sets, $\mfM$ contains the rules of $(1,0)$, $(0,1)$, and $(0,0)$ and the rule $\mfr^\circ$, which assigns $(1,0)$ to the pairs containing the baseline and $(0,0)$ to the others, so $K=4$ (Table~\ref{tab:masking-example}(a)); under the whole trajectory, $K=15$.
Details are given in Supplementary Section~\ref{supp-sec:supp-simulation2}.

\paragraph{Results.}

All six WOV and VA-PPI estimators have negligible relative bias and near-nominal $95\%$ coverage across prediction-noise levels, whereas MICE with PMM is biased and undercovers.
First, comparing (1-i) and (2-i), the whole-trajectory based VA-PPI is generally less efficient than the pairwise visit set based VA-PPI. For example, pairwise VA-PPI-F has intervals $6$--$8\%$ shorter than the whole-trajectory VA-PPI-F at $\sigma_{\mathrm{pred}}=0.5$, and $22$--$25\%$ shorter at $\sigma_{\mathrm{pred}}=3$. Most of the gain comes from the base estimator, because pairs of observed visits from incomplete trajectories enter the pairwise WOV but not WCC; the pairwise WOV intervals are $48$--$53\%$ shorter than those of WCC. As prediction quality deteriorates, the intervals from both estimators widen. However, the pairwise VA-PPI keeps narrower valid intervals and is preferred.  Even with poor predictions, whole-trajectory VA-PPI intervals remain much shorter than WCC intervals, because the contrasts bring in the incomplete trajectories.

Second, VA-PPI-M and VA-PPI-F have similar interval lengths under both decompositions, except with nearly perfect predictions, where VA-PPI-F has shorter intervals. This is because under $\mfr^\circ$, its filtered reference uses every subject in constructing the reference estimator while VA-PPI-M does not, which lets VA-PPI-F approach full-data efficiency (Proposition~\ref{prop:aipw}(iii)).
Pairwise VA-PPI-M (1-ii) has narrower intervals than whole-trajectory VA-PPI-M (2-ii) at every noise level.

\begin{figure}[htbp]
\centering
\includegraphics[width=\textwidth,alt={Line plots of average 95 percent confidence interval width, empirical coverage, and relative bias for the control slope, treatment effect, and risk-factor effect against the prediction-noise standard deviation in Simulation II, comparing pairwise and whole-trajectory WOV, VA-PPI-F, and VA-PPI-M with two multiple imputation methods and the full-data oracle.}]{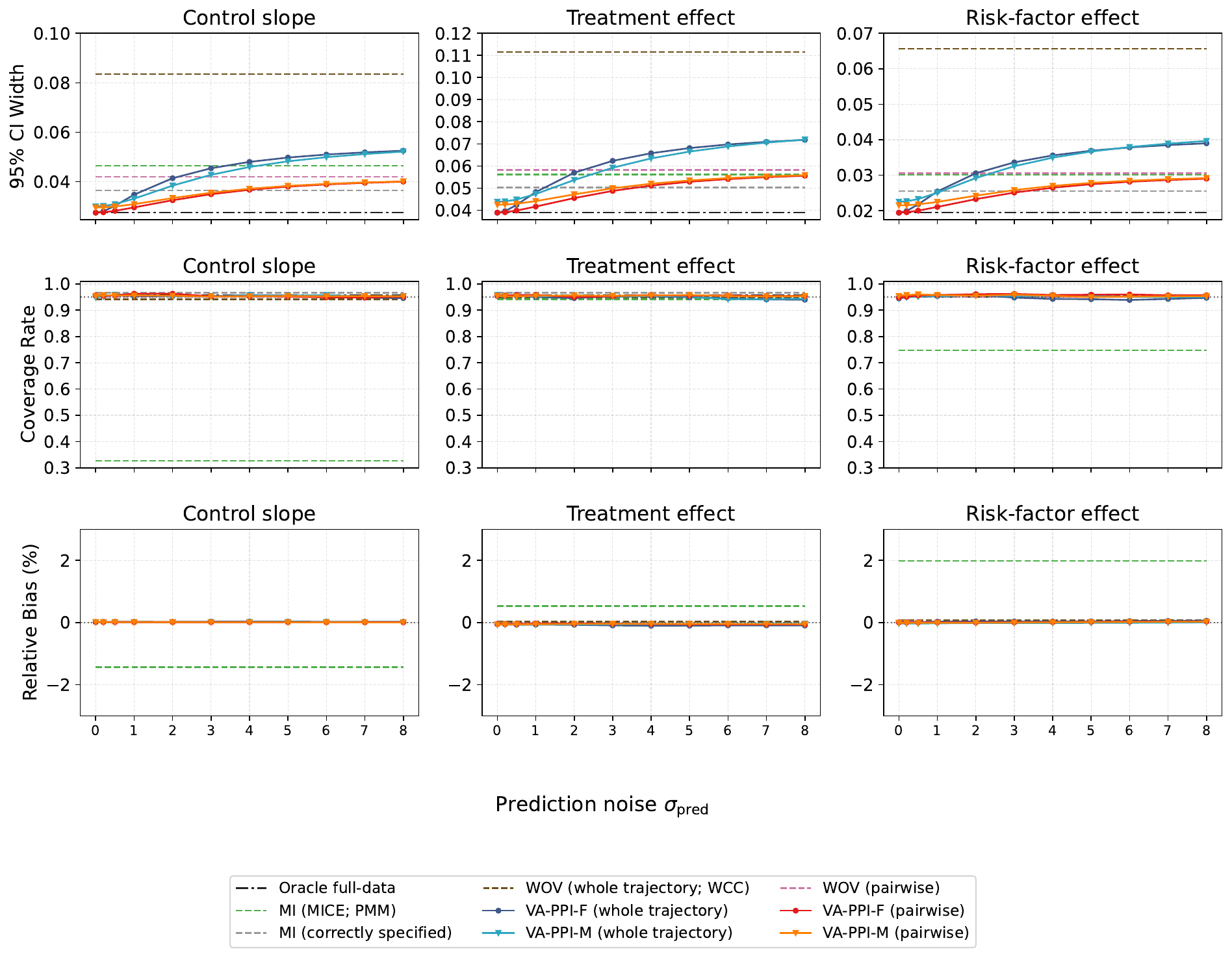}
\caption{Simulation II results under varying levels of prediction noise SD $\sigma_{\mathrm{pred}}$.
Rows show average $95\%$ CI width, empirical coverage, and relative bias.
Pairwise and whole-trajectory estimators use doubleton visit sets and the whole trajectory, respectively.
Methods that do not use predictions appear as horizontal lines.}
\label{fig:sim2-main}
\end{figure}

\section{Analysis of Intern Health Study Data}
\label{sec:real-data}

\paragraph{Data and analysis.}
The multi-year Intern Health Study follows US first-year training physicians, assessing depressive symptoms before internship and quarterly during the internship year \citep{sen2010,fang2022}.
We analyze Patient Health Questionnaire-9 (PHQ-9) scores, ranging from 0 to 27, at baseline (BL) and four quarterly visits (Q1--Q4) in 910 participants from the 2024 cohort with complete baseline covariates.
Baseline PHQ-9 scores are observed for 806 participants; overall, 2,749 of 4,550 scheduled measurements are observed, and 290 participants responded to all five surveys.

To describe how depressive symptoms change after internship start and vary by sex and specialty (surgical vs.\ nonsurgical), we fit the marginal linear mean model
\[
\begin{aligned}
\text{PHQ-9} \sim{} & \II(\text{post-internship-start}) + \text{quarter index} + \II(\text{history of depression}) \\
&{}+ \text{neuroticism score} + \text{age} + \text{sex} + \text{ethnicity} + \text{specialty} \\
&{}+ \II(\text{post-internship-start})\times\text{sex} + \II(\text{post-internship-start})\times\text{specialty},
\end{aligned}
\]
where $\II(\text{post-internship-start})$ is 0 at BL and 1 at Q1--Q4, the quarter index is coded 0 at BL and 1--4 at Q1--Q4, and the remaining covariates are measured at baseline.
For each sex-by-specialty subgroup, we report the adjusted post-internship-start level shift obtained by combining the post-internship-start indicator coefficient with the applicable interaction coefficients, excluding the linear time contribution.

Visit-specific observation probabilities are estimated using ridge logistic models with a fixed penalty and predictors comprising baseline covariates, observed histories, and current mood and sleep-related summary variables.
At follow-up visits, the mood and sleep summaries come from data streams separate from PHQ-9 questionnaire completion and can therefore provide information when PHQ-9 scores are missing.
Gradient-boosting models trained on the 2021--2023 cohorts use the same information to provide PHQ-9 predictions for the 2024 analytic cohort, with $R^2=0.43$ on the observed 2024 outcomes.
The prediction models are held fixed during inference.
These predictions satisfy Assumption~\ref{assump:prediction-inputs}: the single-visit predictions use the observed history and the passive summaries, which are recorded regardless of PHQ-9 completion, and the whole-trajectory predictions are recomputed for each retained pattern from the history masked to that pattern (Supplementary Section~\ref{supp-sec:supp-real-data-prediction}).

We compare seven estimators: WOV, VA-PPI-F, and VA-PPI-M under each of two decompositions, singleton visit sets and the whole trajectory, and MICE with PMM using $20$ imputations.
The single-visit estimators use working independence, and the whole-trajectory estimators and MICE use exchangeable working correlation.
Under the whole trajectory, WOV is the WCC estimator, and of the $31$ possible incomplete response patterns in $\cR_1^*$, $\cR_1$ keeps the three followed by at least $40$ participants, which cover $62\%$ of the participants with incomplete trajectories (Section~\ref{sec:augmentation}).
Inference assumes sequential MAR, positivity, and correct observation-model specification.
Analytic CIs account for uncertainty in the estimated observation-model coefficients.
Supplementary Section~\ref{supp-sec:supp-real-data} gives the response rates and patterns (Tables~\ref{supp-tab:supp-real-data-visits} and~\ref{supp-tab:supp-real-data-patterns}), the observation- and prediction-model specifications, and the implementation of inference.

\paragraph{Results.}

\begin{figure}[htbp]
\centering
\includegraphics[width=\textwidth,alt={Point estimates and 95 percent confidence intervals of the adjusted post-internship-start shift in PHQ-9 scores for four sex-by-specialty subgroups under seven estimators in the Intern Health Study.}]{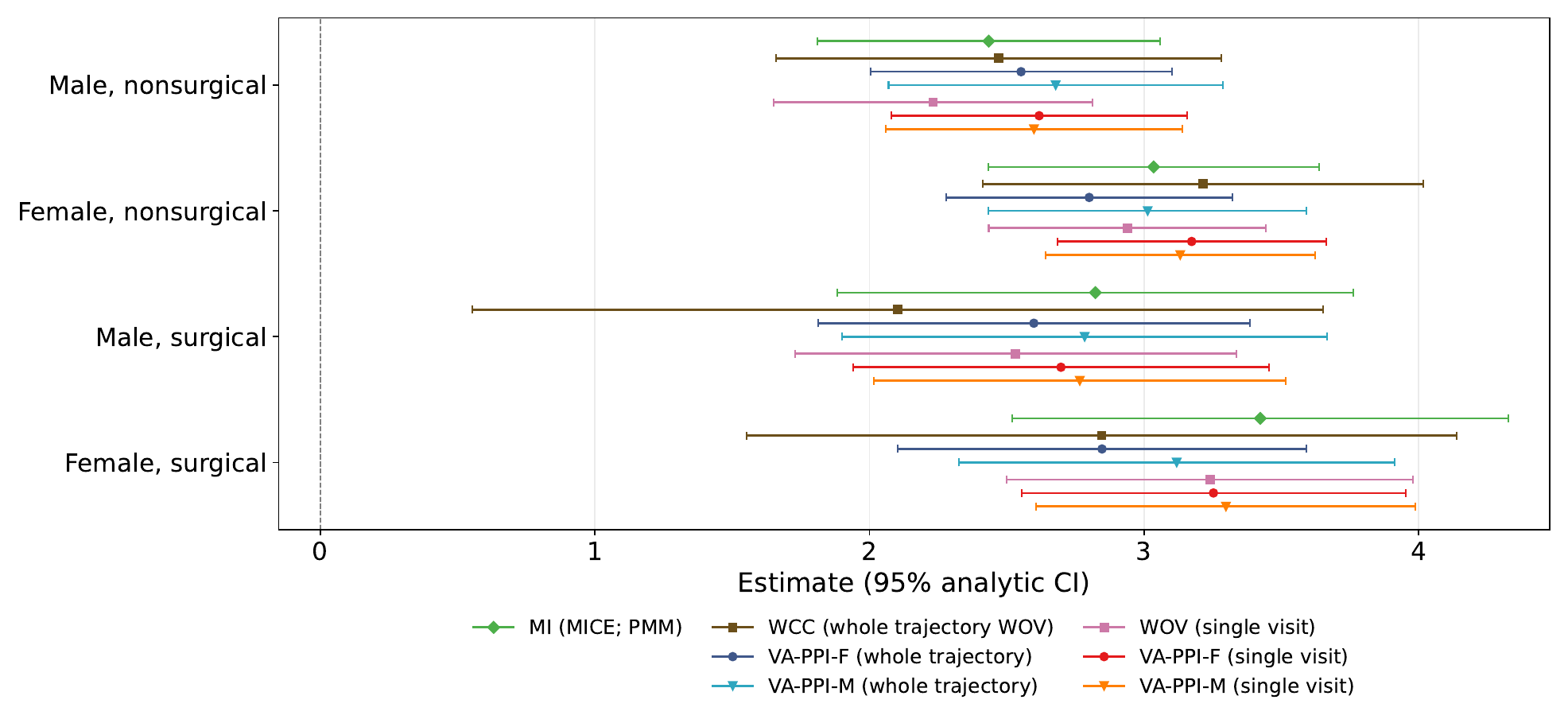}
\caption{Intern Health Study data results: adjusted post-internship-start level shifts and analytic 95\% CIs by sex and specialty for seven estimators.}
\label{fig:real-data-indicator}
\end{figure}

Figure~\ref{fig:real-data-indicator} shows positive adjusted post-internship-start level shifts in all four sex-by-specialty subgroups, with 95\% CIs excluding zero under all seven methods, indicating higher depressive symptom levels after entry into internship.
The four VA-PPI estimators give shifts of approximately $2.55$--$3.30$ PHQ-9 points.
Within each specialty, all methods estimate a larger shift for female than male interns.
The post-internship-start-by-sex interaction CI excludes zero under single-visit WOV and MICE with PMM, and the post-internship-start-by-specialty interaction CI includes zero under all methods.

The methods agree closely: in every subgroup, each CI contains the point estimates of all seven methods; they differ mainly in precision.
The single-visit VA-PPI estimators give the two shortest CIs in each subgroup.
Their CIs are approximately $33$--$52\%$ shorter than those of WCC, $14$--$24\%$ shorter than those of MICE with PMM, $3$--$7\%$ shorter than those of single-visit WOV, and $2$--$7\%$ and $11$--$16\%$ shorter than those of whole-trajectory VA-PPI-F and VA-PPI-M, respectively.
Whole-trajectory VA-PPI-F and VA-PPI-M also improve on both WCC and MICE with PMM, with CIs approximately $32$--$49\%$ and $25$--$43\%$ shorter than those of WCC and $12$--$18\%$ and $2$--$12\%$ shorter than those of MICE, respectively.
Thus, VA-PPI provides more precise estimates of the subgroup-specific shifts while retaining the overall finding of higher depressive symptom levels following entry into internship.
No method detects a statistically significant linear time trend after entry into internship, and higher baseline neuroticism scores are significantly associated with higher PHQ-9 scores under all methods.
Supplementary Figure~\ref{supp-fig:real-data-coefficients} gives all coefficient estimates and CIs, including the interaction coefficients.

\section{Discussion}
\label{sec:discussion}

Our VA-PPI framework is designed for prediction-based inference in longitudinal studies with intermittently missing outcomes.
Its key technical device is to keep subjects as the independent units while weighting and augmenting the estimating function over sets of visits, so that every fully observed visit set contributes to a base estimator, and predictions enter only through centered contrasts. Because the estimand is fixed by the
analyst's estimating function rather than by the prediction model, validity does not depend on how well a model trained elsewhere transfers, even when its errors differ across subgroups, and predictions can be used without first validating them in the local population, which itself may be complicated by missingness. Connecting to prior literature on planned missingness designs, our framework also provides valid analysis for longitudinal versions of two-method measurement designs \citep{graham2006planned, garnier2014two}, which measure a costly or burdensome outcome at randomly selected visits and an inexpensive proxy at every visit; the selection probability may depend on the observed history and predictions computed from it, as in active statistical inference \citep{zrnic2024active}, and Assumption~\ref{def:seq_mar} then holds by design.

Applying VA-PPI requires two choices made in advance: a decomposition of the estimating function and a set of masking rules. Every choice yields valid inference, but their efficiency can differ.
For the decomposition, in our simulations, the finest decomposition and the whole trajectory both attained full-data efficiency with perfect predictions, whereas the finest decomposition was more efficient as prediction quality deteriorated.
For the masking rules, we applied the same masking pattern to every visit set where it is admissible, so that every missing outcome enters some contrast when each $\cR_j$ contains the incomplete patterns observed on $\cI_j$, and added one rule that masks all partially observed visits, so that VA-PPI-F attains full-data efficiency with perfect predictions when $\underline{\br}_j\in\cR_j$ (Proposition~\ref{prop:aipw}(iii)). A separate contrast for each visit set and admissible pattern minimizes the asymptotic variance for a given decomposition, but its dimension grows with the number of visit sets, and the estimated augmentation coefficient matrices become unstable in finite samples when some patterns are rare. The sets $\cR_j$ can also be chosen to exclude rare observed response patterns, as in our application.
Since the quality of the predictions is often unknown, we suggest the finest decomposition with these rules as a default, while an optimal data-driven choice of decomposition and masking rules remains an open question.

Three extensions can further improve the utility and broaden the scope of the proposed framework. The first direction concerns the number and timing of visits. In studies with many visits, the proposed VA-PPI has the desirable feature that the number of prediction contrasts and the number of visit-specific observation probabilities in each visit-set weight are determined by the sizes of the visit sets rather than by the total number of visits.
Additional visits therefore add contributions without enlarging the augmentation, and VA-PPI remains tractable provided that the observation probabilities are well estimated.
The main difficulty then shifts to modeling these probabilities, which condition on increasingly long histories, and flexible machine-learning estimation is a natural approach. Like other weighting methods, VA-PPI relies on sequential MAR and on correctly specified observation models, the latter of which the doubly robust extension partially relaxes.
With irregular or subject-specific visit schedules, the observation process combines whether a visit occurs and whether the outcome is recorded at that visit; these two processes could be modeled separately and combined into observation weights \citep{lin2004}.

The second direction of extension concerns the predictions and the covariates.
Our theory conditions on the fitted prediction rules, which are trained on external data in our application.
When only the analytic cohort is available, subject-level cross-fitting could allow prediction models to be trained within the same cohort, with subjects divided into folds that keep each subject's visits together and predictions for each fold generated by models trained on the remaining folds.
Valid inference would then require suitable stability conditions for the learned predictions and variance estimation for the cross-fitted estimator \citep{zrnic2024cross}.
Allowing covariates, in addition to outcomes, to be missing would further broaden the applicability of the framework.

Finally, the framework could extend to spatial data, with locations in place of visits \citep{salerno2026spatially}.
Many spatial estimating functions are sums of contributions over nearby locations, such as pairwise composite likelihoods, and external predictions, for example from satellite data, are often available where measurements are missing.
Since spatial data lack the natural ordering of visits, such an extension would require a different observation model, such as logistic models with conditional autoregressive random effects, and variance estimation accounting for dependence across locations.
When independent subjects each contribute measurements at common spatial grids, as in neuroimaging studies, much of the current framework would carry over.
We leave these directions for future work.

\section*{Acknowledgment}
\label{sec:acknowledgement}

We gratefully acknowledge the Intern Health Study (\texttt{https://www.internhealthstudy.org/}) participants and study investigators and research staff for their time and contributions, without whom this research would not have been possible. We also thank the study PI (Srijan Sen) and data lead (Yu Fang) for making the data available for conducting the research presented here. This work was partly supported through a Patient-Centered Outcomes Research Institute (PCORI) Project Program Award (ME-2025C1-44006). All statements in this report, including its findings and conclusions, are solely those of the authors and do not necessarily represent the views of the PCORI, its Board of Governors or Methodology Committee. \textit{Conflict of Interest}: None.

\section*{Declaration of Generative AI Use}
Generative AI tools (GPT 6 Astra, GPT 6 Sol, GPT 6.1 Sol, and Claude Opus 5.5) were used to assist with the implementation of the simulation studies and the Intern Health Study analysis, and with language editing of the manuscript.

\singlespacing

\clearpage
\etocdepthtag.toc{mtsupp}
\setcounter{section}{0}
\renewcommand{\thesection}{S\arabic{section}}
\renewcommand{\theHsection}{S\arabic{section}}
\makeatletter
\@for\@suppcnt:=equation,theorem,lemma,corollary,proposition,remark,assumption,definition,figure,table,algorithm\do{%
  \setcounter{\@suppcnt}{0}%
  \expandafter\edef\csname the\@suppcnt\endcsname{S\noexpand\arabic{\@suppcnt}}%
  \expandafter\edef\csname theH\@suppcnt\endcsname{S\noexpand\arabic{\@suppcnt}}}
\makeatother
\setlength{\emergencystretch}{2em}
\spacingset{1}
\begin{center}
{\Large\bfseries Supplementary Material for ``Longitudinal Prediction-Powered Inference''}
\end{center}
\pdfbookmark[0]{Supplementary Material}{supplementary-material}
\noindent
These Supplementary Materials provide the notation, regularity conditions, and proofs supporting the main manuscript, together with simulation specifications and additional methods and results for the Intern Health Study. Unless stated otherwise, inference is conditional on the fitted prediction rules, and subjects are the independent sampling units.
\etocsettagdepth{mtmain}{none}
\etocsettagdepth{mtsupp}{subsubsection}
\tableofcontents
\clearpage
\spacingset{1.2}

\section{Glossary of key notation}
\label{supp-sec:supp-glossary}

\begin{longtable}{@{}p{0.30\textwidth}p{0.65\textwidth}@{}}
\caption{Principal quantities used in the main manuscript and these materials.}\label{supp-tab:supp-notation}\\
\toprule Quantity & Meaning \\ \midrule
\endfirsthead
\toprule Quantity & Meaning \\ \midrule
\endhead
\bottomrule\endfoot
\multicolumn{2}{@{}l}{\emph{Data and target}}\\
$n,T,d,\kappa$; $\bY_i,\Xb_i,\bR_i$ & Numbers of subjects, scheduled visits, target parameters, and fully observed variables per visit; outcome trajectory, fully observed information $\Xb_i=\{\bX_{it}\}_{t=1}^T$ with $\bX_{it}=(X_{it}^{(1)},\ldots,X_{it}^{(\kappa)})^\top$, and response indicators.\\
$\mathcal T,\mathcal T_1,\mathcal T_*,\mathcal T_0$ & Scheduled, structurally observed, partially observed, and structurally missing visits; the main framework has $\mathcal T_0=\varnothing$ (Section~\ref{supp-sec:supp-structurally-missing}).\\
$\mathcal H_{it}^{\mathrm{obs}},\mathcal F_{it}$ & Observed history, with covariates through visit $t$ and response indicators and observed outcomes before $t$; full data and response indicators before $t$, used in the proofs (Section~\ref{supp-sec:supp-recovery}).\\
$\Psi_i,\psi_{ij},\psi_i^{\mathrm{nv}}$; $\theta_0,\widehat\theta_{\mathrm{full}}$ & Full-data estimating function $\Psi_i(\theta)=\Psi(\bY_i,\Xb_i;\theta)$, its visit-set contributions ($\psi_{it}$ for singleton visit sets), and its non-visit contribution; its population root and the full-data Z-estimator.\\
\addlinespace
\multicolumn{2}{@{}l}{\emph{Decomposition, observation model, and weights}}\\
$\mathcal I_j,J,c_j,t_s$; $\bY_i^{(j)},\bR_i^{(j)}$ & Visit sets and their number (Definition~\ref{def:visit_additive}), with $J=T$ and $\mathcal I_t=\{t\}$ for singleton visit sets; size and $s$th visit of $\mathcal I_j=\{t_1<\cdots<t_{c_j}\}$; outcomes and response pattern at the visits of $\mathcal I_j$.\\
$p_{it},\widehat p_{it}$; $\alpha,\alpha_0,\mathcal S_i$ & True and fitted observation probabilities; stacked observation-model parameter, its true value, and stacked estimating function, all in $\R^q$, with visit-specific components $\alpha_t,\alpha_{0t},s_{it}\in\R^{q_t}$ and $q=\sum_{t\in\mathcal T_*}q_t$.\\
$w_{ij}^{\mathrm{obs}}$; $w_{ij,\ell}^{(\br)}$ & Observed weight $\prod_{t\in\mathcal I_j}R_{it}/p_{it}$; filtered ($\ell=\mathrm F$) and missing-exact ($\ell=\mathrm M$) weights of the masked contribution under $\br$.\\
$\Psi_i^{\mathrm{WOV}},\widehat\theta_{\WOV},\widehat\theta_{\mathrm{WCC}}$ & Weighted observed visit-set estimating function and base estimator; weighted complete-case estimator, which is WOV under the whole trajectory.\\
\addlinespace
\multicolumn{2}{@{}l}{\emph{Masking, predictions, and references}}\\
$\br,\mathcal R_j^*,\mathcal R_j,\mathcal R$; $\underline{\br}_j,\preceq$ & Response pattern on a visit set; incomplete patterns of $\mathcal I_j$ that keep its structurally observed visits; pre-specified admissible patterns $\mathcal R_j\subseteq\mathcal R_j^*$; $\mathcal R=\bigcup_j\mathcal R_j$; the pattern that masks every partially observed visit of $\mathcal I_j$, the unique least element of $\mathcal R_j^*$; partial order with $\br\preceq\br'$ if $r_s\le r'_s$ for every $s$.\\
$\mathfrak r,\mathfrak r_j,\mathfrak r_{jt}$; $\mathfrak r^\circ$; $\mathfrak M,K$ & Masking rule, the pattern in $\mathcal R_j$ that it assigns to $\mathcal I_j$ or inadmissibility, and the entry $r_s$ of $\br=\mathfrak r_j$ at $t=t_s$; the rule with candidate $\underline{\br}_j$ on every $\mathcal I_j$, inadmissible where $\underline{\br}_j\notin\mathcal R_j$; set of distinct rules with at least one admissible $\mathfrak r_j$, and its size.\\
$\widetilde{\bY}_i,\widetilde Y_{it}$; $\widetilde\psi_{ij}^{(\br)},\widetilde\psi_{ij}$; $u^\dagger$ & Predictions; masked contribution of $\mathcal I_j$ under $\br$, with predictions at the masked visits, and the contribution with all outcomes in $\mathcal I_j$ predicted; earliest visit of $\mathcal I_j$ masked under $\br$ (Assumption~\ref{assump:prediction-inputs}).\\
$\ell$; $\widetilde\Psi_{i\mathfrak r}^{\mathrm{obs}},\widetilde\Psi_{i\mathfrak r}^{\ell}$; $\gamma_{\mathfrak r,0},\widehat\gamma_{\mathfrak r,\mathrm{obs}},\widehat\gamma_{\mathfrak r,\ell}$ & Reference index $\ell\in\{\mathrm F,\mathrm M\}$ for the filtered and missing-exact references, labelling VA-PPI-F and VA-PPI-M; observed and $\ell$ reference estimating functions of rule $\mathfrak r$; their common population root, which need not equal $\theta_0$, and the corresponding estimators.\\
$\widehat\Delta_{\mathfrak r,\ell},\widehat\Delta_\ell$; $\widehat W_\ell,\widehat\theta_{\mathrm{VA\mbox{-}PPI},\ell}$ & Contrast $\widehat\gamma_{\mathfrak r,\mathrm{obs}}-\widehat\gamma_{\mathfrak r,\ell}$ and its stack over $\mathfrak r\in\mathfrak M$ in $\R^{dK}$; $d\times dK$ augmentation matrix and VA-PPI estimator.\\
\addlinespace
\multicolumn{2}{@{}l}{\emph{Asymptotics and AIPW}}\\
$\mathcal Z_{i,\vartheta},\varphi_{i,\vartheta}$; $\mathcal A_\vartheta,\mathcal B_\vartheta,\mathcal J$ & Subject-level estimating function for parameter $\vartheta$ and its influence function; Jacobians of the estimating function in $\vartheta$ and $\alpha$ and of $\mathcal S_i$ in $\alpha$, of dimensions $d\times d$, $d\times q$, and $q\times q$.\\
$\Sigma_{\theta\theta},\Sigma_{\theta\Delta,\ell},\Sigma_{\Delta\Delta,\ell}$ & Covariance blocks of the influence functions of $\widehat\theta_{\WOV}$ and $\widehat\Delta_\ell$; $\Sigma_\ell(W_\ell)$ is the asymptotic covariance of VA-PPI with augmentation limit $W_\ell$, minimized by $W_\ell^\star=\Sigma_{\theta\Delta,\ell}\Sigma_{\Delta\Delta,\ell}^{-1}$.\\
$\Lambda_2,\Lambda_{\mathrm{VA\mbox{-}PPI},\ell}$; $w_i^{\mathrm{cc}},L_i^0,e_i^{\mathrm{WOV}}$ & Space of augmentation terms, square-integrable functions of the observed data with mean zero given $(\bY_i,\Xb_i)$, and its subspace generated by the VA-PPI contrasts and $\mathcal S_i(\alpha_0)$; complete-case weight, prediction-free augmentation term of WOV, and missing-data variation $\Psi_i^{\mathrm{WOV}}(\theta_0,\alpha_0)-\Psi_i(\theta_0)$ of WOV.\\
\addlinespace
\multicolumn{2}{@{}l}{\emph{Doubly robust extension}}\\
$p_{it}^{\mathrm w},\widehat p_{it}^{\mathrm w}$; $w_{ij}^{\mathrm{obs,w}},\widehat w_{ij}^{\mathrm{obs,w}}$ & Limiting and fitted working observation probabilities, and the observed weights $\prod_{t\in\mathcal I_j}R_{it}/p_{it}^{\mathrm w}$ computed from them.\\
$\mathcal G_{ij},q_{ij}(\mathcal G_{ij};\zeta)$ & Conditioning set and working conditional mean model of $\psi_{ij}$; $\zeta\in\R^d$ is its root-finding argument.\\
$Q_i^{\mathrm{obs}},Q_i^{\mathrm{full}}$; $\widehat\zeta_{\mathrm{obs}},\widehat\zeta_{\mathrm{full}}$ & Observation-weighted and unweighted estimating functions built from $\widehat q$, and their roots; omitted when the additional correction is unnecessary.\\
$\widehat\theta_{\mathrm{DRB}},W_{\mathrm{DR},\ell},\widehat\theta_{\mathrm{DR\mbox{-}VA\mbox{-}PPI},\ell}$ & Base estimator with the additional correction, its augmentation matrix, and the DR-VA-PPI estimator.\\
\end{longtable}

The glossary follows the notation of the main manuscript. Additional quantities used in the proofs and simulation studies are defined where they first appear. In simulation sections, $X_{it}^{(1)}$ and $X_{it}^{(2)}$ follow the component notation used in the main manuscript.

\section{Implementation of VA-PPI}
\label{supp-sec:supp-implementation}
Every estimator in VA-PPI solves a weighted estimating equation, so it can be computed by any software for weighted Z-estimation, such as weighted GEE, applied to a suitably constructed dataset.
The base estimator $\widehat\theta_{\WOV}$ is the weighted analysis of the observed visit-set contributions with weights $\widehat w_{ij}^{\mathrm{obs}}$ in \eqref{eq:set-weights}.
For a masking rule $\mathfrak r$, the observed reference estimator and the filtered or missing-exact reference estimator ($\ell\in\{\mathrm F,\mathrm M\}$) are weighted analyses of the same masked dataset $\mathcal D_{\mathfrak r}$, in which the outcomes masked under $\mathfrak r_j$ are replaced by predictions computed for $\mathfrak r_j$ and all outcomes of visit sets with inadmissible $\mathfrak r_j$ are predicted.
The two analyses differ only in their weights, $\widehat w_{ij}^{\mathrm{obs}}$ and $\widehat w_{ij,\ell}^{(\mathfrak r_j)}$ in \eqref{eq:weights_for_refs}, with unit weights for inadmissible $\mathfrak r_j$ and $\psi_i^{\mathrm{nv}}$.
Once the masked datasets are formed, the point estimates require $1+2K$ calls to the software.

Unlike in cross-sectional PPI, where the labeled and unlabeled samples are disjoint and their estimators independent, the same subject enters WOV and several reference estimators, and all of them depend on the shared $\widehat\alpha$.
The covariance blocks therefore cannot be assembled from separate variance estimates.
They are the empirical covariances \eqref{supp-eq:empirical-covariances} of the subject-level influence functions \eqref{supp-eq:sample-component-if}, which require the subject-level estimating functions and their derivatives in the parameter and in $\alpha$, computed analytically or numerically.
Algorithm~\ref{supp-alg:vappi} summarizes these steps.

\begin{algorithm}[htbp]
\caption{Computing $\widehat\theta_{\mathrm{VA\mbox{-}PPI},\ell}$ and its variance estimate with existing weighted Z-estimation software}
\label{supp-alg:vappi}
\begin{algorithmic}[1]
\Require Data $\{(\bY_i^{\mathrm{obs}},\bR_i,\Xb_i)\}_{i=1}^n$; the finest visit sets $\{\mathcal I_j\}_{j=1}^J$ of $\Psi_i$, with $\psi_{ij}$ and $\psi_i^{\mathrm{nv}}$; $\mathcal R_j\subseteq\mathcal R_j^*$, the patterns followed by at least a fixed number of subjects; observation models $p_{it}(\alpha_t)$ for $t\in\mathcal T_*$, such as logistic regressions on $\mathcal H_{it}^{\mathrm{obs}}$; prediction rules satisfying Assumption~\ref{assump:prediction-inputs}; $\ell\in\{\mathrm F,\mathrm M\}$; and a weighted Z-estimation routine $f(\text{data};\text{weights})$.
\State $\widehat\alpha\gets$ root of $\sum_i\mathcal S_i(\alpha)=0$, and $\widehat p_{it}\gets p_{it}(\widehat\alpha_t)$, with $\widehat p_{it}=1$ for $t\in\mathcal T_1$.
\State $\widehat\theta_{\WOV}\gets f\bigl(\mathcal D_{\mathrm{obs}};\ \widehat w_{ij}^{\mathrm{obs}}\bigr)$, where $\mathcal D_{\mathrm{obs}}$ holds the observed visit-set contributions.
\State $\mathfrak M\gets$ one rule for each $\br\in\bigcup_j\mathcal R_j$, applied to every $\mathcal I_j$ where it is admissible, and $\mathfrak r^\circ$; drop duplicates and rules with no admissible $\mathfrak r_j$.
\For{each $\mathfrak r\in\mathfrak M$}
  \State Form $\mathcal D_{\mathfrak r}$: for each subject with $\mathfrak r_j\preceq\bR_i^{(j)}$, replace the outcomes masked under $\mathfrak r_j$ by predictions computed for $\mathfrak r_j$; predict all outcomes of $\mathcal I_j$ with inadmissible $\mathfrak r_j$.
  \State $\widehat\gamma_{\mathfrak r,\mathrm{obs}}\gets f\bigl(\mathcal D_{\mathfrak r};\ \widehat w_{ij}^{\mathrm{obs}}\bigr)$ and $\widehat\gamma_{\mathfrak r,\ell}\gets f\bigl(\mathcal D_{\mathfrak r};\ \widehat w_{ij,\ell}^{(\mathfrak r_j)}\bigr)$.
  \State $\widehat\Delta_{\mathfrak r,\ell}\gets\widehat\gamma_{\mathfrak r,\mathrm{obs}}-\widehat\gamma_{\mathfrak r,\ell}$.
\EndFor
\State $\widehat\varphi_{i,\theta},\widehat\varphi_{i,\Delta_\ell}\gets$ influence functions \eqref{supp-eq:sample-component-if}.
\State $\widehat W_\ell\gets\widehat\Sigma_{\theta\Delta,\ell}\widehat\Sigma_{\Delta\Delta,\ell}^{+}$ from \eqref{supp-eq:empirical-covariances}.
\State $\widehat\theta_{\mathrm{VA\mbox{-}PPI},\ell}\gets\widehat\theta_{\WOV}-\widehat W_\ell\widehat\Delta_\ell$.
\State $\widehat\varphi_{i,\mathrm{VA\mbox{-}PPI},\ell}\gets\widehat\varphi_{i,\theta}-\widehat W_\ell\widehat\varphi_{i,\Delta_\ell}$.
\State $\widehat V_\ell\gets n^{-2}\sum_i\widehat\varphi_{i,\mathrm{VA\mbox{-}PPI},\ell}\widehat\varphi_{i,\mathrm{VA\mbox{-}PPI},\ell}^{\top}$.
\Ensure $\widehat\theta_{\mathrm{VA\mbox{-}PPI},\ell}$, $\widehat V_\ell$, and $95\%$ Wald intervals \eqref{supp-eq:estimated-variance-ci}.
\end{algorithmic}
\end{algorithm}

For singleton visit sets without structurally observed visits, $\mathfrak M$ contains only the rule $((0),\ldots,(0))$, and the filtered and missing-exact weights are $1$ and $(1-R_{it})/(1-\widehat p_{it})$.
The DR extension replaces $\widehat\theta_{\WOV}$ by $\widehat\theta_{\mathrm{DRB}}$ and $\widehat\varphi_{i,\theta}$ by $\widehat\varphi_{i,\mathrm{DRB}}$ (Section~\ref{supp-sec:supp-dr}).

\section{Proofs}
\label{supp-sec:supp-main-proofs}
Unprefixed lemma, theorem, and corollary numbers refer to the main manuscript. Section~\ref{supp-sec:supp-additional-remarks} collects extensions beyond the main theoretical results.
\subsection{Preliminaries on Z-estimation}
\label{supp-sec:supp-regularity}

This section collects standard Z-estimation results, first without \citep[Chapter~5]{van2000asymptotic} and then with estimated nuisance parameters \citep[Section~6]{newey1994large}, stated in the form and notation used in the subsequent proofs.

\subsubsection{Z-estimators}
\label{supp-sec:supp-z-basic}
Let $\vartheta\in\Theta\subset\R^{d_\vartheta}$ be a generic parameter and $Z_i(\vartheta)$ an estimating function that depends on the data of subject $i$.
Write
\[
\mathbb P_nZ(\vartheta)=\frac1n\sum_{i=1}^nZ_i(\vartheta),
\qquad
PZ(\vartheta)=\EE\{Z_i(\vartheta)\}
\]
for the sample and population estimating functions, where $P$ is the common distribution of the subjects' data. Let $\vartheta_0$ solve $PZ(\vartheta)=0$, and let $\widehat\vartheta$ approximately solve $\mathbb P_nZ(\vartheta)=0$. The dimension $d_\vartheta$ is fixed.

\begin{assumption}[Identification and uniform convergence]
\label{supp-ass:identification}
The data are independent and identically distributed across subjects; dependence among visits within each subject is allowed.
Let $\Theta$ be compact, with $\vartheta_0$ in its interior, and suppose $PZ(\vartheta)$ is continuous in $\vartheta\in\Theta$.
For every $\epsilon>0$, identification requires
\[
\delta_\epsilon
=\inf_{\substack{\vartheta\in\Theta\\\|\vartheta-\vartheta_0\|\ge\epsilon}}
\|PZ(\vartheta)\|>0.
\]
The sample estimating function satisfies
\[
\sup_{\vartheta\in\Theta}
\|\mathbb P_nZ(\vartheta)-PZ(\vartheta)\|
\xrightarrow{p}0,
\]
and the selected estimator $\widehat\vartheta\in\Theta$ has residual $\|\mathbb P_nZ(\widehat\vartheta)\|=o_p(1)$.
\end{assumption}

\begin{assumption}[Local expansion and moments]
\label{supp-ass:regularity}
The population estimating function $PZ(\vartheta)$ is differentiable at $\vartheta_0$, with nonsingular Jacobian $A=\left.\partial PZ(\vartheta)/\partial\vartheta^{\top}\right|_{\vartheta=\vartheta_0}$, and $\EE\{\|Z_i(\vartheta_0)\|^2\}<\infty$.
The selected estimator has residual $\|\mathbb P_nZ(\widehat\vartheta)\|=o_p(n^{-1/2})$ and admits the local expansion
\[
\mathbb P_nZ(\widehat\vartheta)
=\mathbb P_nZ(\vartheta_0)
+A(\widehat\vartheta-\vartheta_0)+r_n,
\qquad
\|r_n\|=o_p\{n^{-1/2}+\|\widehat\vartheta-\vartheta_0\|\}.
\]
\end{assumption}

Defining $A$ through $PZ(\vartheta)$ covers nonsmooth estimating functions, such as quantile regression in Section~\ref{supp-sec:supp-examples}.
Throughout, $\partial_x$ denotes differentiation with respect to $x^{\top}$ for a parameter $x$, such as $\theta$, $\alpha$, or $\vartheta$.
For smooth estimating functions, the local expansion follows from a mean-value expansion if $\mathbb P_n\partial_\vartheta Z(\vartheta)$ converges uniformly near $\vartheta_0$ to a continuous limit. More generally, given consistency and differentiability of $PZ$ at $\vartheta_0$, the local expansion holds under the Lipschitz condition of \citet[Theorem~5.21]{van2000asymptotic}, or, for non-Lipschitz estimating functions such as quantile regression, under a Donsker and $L_2$-continuity condition \citep[Lemma~19.24]{van2000asymptotic}.
If differentiation and expectation can be interchanged, $A=\EE\{\partial_\vartheta Z_i(\vartheta_0)\}$; this justifies the average-derivative estimates in Section~\ref{supp-sec:supp-influence-functions}, but fails for quantile regression.

\begin{lemma}[Z-estimation; {\citealp[Theorems~5.9 and~5.21]{van2000asymptotic}}]
\label{supp-lem:z-estimation}
Under Assumption~\ref{supp-ass:identification}, $\widehat\vartheta\xrightarrow{p}\vartheta_0$.
If Assumption~\ref{supp-ass:regularity} also holds, then, with $\varphi_i=-A^{-1}Z_i(\vartheta_0)$,
\[
\sqrt n(\widehat\vartheta-\vartheta_0)
=\frac1{\sqrt n}\sum_{i=1}^n\varphi_i+o_p(1)
\rightsquigarrow
N_{d_\vartheta}\!\left(0,
A^{-1}\EE\{Z_i(\vartheta_0)Z_i(\vartheta_0)^{\top}\}A^{-\top}\right).
\]
\end{lemma}
\begin{proof}
Consistency is Theorem~5.9 of \citet{van2000asymptotic}, whose conditions are those of Assumption~\ref{supp-ass:identification}. For the expansion, $\|\mathbb P_nZ(\widehat\vartheta)\|=o_p(n^{-1/2})$ and the local expansion in Assumption~\ref{supp-ass:regularity} give
\begin{equation}
A(\widehat\vartheta-\vartheta_0)
=-\mathbb P_nZ(\vartheta_0)
+o_p(n^{-1/2})+o_p(1)\|\widehat\vartheta-\vartheta_0\|.
\label{supp-eq:supp-z-expansion}
\end{equation}
Since $Z_i(\vartheta_0)$ are iid with mean zero and finite second moment, $\mathbb P_nZ(\vartheta_0)=O_p(n^{-1/2})$ by the central limit theorem, and \eqref{supp-eq:supp-z-expansion} first yields $\|\widehat\vartheta-\vartheta_0\|=O_p(n^{-1/2})$. The last term is then $o_p(n^{-1/2})$, and multiplying by $\sqrt nA^{-1}$ gives the linear expansion; the central limit theorem and Slutsky's theorem give the normal limit, as in the proof of Theorem~5.21 of \citet{van2000asymptotic}.
\end{proof}

\begin{corollary}[Full-data estimator]
\label{supp-cor:full-data}
If the full-data estimating function $\Psi_i$ of Section~\ref{sec:setup} satisfies Assumptions~\ref{supp-ass:identification}--\ref{supp-ass:regularity}, then $\widehat\theta_{\mathrm{full}}\xrightarrow{p}\theta_0$ and
\[
\sqrt n(\widehat\theta_{\mathrm{full}}-\theta_0)
\rightsquigarrow
N_d\!\left(0,
A_{\mathrm{full}}^{-1}\EE\{\Psi_i(\theta_0)\Psi_i(\theta_0)^{\top}\}A_{\mathrm{full}}^{-\top}\right),
\qquad
A_{\mathrm{full}}=\left.\frac{\partial\EE\{\Psi_i(\theta)\}}{\partial\theta^{\top}}\right|_{\theta=\theta_0}.
\]
\end{corollary}
\begin{proof}
Apply Lemma~\ref{supp-lem:z-estimation} with $\vartheta=\theta$ and $Z_i=\Psi_i$.
\end{proof}

\subsubsection{Estimated nuisance parameters}
\label{supp-sec:supp-z-nuisance}
Most estimating functions below also depend on a nuisance parameter $\eta\in\R^{d_\eta}$, such as the observation-model parameter $\alpha$, estimated from the same subjects. Write $Z_i(\vartheta,\eta)$, let $\widehat\eta$ be the estimator of $\eta$, with probability limit $\eta_0$, and let $\widehat\vartheta$ approximately solve $\mathbb P_nZ(\vartheta,\widehat\eta)=0$, with $\vartheta_0$ the root of $PZ(\vartheta,\eta_0)=0$.

\begin{lemma}[Z-estimation with an estimated nuisance parameter]
\label{supp-lem:z-estimation-nuisance}
Let $\mathcal N$ be a neighborhood of $\eta_0$.
The population conditions of Assumptions~\ref{supp-ass:identification}--\ref{supp-ass:regularity} are imposed on $Z_i(\cdot,\eta_0)$, with the nuisance fixed at its limit; the sample conditions are adapted to $\widehat\eta$.
\begin{enumerate}
\item[(a)] \textit{(Consistency.)} Suppose the data are iid across subjects and $\vartheta\mapsto PZ(\vartheta,\eta_0)$ satisfies the compactness, continuity, and identification conditions of Assumption~\ref{supp-ass:identification}. Suppose also that
\begin{enumerate}
\itemlabel{(i)}{supp-cond:nuis-consistency} \emph{Nuisance consistency and vanishing residual:} $\widehat\eta\xrightarrow{p}\eta_0$ and $\|\mathbb P_nZ(\widehat\vartheta,\widehat\eta)\|=o_p(1)$;
\itemlabel{(ii)}{supp-cond:nuis-uniform} \emph{Joint uniform convergence:} $\sup_{\vartheta\in\Theta,\,\eta\in\mathcal N}\|\mathbb P_nZ(\vartheta,\eta)-PZ(\vartheta,\eta)\|\xrightarrow{p}0$;
\itemlabel{(iii)}{supp-cond:nuis-continuity} \emph{Continuity in the nuisance:} $\sup_{\vartheta\in\Theta}\|PZ(\vartheta,\eta)-PZ(\vartheta,\eta_0)\|\to0$ as $\eta\to\eta_0$.
\end{enumerate}
Then $\widehat\vartheta\xrightarrow{p}\vartheta_0$.
\item[(b)] \textit{(Asymptotic normality.)} Suppose further that $Z_i(\cdot,\eta_0)$ satisfies the differentiability, nonsingularity, and moment conditions of Assumption~\ref{supp-ass:regularity}, with Jacobian $A=\partial PZ(\vartheta,\eta_0)/\partial\vartheta^{\top}$ at $\vartheta_0$. Suppose also that
\begin{enumerate}
\itemlabel{(iv)}{supp-cond:nuis-expansion} \emph{Nuisance expansion and residual:} $\sqrt n(\widehat\eta-\eta_0)=n^{-1/2}\sum_i\varphi_{i,\eta}+o_p(1)$ where the $\varphi_{i,\eta}$ are iid, mean-zero, subject-level vectors with finite second moment, and $\|\mathbb P_nZ(\widehat\vartheta,\widehat\eta)\|=o_p(n^{-1/2})$;
\itemlabel{(v)}{supp-cond:nuis-joint} \emph{Joint local expansion:} with $B=\partial PZ(\vartheta_0,\eta)/\partial\eta^{\top}$ at $\eta_0$,
\[
\mathbb P_nZ(\widehat\vartheta,\widehat\eta)
=\mathbb P_nZ(\vartheta_0,\eta_0)
+A(\widehat\vartheta-\vartheta_0)+B(\widehat\eta-\eta_0)+r_n,
\qquad
\|r_n\|=o_p\{n^{-1/2}+\|\widehat\vartheta-\vartheta_0\|\}.
\]
\end{enumerate}
Then
\[
\sqrt n(\widehat\vartheta-\vartheta_0)
=\frac1{\sqrt n}\sum_{i=1}^n\varphi_i+o_p(1),
\qquad
\varphi_i=-A^{-1}\{Z_i(\vartheta_0,\eta_0)+B\varphi_{i,\eta}\},
\]
and $\sqrt n(\widehat\vartheta-\vartheta_0)\rightsquigarrow N_{d_\vartheta}\{0,\EE(\varphi_i\varphi_i^{\top})\}$.
\end{enumerate}
\end{lemma}
Part~(a) is a standard consistency argument. Part~(b) combines the general expansion of \citet[Theorem~5.31]{van2000asymptotic}, in which the nuisance enters through $\sqrt n\,PZ(\vartheta_0,\widehat\eta)$, with the linearization of this term for a finite-dimensional nuisance, which gives the two-step influence function of \citet[Theorem~6.1]{newey1994large}. We give a short proof in the present notation.
\begin{proof}
(a) Since $\widehat\eta$ is estimated from the same subjects, the summands $Z_i(\vartheta,\widehat\eta)$ are not independent, so the sampling error is bounded uniformly over $\mathcal N$. By the triangle inequality, on the event $\widehat\eta\in\mathcal N$, whose probability tends to one,
\[
\begin{aligned}
\sup_{\vartheta\in\Theta}\|\mathbb P_nZ(\vartheta,\widehat\eta)-PZ(\vartheta,\eta_0)\|
&\le\sup_{\vartheta\in\Theta}\|\mathbb P_nZ(\vartheta,\widehat\eta)-PZ(\vartheta,\widehat\eta)\|
+\sup_{\vartheta\in\Theta}\|PZ(\vartheta,\widehat\eta)-PZ(\vartheta,\eta_0)\|\\
&\le\sup_{\vartheta\in\Theta,\,\eta\in\mathcal N}\|\mathbb P_nZ(\vartheta,\eta)-PZ(\vartheta,\eta)\|
+\sup_{\vartheta\in\Theta}\|PZ(\vartheta,\widehat\eta)-PZ(\vartheta,\eta_0)\|.
\end{aligned}
\]
The two terms in the last line are $o_p(1)$ by \ref{supp-cond:nuis-uniform} and by \ref{supp-cond:nuis-consistency} and \ref{supp-cond:nuis-continuity}, respectively, so the left side is $o_p(1)$.
The rest follows as in the proof of Lemma~\ref{supp-lem:z-estimation}:
\[
\|PZ(\widehat\vartheta,\eta_0)\|
\le\sup_{\vartheta\in\Theta}\|\mathbb P_nZ(\vartheta,\widehat\eta)-PZ(\vartheta,\eta_0)\|
+\|\mathbb P_nZ(\widehat\vartheta,\widehat\eta)\|
=o_p(1),
\]
using the display above and the residual in \ref{supp-cond:nuis-consistency}. Identification at $\eta_0$ then gives $\Prb\{\|\widehat\vartheta-\vartheta_0\|\ge\epsilon\}\le\Prb\{\|PZ(\widehat\vartheta,\eta_0)\|\ge\delta_\epsilon\}\to0$ for every $\epsilon>0$.

(b) Since $\mathbb P_nZ(\widehat\vartheta,\widehat\eta)=o_p(n^{-1/2})$ by \ref{supp-cond:nuis-expansion}, the joint local expansion in \ref{supp-cond:nuis-joint} gives
\[
A(\widehat\vartheta-\vartheta_0)
=-\mathbb P_nZ(\vartheta_0,\eta_0)-B(\widehat\eta-\eta_0)
+o_p(n^{-1/2})+o_p(1)\|\widehat\vartheta-\vartheta_0\|.
\]
By the expansion of $\widehat\eta$ in \ref{supp-cond:nuis-expansion}, $B(\widehat\eta-\eta_0)=n^{-1}\sum_iB\varphi_{i,\eta}+o_p(n^{-1/2})$, so
\[
A(\widehat\vartheta-\vartheta_0)
=-\frac1n\sum_{i=1}^n\{Z_i(\vartheta_0,\eta_0)+B\varphi_{i,\eta}\}
+o_p(n^{-1/2})+o_p(1)\|\widehat\vartheta-\vartheta_0\|.
\]
This is \eqref{supp-eq:supp-z-expansion} with $Z_i(\vartheta_0)$ replaced by $Z_i(\vartheta_0,\eta_0)+B\varphi_{i,\eta}$, which are iid with mean zero and finite second moment. The remainder of the proof of Lemma~\ref{supp-lem:z-estimation} therefore applies unchanged.
\end{proof}
If $\widehat\eta$ is itself a Z-estimator with estimating function $S_i(\eta)$ satisfying Lemma~\ref{supp-lem:z-estimation}, with Jacobian $J$, then $\varphi_{i,\eta}=-J^{-1}S_i(\eta_0)$ and $\varphi_i=-A^{-1}\{Z_i(\vartheta_0,\eta_0)-BJ^{-1}S_i(\eta_0)\}$. We call $B\varphi_{i,\eta}$ the nuisance-estimation term; it accounts for estimating $\eta$ and is omitted when $\eta_0$ is known.

\subsection{Proof of Lemma~\ref{lem:ipw} (Recovery of full-data expectation: unbiasedness of visit-set weighting)}
\label{supp-sec:supp-recovery}

We use sequential MAR and positivity in Assumption~\ref{def:seq_mar} and the observed weight \eqref{eq:set-weights}.
Measurability below refers to the sigma-field generated by the indicated information.
For a visit $t$, let $\mathcal F_{it}=\{\bY_i,\Xb_i,R_{i1},\ldots,R_{i,t-1}\}$, augmented by any variables independent of $\bR_i$ given $(\bY_i,\Xb_i)$ on which the quantities below depend (for $t=u^\dagger$, this is the information in Assumption~\ref{assump:prediction-inputs}); it contains the full outcome vector, observed or not, and $\mathcal H_{it}^{\mathrm{obs}}\subseteq\mathcal F_{it}$.
Such variables are conditionally independent of $R_{it}$ given $(\bY_i,\Xb_i,R_{i1},\ldots,R_{i,t-1})$, so Assumption~\ref{def:seq_mar} gives $\EE(R_{it}\mid\mathcal F_{it})=p_{it}$.
Because $p_{it}$ is a function of $\mathcal H_{it}^{\mathrm{obs}}$, it is $\mathcal F_{it}$-measurable, and for $t\in\mathcal T_*$,
\begin{equation}
{\EE\Big(\frac{R_{it}}{p_{it}}\;\Big|\;\mathcal F_{it}\Big)=\EE\Big(\frac{1-R_{it}}{1-p_{it}}\;\Big|\;\mathcal F_{it}\Big)=1};
\label{supp-eq:supp-factor-removal}
\end{equation}
for $t\in\mathcal T_1$, the factor $R_{it}/p_{it}$ equals one.
Every weight in Section~\ref{sec:estimator} is a product of one factor $f_{it}$ for each visit $t$ of its visit set, where $f_{it}\in\{R_{it}/p_{it},\,(1-R_{it})/(1-p_{it}),\,1\}$. By \eqref{supp-eq:supp-factor-removal}, every such factor satisfies $\EE(f_{it}\mid\mathcal F_{it})=1$.
By positivity, every weight in Section~\ref{sec:estimator} is bounded by $c^{-|\mathcal I_j|}$, so each weighted quantity below is integrable when the unweighted one is.
Conditioning on $\mathcal F_{it}$ removes the factor for visit $t$ only if everything else is $\mathcal F_{it}$-measurable, so the factors are removed starting from the latest visit.

\begin{proof}
As in the main manuscript, write $\mathcal I_j=\{t_1<\cdots<t_{c_j}\}$.
Here $\xi_i$ is a function of $(\bY_i,\Xb_i)$, and $R_{it_s}/p_{it_s}$ is $\mathcal F_{it_{c_j}}$-measurable for $s<c_j$. Hence
\[
\EE\Big\{\prod_{s=1}^{c_j}\frac{R_{it_s}}{p_{it_s}}\,\xi_i\Big\}
=\EE\Big\{\prod_{s=1}^{c_j-1}\frac{R_{it_s}}{p_{it_s}}\,\xi_i\,
\EE\Big(\frac{R_{it_{c_j}}}{p_{it_{c_j}}}\;\Big|\;\mathcal F_{it_{c_j}}\Big)\Big\}
=\EE\Big\{\prod_{s=1}^{c_j-1}\frac{R_{it_s}}{p_{it_s}}\,\xi_i\Big\}.
\]
Repeating this for $t_{c_j-1},\ldots,t_1$ yields $\EE(\xi_i)$.
\end{proof}
No assumption on the joint distribution of $(R_{i1},\ldots,R_{iT})$ is needed.

\paragraph{Why sequential ignorability is not enough.}
The step that removes the factor of visit $t$ uses $\EE(R_{it}\mid\mathcal F_{it})=p_{it}$, where $\mathcal F_{it}$ contains the outcomes at all visits.
Under the sequential ignorability of \citet{lin2004}, only $\EE(R_{it}\mid\mathcal H_{it}^{\mathrm{obs}},Y_{it})=p_{it}$ is guaranteed.
This suffices for a singleton visit set $\{t\}$ when $\xi_i$ depends only on $Y_{it}$ and $\{\bX_{is}\}_{s\le t}$.
For a visit set with several visits, however, the factor of an earlier visit $t_s$ is removed while $\xi_i$ still involves the outcomes at the later visits $t_{s'}$, $s'>s$; if $R_{it_s}$ depends on them given $\mathcal H_{it_s}^{\mathrm{obs}}$, then $\EE(w_{ij}^{\mathrm{obs}}\xi_i)\neq\EE(\xi_i)$ in general.
For example, with $\mathcal I_j=\{1,3\}$ and $\xi_i=Y_{i3}-Y_{i1}$, the factor of visit 3 is removed as before, leaving $\EE\{(R_{i1}/p_{i1})\xi_i\}$, which equals $\EE(\xi_i)$ only if $R_{i1}$ is conditionally independent of $Y_{i3}$ given $\mathcal H_{i1}^{\mathrm{obs}}$ and $Y_{i1}$.
This holds even when $\Psi_i$ is a marginal mean model, as under the whole-trajectory decomposition.

\subsection{Proof of Proposition~\ref{prop:wov} (WOV consistency and asymptotic normality)}
\label{supp-sec:supp-wov}

We use the WOV estimator defined by \eqref{eq:wov} in Section~\ref{sec:baseline}.
\begin{proof}
\emph{Consistency.}
Applying Lemma~\ref{lem:ipw} with $\xi_i=\psi_{ij}(\theta)$ to each visit set that contains a partially observed visit, and noting that $w_{ij}^{\mathrm{obs}}=1$ for visit sets contained in $\mathcal T_1$, gives
\begin{equation}
\EE\{\Psi_i^{\mathrm{WOV}}(\theta,\alpha_0)\}
=\sum_{j=1}^J\EE\{w_{ij}^{\mathrm{obs}}\psi_{ij}(\theta)\}
+\EE\{\psi_i^{\mathrm{nv}}(\theta)\}
=\sum_{j=1}^J\EE\{\psi_{ij}(\theta)\}
+\EE\{\psi_i^{\mathrm{nv}}(\theta)\}
=\EE\{\Psi_i(\theta)\}.
\label{supp-eq:target-recovery}
\end{equation}
Thus the WOV population equation inherits the identification of $\theta_0$ from the full-data equation, and Lemma~\ref{supp-lem:z-estimation-nuisance}(a) with $\eta=\alpha$ gives consistency; the consistency of $\widehat\alpha$ in its condition~\ref{supp-cond:nuis-consistency} follows from Lemma~\ref{supp-lem:z-estimation} applied to $\mathcal S_i$.
Complete outcome trajectories are required only if some visit set equals $\mathcal T$.

\emph{Asymptotic normality.}
Lemma~\ref{supp-lem:z-estimation-nuisance}(b) with $\eta=\alpha$ and $\varphi_{i,\alpha}=-\mathcal J^{-1}\mathcal S_i(\alpha_0)$ (Lemma~\ref{supp-lem:z-estimation} applied to $\mathcal S_i$) gives
\[
\sqrt{n}(\widehat\theta_{\WOV}-\theta_0)
=\frac{1}{\sqrt{n}}\sum_{i=1}^n\varphi_{i,\theta}+o_p(1)
\rightsquigarrow N_d(0,\Sigma_{\theta\theta}),
\]
where, with Jacobians $\mathcal A_\theta$ and $\mathcal B_\theta$ as defined in Section~\ref{supp-sec:supp-influence-functions},
\[
\varphi_{i,\theta}
=-\mathcal A_\theta^{-1}\bigl\{\Psi_i^{\mathrm{WOV}}(\theta_0,\alpha_0)
-\mathcal B_\theta\mathcal J^{-1}\mathcal S_i(\alpha_0)\bigr\},
\qquad
\Sigma_{\theta\theta}=\EE\{\varphi_{i,\theta}\varphi_{i,\theta}^\top\}.
\]
For known observation probabilities, the nuisance-estimation term $\mathcal B_\theta\mathcal J^{-1}\mathcal S_i(\alpha_0)$ is omitted.
\end{proof}

\subsection{Proof of Lemma~\ref{lem:centered-contrasts} (Centered contrasts)}
\label{supp-sec:supp-reference-construction}

We use the reference estimators and contrasts defined in Section~\ref{sec:augmentation}.
We use the notation of Section~\ref{supp-sec:supp-recovery}, including $\mathcal F_{it}$ and \eqref{supp-eq:supp-factor-removal}.
\begin{proof}
Fix $j$ and $\br\in\mathcal R_j$, let $u^\dagger$ be the earliest visit of $\mathcal I_j$ masked under $\br$, and write $\xi_i=\widetilde\psi_{ij}^{(\br)}(\gamma)$.
The masked contribution evaluates $\psi_{ij}$ at the outcomes of the visits observed under $\br$, which are components of $\bY_i$, and at predictions that use only information in $\mathcal F_{iu^\dagger}$; the set of visits observed under $\br$ is fixed by $\br$ and does not involve $\bR_i$.
Hence $\xi_i$ is $\mathcal F_{iu^\dagger}$-measurable, where, as in Section~\ref{supp-sec:supp-recovery}, $\mathcal F_{iu^\dagger}$ includes any variables independent of $\bR_i$ given $(\bY_i,\Xb_i)$ on which the predictions depend, such as random noise; including them leaves $\EE(R_{it}\mid\mathcal F_{it})=p_{it}$ unchanged.

Since $r_s=1$ for $t_s<u^\dagger$, each of the three weights factorizes as
\[
w_{ij,a}=\prod_{t\in\mathcal I_j:\,t<u^\dagger}\frac{R_{it}}{p_{it}}\prod_{t\in\mathcal I_j:\,t\ge u^\dagger}f_{it}^{a},
\qquad a\in\{\mathrm{obs},\mathrm F,\mathrm M\},
\]
where $w_{ij,\mathrm{obs}}=w_{ij}^{\mathrm{obs}}$, $w_{ij,\ell}=w_{ij,\ell}^{(\br)}$ for $\ell\in\{\mathrm F,\mathrm M\}$, and $f_{it}^{a}\in\{R_{it}/p_{it},\,(1-R_{it})/(1-p_{it}),\,1\}$ is the factor of visit $t$ in $w_{ij,a}$, so that $\EE(f_{it}^{a}\mid\mathcal F_{it})=1$ (Section~\ref{supp-sec:supp-recovery}).
Let $u^\dagger=u_1<\cdots<u_m$ be the visits of $\mathcal I_j$ at or after $u^\dagger$.
As in the proof of Lemma~\ref{lem:ipw}, $\xi_i$ and all factors other than $f_{iu_m}^{a}$ are $\mathcal F_{iu_m}$-measurable, so
\[
\EE(w_{ij,a}\xi_i)
=\EE\Big\{\prod_{t\in\mathcal I_j:\,t<u^\dagger}\frac{R_{it}}{p_{it}}\prod_{k<m}f_{iu_k}^{a}\,\xi_i\,\EE\bigl(f_{iu_m}^{a}\mid\mathcal F_{iu_m}\bigr)\Big\}
=\EE\Big\{\prod_{t\in\mathcal I_j:\,t<u^\dagger}\frac{R_{it}}{p_{it}}\prod_{k<m}f_{iu_k}^{a}\,\xi_i\Big\}.
\]
Repeating this for $u_{m-1},\ldots,u_1$ gives
\[
\EE\{\widetilde\Psi_{ij\br}^{a}(\gamma,\alpha_0)\}
=\EE(w_{ij,a}\xi_i)
=\EE\Big\{\prod_{t\in\mathcal I_j:\,t<u^\dagger}\frac{R_{it}}{p_{it}}\,\widetilde\psi_{ij}^{(\br)}(\gamma)\Big\},
\]
which does not depend on $a$; this is the first claim of Lemma~\ref{lem:centered-contrasts}.

Under a masking rule $\mathfrak r\in\mathfrak M$, each reference function adds $\widetilde\Psi_{ij\mathfrak r_j}^{a}$ over the visit sets with $\mathfrak r_j\in\mathcal R_j$ and the common unweighted terms $\widetilde\psi_{ij}(\gamma)$, for inadmissible $\mathfrak r_j$, and $\psi_i^{\mathrm{nv}}(\gamma)$.
Summing over $j$ therefore gives, for each $\mathfrak r\in\mathfrak M$ and every $\gamma$,
\begin{equation}
\EE\{\widetilde\Psi_{i\mathfrak r}^{\mathrm{obs}}(\gamma,\alpha_0)\}
=\EE\{\widetilde\Psi_{i\mathfrak r}^{\mathrm F}(\gamma,\alpha_0)\}
=\EE\{\widetilde\Psi_{i\mathfrak r}^{\mathrm M}(\gamma,\alpha_0)\}.
\label{supp-eq:surrogate-recovery}
\end{equation}
No accuracy or calibration of the predictions is used.
Hence, for each $\mathfrak r\in\mathfrak M$, $\gamma_{\mathfrak r,0}$ is a root of all three population equations \eqref{eq:set-references} for $\mathfrak r$, and Assumption~\ref{supp-ass:identification} for each of these equations makes it their unique root.
The three equations are evaluated at $\widehat\alpha$. Under conditions~\ref{supp-cond:nuis-consistency}--\ref{supp-cond:nuis-continuity} of Lemma~\ref{supp-lem:z-estimation-nuisance} for these equations, Lemma~\ref{supp-lem:z-estimation-nuisance}(a) with $\eta=\alpha$ gives $\widehat\gamma_{\mathfrak r,\mathrm{obs}},\widehat\gamma_{\mathfrak r,\mathrm F},\widehat\gamma_{\mathfrak r,\mathrm M}\xrightarrow{p}\gamma_{\mathfrak r,0}$; when $\mathfrak r$ masks every partially observed visit of every visit set, as for singleton visit sets and $\mathfrak r^\circ$, the filtered-reference equation does not depend on $\alpha$, and Lemma~\ref{supp-lem:z-estimation} applies to it directly.
Subtracting these limits yields
\begin{equation}
\widehat\Delta_{\mathfrak r,\ell}
=\widehat\gamma_{\mathfrak r,\mathrm{obs}}-\widehat\gamma_{\mathfrak r,\ell}\xrightarrow{p}0,
\qquad \mathfrak r\in\mathfrak M,\ \ell\in\{\mathrm F,\mathrm M\},
\label{supp-eq:supp-reference-contrasts}
\end{equation}
so the stacked contrasts satisfy $\widehat\Delta_\ell\xrightarrow{p}0$.
\end{proof}

\subsection{Proof of the influence-function representations in Section~\ref{sec:variance}}
\label{supp-sec:supp-influence-functions}

All component estimators are expanded jointly with the observation-model estimating equation.
We use the estimator of Section~\ref{sec:combined},
\begin{equation}
\widehat\theta_{\mathrm{VA\mbox{-}PPI},\ell}
=\widehat{\theta}_{\WOV}-\widehat W_\ell\widehat\Delta_\ell,
\qquad \ell\in\{\mathrm F,\mathrm M\},
\label{supp-eq:vappi}
\end{equation}
where $\widehat\Delta_\ell$ stacks the contrasts in \eqref{supp-eq:supp-reference-contrasts} over $\mathfrak r\in\mathfrak M$.
Its components solve a stacked system formed by the observation-model estimating function $\mathcal S_i(\alpha)$, the WOV function $\mathcal Z_{i,\theta}=\Psi_i^{\mathrm{WOV}}$, and, for each $\mathfrak r\in\mathfrak M$, the reference functions $\mathcal Z_{i,\gamma_{\mathfrak r,a}}=\widetilde\Psi_{i\mathfrak r}^a$ for $a\in\{\mathrm{obs},\mathrm F,\mathrm M\}$.
For a component parameter $\vartheta$, write $\vartheta_0=\theta_0$ for WOV and $\vartheta_0=\gamma_{\mathfrak r,0}$ for the references of rule $\mathfrak r$; without arguments, $\mathcal Z_{i,\vartheta}$ is evaluated at $(\vartheta_0,\alpha_0)$.

\paragraph{Jacobians.}
As in Section~\ref{supp-sec:supp-regularity}, define
\[
\mathcal A_\vartheta
=\left.\frac{\partial}{\partial\vartheta^{\top}}
\EE\{\mathcal Z_{i,\vartheta}(\vartheta,\alpha_0)\}
\right|_{\vartheta=\vartheta_0},
\qquad
\mathcal B_\vartheta
=\EE\{\partial_\alpha\mathcal Z_{i,\vartheta}(\vartheta_0,\alpha_0)\},
\qquad
\mathcal J=\EE\{\partial_\alpha\mathcal S_i(\alpha_0)\}.
\]
As discussed in Section~\ref{supp-sec:supp-regularity}, $\mathcal A_\vartheta$ equals the main-manuscript definition $\EE\{\partial\mathcal Z_{i,\vartheta}/\partial\vartheta^\top\}$ when differentiation and expectation can be interchanged, and remains well defined for nonsmooth estimating functions.
Three simplifications follow from the construction.
First, the equalities of expectations in the proof of Lemma~\ref{lem:centered-contrasts} hold for every $\gamma$, not only at the root, so for each $\mathfrak r$ the three reference population functions coincide and their derivatives at $\gamma_{\mathfrak r,0}$ agree:
\begin{equation}
\mathcal A_{\gamma_{\mathfrak r,\mathrm{obs}}}
=\mathcal A_{\gamma_{\mathfrak r,\mathrm F}}
=\mathcal A_{\gamma_{\mathfrak r,\mathrm M}}
=:\mathcal A_{\gamma_{\mathfrak r}}.
\label{supp-eq:supp-common-reference-jacobian}
\end{equation}
Second, structurally observed and non-visit terms, and the unweighted terms $\widetilde\psi_{ij}$ of visit sets with inadmissible $\mathfrak r_j$, contribute to $\mathcal A_\vartheta$ but not to $\mathcal B_\vartheta$.
Third, only visits $t\in\mathcal T_*$ contribute to $\mathcal B_\vartheta$.
With $\dot p_{it}=\partial p_{it}(\alpha_t)/\partial\alpha_t$ at $\alpha_{0t}$ and $\mathfrak r_{jt}$ the entry at visit $t$ of the pattern $\mathfrak r_j$, i.e., $r_s$ for $t=t_s$ with $\br=\mathfrak r_j$, the visit-$t$ blocks are
\[
\begin{aligned}
\mathcal B_{\theta,t}
&=-\EE\Big\{\sum_{j:\,t\in\mathcal I_j}w_{ij}^{\mathrm{obs}}\psi_{ij}(\theta_0)\frac{\dot p_{it}^{\top}}{p_{it}}\Big\},\\
\mathcal B_{\gamma_{\mathfrak r,\mathrm{obs}},t}
&=-\EE\Big\{\sum_{j:\,t\in\mathcal I_j,\,\mathfrak r_j\in\mathcal R_j}w_{ij}^{\mathrm{obs}}\widetilde\psi_{ij}^{(\mathfrak r_j)}(\gamma_{\mathfrak r,0})\frac{\dot p_{it}^{\top}}{p_{it}}\Big\},\\
\mathcal B_{\gamma_{\mathfrak r,\mathrm F},t}
&=-\EE\Big\{\sum_{j:\,t\in\mathcal I_j,\,\mathfrak r_j\in\mathcal R_j}\mathfrak r_{jt}\,w_{ij,\mathrm F}^{(\mathfrak r_j)}\widetilde\psi_{ij}^{(\mathfrak r_j)}(\gamma_{\mathfrak r,0})\frac{\dot p_{it}^{\top}}{p_{it}}\Big\},\\
\mathcal B_{\gamma_{\mathfrak r,\mathrm M},t}
&=\EE\Big\{\sum_{j:\,t\in\mathcal I_j,\,\mathfrak r_j\in\mathcal R_j}w_{ij,\mathrm M}^{(\mathfrak r_j)}\widetilde\psi_{ij}^{(\mathfrak r_j)}(\gamma_{\mathfrak r,0})\Big(\frac{1-\mathfrak r_{jt}}{1-p_{it}}-\frac{\mathfrak r_{jt}}{p_{it}}\Big)\dot p_{it}^{\top}\Big\}.
\end{aligned}
\]
These follow from $\partial_{\alpha_t}(R_{it}/p_{it})=-R_{it}\dot p_{it}^{\top}/p_{it}^2$ and $\partial_{\alpha_t}\{(1-R_{it})/(1-p_{it})\}=(1-R_{it})\dot p_{it}^{\top}/(1-p_{it})^2$, since each weight is a product of such factors over the visits of $\mathcal I_j$ and $p_{it}$ depends on $\alpha$ only through $\alpha_t$.
When $\mathfrak r$ masks every partially observed visit of every visit set, as for singleton visit sets and $\mathfrak r^\circ$, $\mathfrak r_{jt}=0$ for $t\in\mathcal T_*$, so $\mathcal B_{\gamma_{\mathfrak r,\mathrm F}}=0$.
Here $\dot p_{it}\in\R^{q_t}$ and $\mathcal B_{\vartheta,t}\in\R^{d\times q_t}$; the blocks are placed side by side in the order of $\alpha$, so $\mathcal B_\vartheta\in\R^{d\times q}$, $\mathcal J\in\R^{q\times q}$, and $\mathcal A_\vartheta\in\R^{d\times d}$.
For logistic models, $\dot p_{it}=p_{it}(1-p_{it})h_{it}$.

\paragraph{Derivation of \eqref{eq:if-nuisance}.}
\begin{proof}\label{supp-proof:influence-functions}
Proposition~\ref{prop:wov} and Lemma~\ref{lem:centered-contrasts} give $\widehat\theta_{\WOV}\xrightarrow{p}\theta_0$ and $\widehat\gamma_{\mathfrak r,a}\xrightarrow{p}\gamma_{\mathfrak r,0}$, and Lemma~\ref{supp-lem:z-estimation} applied to $\mathcal S_i$ gives
\[
\sqrt n(\widehat\alpha-\alpha_0)
=-\mathcal J^{-1}\frac{1}{\sqrt n}\sum_{i=1}^n\mathcal S_i(\alpha_0)+o_p(1).
\]
For each component, Lemma~\ref{supp-lem:z-estimation-nuisance}(b) with $\eta=\alpha$ and $\varphi_{i,\alpha}=-\mathcal J^{-1}\mathcal S_i(\alpha_0)$ gives $\sqrt n(\widehat\vartheta-\vartheta_0)=n^{-1/2}\sum_i\varphi_{i,\vartheta}+o_p(1)$, with
\begin{equation}
\varphi_{i,\vartheta}=-\mathcal A_\vartheta^{-1}
\{\mathcal Z_{i,\vartheta}-\mathcal B_\vartheta\mathcal J^{-1}\mathcal S_i(\alpha_0)\}.
\label{supp-eq:if-nuisance}
\end{equation}
For known probabilities, the nuisance-estimation term is omitted.
Because all component influence functions are computed from the same subjects, stacking these expansions gives a joint expansion of the component estimators, which determines their cross-covariances such as $\Sigma_{\theta\Delta,\ell}$.
For each $\mathfrak r$, the reference estimators share the limit $\gamma_{\mathfrak r,0}$, so subtracting their expansions gives $\sqrt n\widehat\Delta_{\mathfrak r,\ell}=n^{-1/2}\sum_i\varphi_{i,\Delta_{\mathfrak r,\ell}}+o_p(1)$, with $\varphi_{i,\Delta_{\mathfrak r,\mathrm F}}=\varphi_{i,\gamma_{\mathfrak r,\mathrm{obs}}}-\varphi_{i,\gamma_{\mathfrak r,\mathrm F}}$ and $\varphi_{i,\Delta_{\mathfrak r,\mathrm M}}=\varphi_{i,\gamma_{\mathfrak r,\mathrm{obs}}}-\varphi_{i,\gamma_{\mathfrak r,\mathrm M}}$; the influence function $\varphi_{i,\Delta_\ell}\in\R^{dK}$ of $\widehat\Delta_\ell$ stacks $\varphi_{i,\Delta_{\mathfrak r,\ell}}$ over $\mathfrak r\in\mathfrak M$.
\end{proof}

\paragraph{Estimating-function differences.}
For the contrast influence functions, define
\begin{align}
D_{i,\mathfrak r,\mathrm F}(\gamma,\alpha_0)
&:=\widetilde\Psi_{i\mathfrak r}^{\mathrm{obs}}(\gamma,\alpha_0)-\widetilde\Psi_{i\mathfrak r}^{\mathrm F}(\gamma,\alpha_0)
=\sum_{j:\,\mathfrak r_j\in\mathcal R_j}\bigl(w_{ij}^{\mathrm{obs}}-w_{ij,\mathrm F}^{(\mathfrak r_j)}\bigr)\widetilde\psi_{ij}^{(\mathfrak r_j)}(\gamma),
\label{supp-eq:supp-score-contrast-full}\\
D_{i,\mathfrak r,\mathrm M}(\gamma,\alpha_0)
&:=\widetilde\Psi_{i\mathfrak r}^{\mathrm{obs}}(\gamma,\alpha_0)-\widetilde\Psi_{i\mathfrak r}^{\mathrm M}(\gamma,\alpha_0)
=\sum_{j:\,\mathfrak r_j\in\mathcal R_j}\bigl(w_{ij}^{\mathrm{obs}}-w_{ij,\mathrm M}^{(\mathfrak r_j)}\bigr)\widetilde\psi_{ij}^{(\mathfrak r_j)}(\gamma).
\label{supp-eq:supp-score-contrast-missing}
\end{align}
The unweighted terms common to the three reference functions cancel, and \eqref{supp-eq:surrogate-recovery} implies $\EE\{D_{i,\mathfrak r,\mathrm F}(\gamma,\alpha_0)\}=\EE\{D_{i,\mathfrak r,\mathrm M}(\gamma,\alpha_0)\}=0$.
For singleton visit sets, $\mathfrak M$ contains only the rule of $(0)$, and the two differences reduce to $\sum_{t\in\mathcal T_*}(R_{it}/p_{it}-1)\widetilde\psi_{it}(\gamma)$ and $\sum_{t\in\mathcal T_*}\{R_{it}/p_{it}-(1-R_{it})/(1-p_{it})\}\widetilde\psi_{it}(\gamma)$.

With $D_{i,\mathfrak r,\ell}=D_{i,\mathfrak r,\ell}(\gamma_{\mathfrak r,0},\alpha_0)$ and $\mathcal C_{\mathfrak r,\ell}=\mathcal B_{\gamma_{\mathfrak r,\mathrm{obs}}}-\mathcal B_{\gamma_{\mathfrak r,\ell}}$, subtracting the component influence functions in \eqref{eq:if-nuisance} and using the common Jacobian \eqref{supp-eq:supp-common-reference-jacobian} gives
\begin{equation}
\varphi_{i,\Delta_{\mathfrak r,\ell}}
=-\mathcal A_{\gamma_{\mathfrak r}}^{-1}
\{D_{i,\mathfrak r,\ell}-\mathcal C_{\mathfrak r,\ell}\mathcal J^{-1}\mathcal S_i(\alpha_0)\},
\qquad \mathfrak r\in\mathfrak M,\ \ell\in\{\mathrm F,\mathrm M\},
\label{supp-eq:supp-contrast-if}
\end{equation}
which is used in the proof of the MCAR equivalence in Section~\ref{supp-sec:supp-augmentation-remarks}; for known probabilities, the nuisance-estimation term is omitted.
Although the unweighted terms cancel from $D_{i,\mathfrak r,\ell}$, they enter $\gamma_{\mathfrak r,0}$ and $\mathcal A_{\gamma_{\mathfrak r}}$, and can therefore affect the size of the prediction-based correction.
\subsection{Proofs of Theorem~\ref{thm:vappi} and Corollary~\ref{cor:optimalW}}
\label{supp-sec:supp-vappi-proof}

With $\Sigma_{\theta\theta}$, $\Sigma_{\theta\Delta,\ell}$, and $\Sigma_{\Delta\Delta,\ell}$ as in the main manuscript, write, for a fixed matrix $W$,
\begin{equation}
\Sigma_\ell(W)=\Var(\varphi_{i,\theta}-W\varphi_{i,\Delta_\ell})
=\Sigma_{\theta\theta}-W\Sigma_{\theta\Delta,\ell}^\top
-\Sigma_{\theta\Delta,\ell}W^\top+W\Sigma_{\Delta\Delta,\ell}W^\top.
\label{supp-eq:var-general}
\end{equation}
\paragraph{Theorem~\ref{thm:vappi} (Large-sample properties of VA-PPI).}
\begin{proof}
Since $\widehat\Delta_\ell\xrightarrow{p}0$ and $\widehat W_\ell\xrightarrow{p}W_\ell$, $\widehat W_\ell\widehat\Delta_\ell=o_p(1)$, and consistency follows from that of $\widehat\theta_{\WOV}$. Next,
\[
\sqrt n(\widehat\theta_{\mathrm{VA\mbox{-}PPI},\ell}-\theta_0)
=\sqrt n(\widehat{\theta}_{\WOV}-\theta_0)
-W_\ell\sqrt n\widehat\Delta_\ell
-(\widehat W_\ell-W_\ell)\sqrt n\widehat\Delta_\ell.
\]
By \eqref{eq:if-nuisance} and the central limit theorem, $\sqrt n\widehat\Delta_\ell$ converges in distribution and is therefore $O_p(1)$; hence the last term is $o_p(1)\cdot O_p(1)=o_p(1)$, and the joint expansions give
\[
\sqrt n(\widehat\theta_{\mathrm{VA\mbox{-}PPI},\ell}-\theta_0)
=\frac1{\sqrt n}\sum_{i=1}^n(\varphi_{i,\theta}-W_\ell\varphi_{i,\Delta_\ell})+o_p(1).
\]
The multivariate central limit theorem gives the normal limit with covariance \eqref{supp-eq:var-general}. Consistent estimation of this covariance is established in Proposition~\ref{supp-prop:plugin-consistency}.
\end{proof}

\paragraph{Corollary~\ref{cor:optimalW} (Optimal augmentation).}
\label{supp-proof:optimal-augmentation}
\begin{proof}
Let $W_\ell^\star=\Sigma_{\theta\Delta,\ell}\Sigma_{\Delta\Delta,\ell}^{-1}$. Completing the square in \eqref{supp-eq:var-general} gives, for every $W$,
\[
\Sigma_\ell(W)=\Sigma_\ell(W_\ell^\star)
+(W-W_\ell^\star)\Sigma_{\Delta\Delta,\ell}(W-W_\ell^\star)^\top,
\qquad
\Sigma_\ell(W_\ell^\star)=\Sigma_{\theta\theta}
-\Sigma_{\theta\Delta,\ell}\Sigma_{\Delta\Delta,\ell}^{-1}\Sigma_{\theta\Delta,\ell}^\top.
\]
The second term in the first identity is positive semidefinite, so $W_\ell^\star$ is optimal; taking $W=0$ gives $\Sigma_\ell(W_\ell^\star)\preceq\Sigma_{\theta\theta}$. Consistency of the plug-in estimate $\widehat W_\ell$ is given in Proposition~\ref{supp-prop:plugin-consistency}, and the singular case in Remark~\ref{supp-rem:singular-augmentation}.
\end{proof}

\subsection{Proof of plug-in estimator consistency in Section~\ref{sec:variance}}
\label{supp-sec:supp-covariance-estimation}

\paragraph{Estimation of influence functions and covariance matrices.}
Each population quantity in \eqref{supp-eq:if-nuisance} is replaced by its plug-in estimate, evaluated at the component's own fitted root and the shared $\widehat\alpha$:
\[
\widehat{\mathcal A}_\vartheta=\frac1n\sum_i\partial_\vartheta\mathcal Z_{i,\vartheta}(\widehat\vartheta,\widehat\alpha),
\qquad
\widehat{\mathcal B}_\vartheta=\frac1n\sum_i\partial_\alpha\mathcal Z_{i,\vartheta}(\widehat\vartheta,\widehat\alpha),
\qquad
\widehat{\mathcal J}=\frac1n\sum_i\partial_\alpha\mathcal S_i(\widehat\alpha),
\]
and
\begin{equation}
\widehat\varphi_{i,\vartheta}
=-\widehat{\mathcal A}_\vartheta^{-1}
\{\mathcal Z_{i,\vartheta}(\widehat\vartheta,\widehat\alpha)
-\widehat{\mathcal B}_\vartheta\widehat{\mathcal J}^{-1}\mathcal S_i(\widehat\alpha)\}.
\label{supp-eq:sample-component-if}
\end{equation}
For nonsmooth estimating functions, $\widehat{\mathcal A}_\vartheta$ is replaced by a consistent estimator of the population Jacobian.

The contrast influence functions $\widehat\varphi_{i,\Delta_\ell}$ are the corresponding differences of \eqref{supp-eq:sample-component-if}. The covariance blocks and augmentation matrix are estimated by
\begin{equation}
\widehat\Sigma_{\theta\theta}
=\frac1n\sum_i\widehat\varphi_{i,\theta}\widehat\varphi_{i,\theta}^{\top},
\qquad
\widehat\Sigma_{\theta\Delta,\ell}
=\frac1n\sum_i\widehat\varphi_{i,\theta}\widehat\varphi_{i,\Delta_\ell}^{\top},
\qquad
\widehat\Sigma_{\Delta\Delta,\ell}
=\frac1n\sum_i\widehat\varphi_{i,\Delta_\ell}\widehat\varphi_{i,\Delta_\ell}^{\top},
\label{supp-eq:empirical-covariances}
\end{equation}
\begin{equation}
\widehat W_\ell
=\widehat\Sigma_{\theta\Delta,\ell}\widehat\Sigma_{\Delta\Delta,\ell}^{-1}.
\label{supp-eq:estimated-augmentation}
\end{equation}
With $\widehat\varphi_{i,\mathrm{VA\mbox{-}PPI},\ell}=\widehat\varphi_{i,\theta}-\widehat W_\ell\widehat\varphi_{i,\Delta_\ell}$, the estimated covariance of $\widehat\theta_\ell=\widehat\theta_{\mathrm{VA\mbox{-}PPI},\ell}$ and the Wald interval for its $k$th coordinate are
\begin{equation}
\widehat V_\ell=\frac1{n^2}\sum_i\widehat\varphi_{i,\mathrm{VA\mbox{-}PPI},\ell}\widehat\varphi_{i,\mathrm{VA\mbox{-}PPI},\ell}^{\top},
\qquad
\widehat\theta_{\ell,k}\ \pm\ z_{0.975}\sqrt{(\widehat V_\ell)_{kk}}.
\label{supp-eq:estimated-variance-ci}
\end{equation}
Thus $n\widehat V_\ell$ estimates $\Sigma_\ell(W_\ell^\star)$. Subtracting the sample means of the $\widehat\varphi_{i,a}$ before forming these cross-products does not change their probability limits, although finite-sample values may differ. Because every cross-product is formed from subject-level vectors, within-subject dependence across visits is retained.

\begin{proposition}[Consistency of the estimated covariance and augmentation matrix]
\label{supp-prop:plugin-consistency}
For each component $\vartheta\in\{\theta\}\cup\{\gamma_{\mathfrak r,a}:\mathfrak r\in\mathfrak M,\ a\in\{\mathrm{obs},\mathrm F,\mathrm M\}\}$, write $\eta=(\vartheta,\alpha)$, $\eta_0=(\vartheta_0,\alpha_0)$, and $\widehat\eta=(\widehat\vartheta,\widehat\alpha)$, and let $\mathcal N$ be a neighborhood of $\eta_0$. Suppose that
\begin{enumerate}
\itemlabel{(i)}{supp-cond:plugin-consistency} \emph{Consistency:} $\widehat\vartheta\xrightarrow{p}\vartheta_0$ for each component and $\widehat\alpha\xrightarrow{p}\alpha_0$;
\itemlabel{(ii)}{supp-cond:plugin-jacobians} \emph{Consistent, nonsingular Jacobians:} $\widehat{\mathcal A}_\vartheta\xrightarrow{p}\mathcal A_\vartheta$, $\widehat{\mathcal B}_\vartheta\xrightarrow{p}\mathcal B_\vartheta$, and $\widehat{\mathcal J}\xrightarrow{p}\mathcal J$, with $\mathcal A_\vartheta$ and $\mathcal J$ nonsingular;
\itemlabel{(iii)}{supp-cond:plugin-lipschitz} \emph{Local Lipschitz continuity:} there are subject-level random variables $L_i$ with $\EE(L_i^2)<\infty$ such that, for all $\eta\in\mathcal N$,
\[
\|\mathcal Z_{i,\vartheta}(\eta)-\mathcal Z_{i,\vartheta}(\eta_0)\|\le L_i\|\eta-\eta_0\|,
\qquad
\|\mathcal S_i(\alpha)-\mathcal S_i(\alpha_0)\|\le L_i\|\alpha-\alpha_0\|;
\]
\itemlabel{(iv)}{supp-cond:plugin-moments} \emph{Finite second moments:} $\EE\{\|\mathcal Z_{i,\vartheta}(\eta_0)\|^2\}<\infty$ and $\EE\{\|\mathcal S_i(\alpha_0)\|^2\}<\infty$.
\end{enumerate}
Then $n^{-1}\sum_i\|\widehat\varphi_{i,a}-\varphi_{i,a}\|^2\xrightarrow{p}0$ for every component and contrast $a$. If, in addition,
\begin{enumerate}
\itemlabel{(v)}{supp-cond:plugin-pd} \emph{Positive definiteness:} $\Sigma_{\Delta\Delta,\ell}$ is positive definite,
\end{enumerate}
then $\widehat\Sigma_{\theta\theta}$, $\widehat\Sigma_{\theta\Delta,\ell}$, $\widehat\Sigma_{\Delta\Delta,\ell}$, and $\widehat W_\ell$ in \eqref{supp-eq:empirical-covariances}--\eqref{supp-eq:estimated-augmentation} converge in probability to $\Sigma_{\theta\theta}$, $\Sigma_{\theta\Delta,\ell}$, $\Sigma_{\Delta\Delta,\ell}$, and $W_\ell^\star$, and $n\widehat V_\ell\xrightarrow{p}\Sigma_\ell(W_\ell^\star)$.
For nonsmooth estimating functions, condition~\ref{supp-cond:plugin-lipschitz} may be replaced by empirical mean-square convergence, $n^{-1}\sum_i\|\mathcal Z_{i,\vartheta}(\widehat\eta)-\mathcal Z_{i,\vartheta}(\eta_0)\|^2\xrightarrow{p}0$ and $n^{-1}\sum_i\|\mathcal S_i(\widehat\alpha)-\mathcal S_i(\alpha_0)\|^2\xrightarrow{p}0$.
\end{proposition}
\begin{proof}
On the event $\widehat\eta\in\mathcal N$, whose probability tends to one by \ref{supp-cond:plugin-consistency}, Lipschitz continuity gives
\[
\frac1n\sum_{i=1}^n\|\mathcal Z_{i,\vartheta}(\widehat\eta)-\mathcal Z_{i,\vartheta}(\eta_0)\|^2
\le\|\widehat\eta-\eta_0\|^2\,\frac1n\sum_{i=1}^nL_i^2=o_p(1),
\]
and similarly for $\mathcal S_i$. With \ref{supp-cond:plugin-moments}, the empirical second moments of $\mathcal Z_{i,\vartheta}(\widehat\eta)$ and $\mathcal S_i(\widehat\alpha)$ are therefore $O_p(1)$.
From \eqref{supp-eq:if-nuisance} and \eqref{supp-eq:sample-component-if},
\[
\begin{aligned}
\widehat\varphi_{i,\vartheta}-\varphi_{i,\vartheta}
={}&-(\widehat{\mathcal A}_\vartheta^{-1}-\mathcal A_\vartheta^{-1})\mathcal Z_{i,\vartheta}(\widehat\eta)
-\mathcal A_\vartheta^{-1}\{\mathcal Z_{i,\vartheta}(\widehat\eta)-\mathcal Z_{i,\vartheta}(\eta_0)\}\\
&+(\widehat{\mathcal A}_\vartheta^{-1}\widehat{\mathcal B}_\vartheta\widehat{\mathcal J}^{-1}-\mathcal A_\vartheta^{-1}\mathcal B_\vartheta\mathcal J^{-1})\mathcal S_i(\widehat\alpha)
+\mathcal A_\vartheta^{-1}\mathcal B_\vartheta\mathcal J^{-1}\{\mathcal S_i(\widehat\alpha)-\mathcal S_i(\alpha_0)\}.
\end{aligned}
\]
By \ref{supp-cond:plugin-jacobians}, the matrix differences are $o_p(1)$, so each term has empirical mean square $o_p(1)$. This proves the first claim for each component, and for each contrast by subtraction.

For any two components or contrasts $a$ and $b$,
\[
\frac1n\sum_i\widehat\varphi_{i,a}\widehat\varphi_{i,b}^{\top}-\frac1n\sum_i\varphi_{i,a}\varphi_{i,b}^{\top}
=\frac1n\sum_i(\widehat\varphi_{i,a}-\varphi_{i,a})\widehat\varphi_{i,b}^{\top}
+\frac1n\sum_i\varphi_{i,a}(\widehat\varphi_{i,b}-\varphi_{i,b})^{\top}.
\]
By the Cauchy--Schwarz inequality, each term on the right is bounded by the root empirical mean square of an estimation error, which is $o_p(1)$, times that of an influence function, which is $O_p(1)$; hence the difference is $o_p(1)$. By \ref{supp-cond:plugin-moments} and the law of large numbers, $n^{-1}\sum_i\varphi_{i,a}\varphi_{i,b}^{\top}\xrightarrow{p}\EE(\varphi_{i,a}\varphi_{i,b}^{\top})$, which gives consistency of the covariance blocks. Because $n^{-1}\sum_i\widehat\varphi_{i,a}=n^{-1}\sum_i\varphi_{i,a}+o_p(1)\xrightarrow{p}0$, centering by sample means does not change these limits.
Under \ref{supp-cond:plugin-pd}, the continuous mapping theorem gives $\widehat W_\ell\xrightarrow{p}W_\ell^\star$. Finally,
\[
\widehat\varphi_{i,\mathrm{VA\mbox{-}PPI},\ell}-\varphi_{i,\mathrm{VA\mbox{-}PPI},\ell}
=(\widehat\varphi_{i,\theta}-\varphi_{i,\theta})
-(\widehat W_\ell-W_\ell^\star)\widehat\varphi_{i,\Delta_\ell}
-W_\ell^\star(\widehat\varphi_{i,\Delta_\ell}-\varphi_{i,\Delta_\ell})
\]
has empirical mean square $o_p(1)$, and the same argument gives $n\widehat V_\ell\xrightarrow{p}\EE(\varphi_{i,\mathrm{VA\mbox{-}PPI},\ell}\varphi_{i,\mathrm{VA\mbox{-}PPI},\ell}^{\top})=\Sigma_\ell(W_\ell^\star)$.
\end{proof}

These are first-order plug-in formulas; the simulation covariance implementation is described in Section~\ref{supp-sec:supp-simulation-designs}, and the Intern Health Study implementation in Section~\ref{supp-sec:supp-real-data}.

\begin{remark}[Singular contrast covariance]
\label{supp-rem:singular-augmentation}
Corollary~\ref{cor:optimalW} of the main manuscript and condition~\ref{supp-cond:plugin-pd} of Proposition~\ref{supp-prop:plugin-consistency} here assume that $\Sigma_{\Delta\Delta,\ell}$ is positive definite. This fails when a parameter block is determined by contributions shared by the three reference equations; for example, in the joint estimation of outcome and covariate means in Section~\ref{supp-sec:supp-examples}, the coordinates of $\widehat\Delta_\ell$ for $\mu_U$ are exactly zero. If $\Sigma_{\Delta\Delta,\ell}v=0$, then $v^{\top}\varphi_{i,\Delta_\ell}=0$ almost surely and hence $\Sigma_{\theta\Delta,\ell}v=0$, so the square-completion argument holds with the Moore--Penrose inverse: $W_\ell^\star=\Sigma_{\theta\Delta,\ell}\Sigma_{\Delta\Delta,\ell}^+$ is optimal, with $\Sigma_\ell(W_\ell^\star)=\Sigma_{\theta\theta}-\Sigma_{\theta\Delta,\ell}\Sigma_{\Delta\Delta,\ell}^+\Sigma_{\theta\Delta,\ell}^{\top}$. In practice, known zero coordinates of $\widehat\Delta_\ell$ are removed before applying Corollary~\ref{cor:optimalW}; otherwise, a thresholded generalized inverse can be used under standard rank-recovery conditions.
\end{remark}

\subsection{Proof of Proposition~\ref{prop:aipw}}
\label{supp-sec:supp-aipw}

We use the notation of Sections~\ref{supp-sec:supp-recovery} and~\ref{supp-sec:supp-influence-functions} and of Section~\ref{sec:aipw}, and write $D_{i,\mathfrak r,\ell}=D_{i,\mathfrak r,\ell}(\gamma_{\mathfrak r,0},\alpha_0)$ for the differences of the reference estimating functions in \eqref{supp-eq:supp-score-contrast-full} and \eqref{supp-eq:supp-score-contrast-missing}.
Each observation-model estimating function is assumed to have the form $s_{it}(\alpha_{0t})=g_{it}(R_{it}-p_{it})$ with $g_{it}$ a function of $\mathcal H_{it}^{\mathrm{obs}}$, such as $h_{it}$ for the logistic model of Section~\ref{sec:p_it}.

\paragraph{Proof of Proposition~\ref{prop:aipw}(i).}
\begin{proof}
We first verify that $\Lambda_{\mathrm{VA\mbox{-}PPI},\ell}\subseteq\Lambda_2$, as stated in Section~\ref{sec:aipw}, and that
\[
L_i^0=\Psi_i^{\mathrm{WOV}}(\theta_0,\alpha_0)-w_i^{\mathrm{cc}}\Psi_i(\theta_0)=\sum_{j=1}^J\bigl(w_{ij}^{\mathrm{obs}}-w_i^{\mathrm{cc}}\bigr)\psi_{ij}(\theta_0)+\bigl(1-w_i^{\mathrm{cc}}\bigr)\psi_i^{\mathrm{nv}}(\theta_0)
\]
belongs to $\Lambda_2$.
The terms $L_i^0$, $D_{i,\mathfrak r,\ell}$, and $\mathcal S_i(\alpha_0)$ are functions of the observed data; in particular, $w_i^{\mathrm{cc}}\Psi_i(\theta_0)$ is nonzero only for complete trajectories, which have positive probability by Assumption~\ref{def:seq_mar}.
It remains to show that they have mean zero given $(\bY_i,\Xb_i)$.
The proofs of Lemmas~\ref{lem:ipw} and~\ref{lem:centered-contrasts} remove each weight factor by conditioning on $\mathcal F_{it}\supseteq(\bY_i,\Xb_i)$, so they also hold given $(\bY_i,\Xb_i)$: $\EE\{D_{i,\mathfrak r,\ell}(\gamma,\alpha_0)\mid\bY_i,\Xb_i\}=0$ for every $\gamma$, and for every set of visits $\mathcal I$ and every $(\bY_i,\Xb_i)$-measurable $\xi_i$,
\begin{equation}
\EE\Big(\prod_{t\in\mathcal I}\frac{R_{it}}{p_{it}}\,\xi_i\;\Big|\;\bY_i,\Xb_i\Big)=\xi_i.
\label{supp-eq:supp-conditional-ipw}
\end{equation}
Applying \eqref{supp-eq:supp-conditional-ipw} with $\mathcal I=\mathcal I_j$ and $\xi_i=\psi_{ij}(\theta_0)$, summed over $j$, and with $\mathcal I=\mathcal T_*$ and $\xi_i=\Psi_i(\theta_0)$ gives $\EE(L_i^0\mid\bY_i,\Xb_i)=0$, and $\EE\{s_{it}(\alpha_{0t})\mid\mathcal F_{it}\}=g_{it}\EE(R_{it}-p_{it}\mid\mathcal F_{it})=0$ gives $\EE\{\mathcal S_i(\alpha_0)\mid\bY_i,\Xb_i\}=0$.
When the predictions also depend on variables independent of $\bR_i$ given $(\bY_i,\Xb_i)$, such as the noise in the simulations, these variables are added to the conditioning set throughout, as in Section~\ref{supp-sec:supp-recovery}.

We now derive the influence function.
Partition $W_\ell=(W_{\ell,\mathfrak r})_{\mathfrak r\in\mathfrak M}$ conformably with $\widehat\Delta_\ell$, and recall from \eqref{supp-eq:supp-common-reference-jacobian} that $\mathcal A_{\gamma_{\mathfrak r}}=\mathcal A_{\gamma_{\mathfrak r,\mathrm{obs}}}$.
By \eqref{eq:if-nuisance} and \eqref{supp-eq:supp-contrast-if},
\[
\varphi_{i,\theta}-W_\ell\varphi_{i,\Delta_\ell}
=-\mathcal A_\theta^{-1}\Big[\Psi_i^{\mathrm{WOV}}(\theta_0,\alpha_0)-\mathcal B_\theta\mathcal J^{-1}\mathcal S_i(\alpha_0)
-\mathcal A_\theta\sum_{\mathfrak r\in\mathfrak M}W_{\ell,\mathfrak r}\mathcal A_{\gamma_{\mathfrak r}}^{-1}\bigl\{D_{i,\mathfrak r,\ell}-\mathcal C_{\mathfrak r,\ell}\mathcal J^{-1}\mathcal S_i(\alpha_0)\bigr\}\Big].
\]
The bracket equals $\Psi_i^{\mathrm{WOV}}(\theta_0,\alpha_0)+L_i$ with $L_i=\sum_{\mathfrak r\in\mathfrak M}\mathbf K_{\mathfrak r}D_{i,\mathfrak r,\ell}+\mathbf K_\alpha\mathcal S_i(\alpha_0)$, where
\[
\mathbf K_{\mathfrak r}=-\mathcal A_\theta W_{\ell,\mathfrak r}\mathcal A_{\gamma_{\mathfrak r}}^{-1},\qquad\mathbf K_\alpha=-\Bigl(\mathcal B_\theta+\sum_{\mathfrak r\in\mathfrak M}\mathbf K_{\mathfrak r}\mathcal C_{\mathfrak r,\ell}\Bigr)\mathcal J^{-1}.
\]
Since $D_{i,\mathfrak r,\ell}=(\widetilde\Psi_{i\mathfrak r}^{\mathrm{obs}}-\widetilde\Psi_{i\mathfrak r}^{\ell})(\gamma_{\mathfrak r,0},\alpha_0)$, $L_i\in\Lambda_{\mathrm{VA\mbox{-}PPI},\ell}$. Finally, $\Psi_i^{\mathrm{WOV}}(\theta_0,\alpha_0)=w_i^{\mathrm{cc}}\Psi_i(\theta_0)+L_i^0$, with $L_i^0\in\Lambda_2$ and $L_i\in\Lambda_{\mathrm{VA\mbox{-}PPI},\ell}\subseteq\Lambda_2$, so VA-PPI is an AIPW estimator.
\end{proof}

\paragraph{Proof of Proposition~\ref{prop:aipw}(ii).}
\begin{proof}
Let $H_i=\Psi_i^{\mathrm{WOV}}(\theta_0,\alpha_0)$.
For $\alpha$ in a neighborhood of $\alpha_0$, let $\EE_\alpha$ denote expectation when $R_{it}$ given $\mathcal F_{it}$ is Bernoulli with probability $p_{it}(\alpha_t)$, with the distribution of $(\bY_i,\Xb_i)$ unchanged; $\mathcal S_i(\alpha_0)$ is the score of this model at $\alpha_0$.
Lemmas~\ref{lem:ipw} and~\ref{lem:centered-contrasts} hold under each such $\alpha$, so $\EE_\alpha\{\Psi_i^{\mathrm{WOV}}(\theta_0,\alpha)\}=\EE\{\Psi_i(\theta_0)\}$ and $\EE_\alpha\{D_{i,\mathfrak r,\ell}(\gamma_{\mathfrak r,0},\alpha)\}=0$ for all such $\alpha$.
Differentiating at $\alpha_0$, with differentiation and integration interchanged, gives the generalized information equalities
\[
\mathcal B_\theta=-\EE\{H_i\mathcal S_i(\alpha_0)^\top\},
\qquad
\mathcal C_{\mathfrak r,\ell}=-\EE\{D_{i,\mathfrak r,\ell}\mathcal S_i(\alpha_0)^\top\},
\qquad
\mathcal J=-\EE\{\mathcal S_i(\alpha_0)\mathcal S_i(\alpha_0)^\top\}.
\]
Let $\mathcal L_\alpha$ be the span of the components of $\mathcal S_i(\alpha_0)$.
By \eqref{eq:if-nuisance} and \eqref{supp-eq:supp-contrast-if},
\[
\varphi_{i,\theta}=-\mathcal A_\theta^{-1}\{H_i-\Pi(H_i\mid\mathcal L_\alpha)\},
\qquad
\varphi_{i,\Delta_{\mathfrak r,\ell}}=-\mathcal A_{\gamma_{\mathfrak r}}^{-1}\{D_{i,\mathfrak r,\ell}-\Pi(D_{i,\mathfrak r,\ell}\mid\mathcal L_\alpha)\}.
\]
Let $\mathcal L_\Delta^\perp$ be the span of the components of $D_{i,\mathfrak r,\ell}-\Pi(D_{i,\mathfrak r,\ell}\mid\mathcal L_\alpha)$, $\mathfrak r\in\mathfrak M$, so that $\Lambda_{\mathrm{VA\mbox{-}PPI},\ell}=\mathcal L_\alpha\oplus\mathcal L_\Delta^\perp$ with orthogonal summands; since each $\mathcal A_{\gamma_{\mathfrak r}}$ is nonsingular, the components of $\varphi_{i,\Delta_\ell}$ also span $\mathcal L_\Delta^\perp$.
By Corollary~\ref{cor:optimalW}, $W_\ell^\star=\Sigma_{\theta\Delta,\ell}\Sigma_{\Delta\Delta,\ell}^{-1}$ is the coefficient of the least-squares regression of $\varphi_{i,\theta}$ on $\varphi_{i,\Delta_\ell}$, so $\varphi_{i,\theta}-W_\ell^\star\varphi_{i,\Delta_\ell}=\varphi_{i,\theta}-\Pi(\varphi_{i,\theta}\mid\mathcal L_\Delta^\perp)$; when $\Sigma_{\Delta\Delta,\ell}$ is singular, the generalized-inverse weights of Remark~\ref{supp-rem:singular-augmentation} give the same projection.
Because $\mathcal A_\theta$ is constant and $\mathcal L_\alpha\perp\mathcal L_\Delta^\perp$,
\[
\varphi_{i,\theta}-W_\ell^\star\varphi_{i,\Delta_\ell}
=-\mathcal A_\theta^{-1}\{H_i-\Pi(H_i\mid\mathcal L_\alpha)-\Pi(H_i\mid\mathcal L_\Delta^\perp)\}
=-\mathcal A_\theta^{-1}\{H_i-\Pi(H_i\mid\Lambda_{\mathrm{VA\mbox{-}PPI},\ell})\}.
\]
For $L_i\in\Lambda_{\mathrm{VA\mbox{-}PPI},\ell}$, $H_i+L_i=\{H_i-\Pi(H_i\mid\Lambda_{\mathrm{VA\mbox{-}PPI},\ell})\}+\{\Pi(H_i\mid\Lambda_{\mathrm{VA\mbox{-}PPI},\ell})+L_i\}$ with orthogonal summands, so $\operatorname{var}(H_i+L_i)\succeq\operatorname{var}\{H_i-\Pi(H_i\mid\Lambda_{\mathrm{VA\mbox{-}PPI},\ell})\}$: VA-PPI with $W_\ell^\star$ has the smallest asymptotic covariance among the influence functions $-\mathcal A_\theta^{-1}(H_i+L_i)$ with $L_i\in\Lambda_{\mathrm{VA\mbox{-}PPI},\ell}$, as claimed in (ii).
Finally, $H_i=\Psi_i(\theta_0)+e_i^{\mathrm{WOV}}$ with $\EE(e_i^{\mathrm{WOV}}\mid\bY_i,\Xb_i)=0$, and $\Psi_i(\theta_0)$ is $(\bY_i,\Xb_i)$-measurable, so $\Psi_i(\theta_0)$ is uncorrelated with $e_i^{\mathrm{WOV}}$ and with every element of $\Lambda_{\mathrm{VA\mbox{-}PPI},\ell}\subseteq\Lambda_2$.
Hence $\Pi(H_i\mid\Lambda_{\mathrm{VA\mbox{-}PPI},\ell})=\Pi(e_i^{\mathrm{WOV}}\mid\Lambda_{\mathrm{VA\mbox{-}PPI},\ell})$, and $H_i-\Pi(H_i\mid\Lambda_{\mathrm{VA\mbox{-}PPI},\ell})=\Psi_i(\theta_0)+\{e_i^{\mathrm{WOV}}-\Pi(e_i^{\mathrm{WOV}}\mid\Lambda_{\mathrm{VA\mbox{-}PPI},\ell})\}$ with uncorrelated summands, which gives the covariance formula.
\end{proof}
\paragraph{Proof of Proposition~\ref{prop:aipw}(iii).}
\begin{proof}
If $\widetilde\bY_i=\bY_i$, every masked contribution equals the contribution itself, $\widetilde\psi_{ij}^{(\br)}(\gamma)=\psi_{ij}(\gamma)$, which is $(\bY_i,\Xb_i)$-measurable.
Each weight is a product of factors with conditional mean one given $\mathcal F_{it}$, so, as in \eqref{supp-eq:supp-conditional-ipw}, every reference population function equals $\EE\{\Psi_i(\gamma)\}$; hence $\gamma_{\mathfrak r,0}=\theta_0$ and $\mathcal A_{\gamma_{\mathfrak r}}=\mathcal A_\theta$ for every $\mathfrak r\in\mathfrak M$.
Under $\mathfrak r^\circ\in\mathfrak M$, the visits of $\mathcal I_j$ observed under $\mathfrak r^\circ_j$ are structurally observed, so $w_{ij,\mathrm F}^{(\mathfrak r^\circ_j)}=1$ whenever $\mathfrak r^\circ_j\in\mathcal R_j$, and $w_{ij}^{\mathrm{obs}}=1$ for the visit sets with inadmissible $\mathfrak r^\circ_j$, which, by the condition in (iii), are contained in $\mathcal T_1$.
Therefore
\[
D_{i,\mathfrak r^\circ,\mathrm F}=\sum_{j=1}^J\bigl(w_{ij}^{\mathrm{obs}}-1\bigr)\psi_{ij}(\theta_0)=\Psi_i^{\mathrm{WOV}}(\theta_0,\alpha_0)-\Psi_i(\theta_0)=e_i^{\mathrm{WOV}}.
\]
The observed reference function of $\mathfrak r^\circ$ is the WOV function, and its filtered reference function does not depend on $\alpha$, so $\mathcal C_{\mathfrak r^\circ,\mathrm F}=\mathcal B_\theta$.
By \eqref{eq:if-nuisance} and \eqref{supp-eq:supp-contrast-if},
\[
\varphi_{i,\theta}-\varphi_{i,\Delta_{\mathfrak r^\circ,\mathrm F}}
=-\mathcal A_\theta^{-1}\bigl\{\Psi_i^{\mathrm{WOV}}-\mathcal B_\theta\mathcal J^{-1}\mathcal S_i(\alpha_0)-e_i^{\mathrm{WOV}}+\mathcal B_\theta\mathcal J^{-1}\mathcal S_i(\alpha_0)\bigr\}
=-\mathcal A_\theta^{-1}\Psi_i(\theta_0),
\]
so the weight matrix with identity block for $\mathfrak r^\circ$ and zero blocks otherwise gives the full-data influence function.
For every $L_i'\in\Lambda_2$, write $w_i^{\mathrm{cc}}\Psi_i(\theta_0)+L_i'=\Psi_i(\theta_0)+M_i$ with $M_i=(w_i^{\mathrm{cc}}-1)\Psi_i(\theta_0)+L_i'$; by \eqref{supp-eq:supp-conditional-ipw}, $\EE(M_i\mid\bY_i,\Xb_i)=0$, so $\EE\{\Psi_i(\theta_0)M_i^\top\}=\EE[\Psi_i(\theta_0)\EE(M_i\mid\bY_i,\Xb_i)^\top]=0$. Hence every influence function $-\mathcal A_\theta^{-1}\{w_i^{\mathrm{cc}}\Psi_i(\theta_0)+L_i'\}$ with $L_i'\in\Lambda_2$, and in particular every VA-PPI-F influence function by part (i), has covariance at least $\mathcal A_\theta^{-1}\operatorname{var}\{\Psi_i(\theta_0)\}\mathcal A_\theta^{-\top}$; an augmentation term attaining this bound is the best term in $\Lambda_2$.
The optimal weights minimize the asymptotic covariance over all $W_{\mathrm F}$ (Corollary~\ref{cor:optimalW}, with the generalized inverse of Remark~\ref{supp-rem:singular-augmentation} when $\Sigma_{\Delta\Delta,\mathrm F}$ is singular), so they attain this bound.
\end{proof}

\subsection{\texorpdfstring{Proof of Theorem~\ref{thm:dr-vappi} (Double robustness of DR-VA-PPI)}{Proof of Theorem 2 (Double robustness of DR-VA-PPI)}}
\label{supp-sec:supp-dr}
\label{supp-sec:supp-dr-construction}

Stating the full version of Theorem~\ref{thm:dr-vappi} requires the construction of DR-VA-PPI, so this section first gives the construction, then the full version, Theorem~\ref{supp-thm:supp-dr-formal}, and its proof.
\paragraph{Construction.}
Let $\widehat p_{it}^{\mathrm w}$ be fitted from a possibly misspecified working observation model, with probability limit $p_{it}^{\mathrm w}$ corresponding to the limit $\alpha^\star$ of the working-model parameter, and recall that $p_{it}$ denotes the true observation probability; both are assumed bounded away from zero and one for $t\in\mathcal T_*$.
In this section, every weight is computed with $\widehat p_{it}^{\mathrm w}$ in place of $\widehat p_{it}$, including those in $\widehat\theta_{\WOV}$ and $\widehat\Delta_\ell$; in particular, the observed weight becomes $\widehat w_{ij}^{\mathrm{obs,w}}=\prod_{t\in\mathcal I_j}R_{it}/\widehat p_{it}^{\mathrm w}$, with limit $w_{ij}^{\mathrm{obs,w}}=\prod_{t\in\mathcal I_j}R_{it}/p_{it}^{\mathrm w}$.
To protect against $p_{it}^{\mathrm w}\neq p_{it}$, we add a correction that models the conditional mean of each visit-set contribution given information that is available whether or not its outcomes are observed.
For each visit set $\mathcal I_j$ that contains a partially observed visit, we condition on $\mathcal G_{ij}$, a set of variables drawn from the information observed for every subject and the observed history before the first partially observed visit of $\mathcal I_j$.
Let $q_{ij}(\mathcal G_{ij};\zeta)$ be a working model for $\EE\{\psi_{ij}(\zeta)\mid\mathcal G_{ij}\}$, where $\zeta\in\R^d$ is the parameter of the correction equations below, with fitted version $\widehat q_{ij}$ and probability limit $q_{ij}$; for visit sets contained in $\mathcal T_1$, we use $\psi_{ij}(\zeta)$ itself.

The correction estimating functions are
\begin{align}
Q_i^{\mathrm{obs}}(\zeta)
&=\sum_{j:\,\mathcal I_j\not\subseteq\mathcal T_1}\widehat w_{ij}^{\mathrm{obs,w}}\,
\widehat q_{ij}(\mathcal G_{ij};\zeta)
+\sum_{j:\,\mathcal I_j\subseteq\mathcal T_1}\psi_{ij}(\zeta)+\psi_i^{\mathrm{nv}}(\zeta),
\label{supp-eq:zetaobs}\\
Q_i^{\mathrm{full}}(\zeta)
&=\sum_{j:\,\mathcal I_j\not\subseteq\mathcal T_1}\widehat q_{ij}(\mathcal G_{ij};\zeta)
+\sum_{j:\,\mathcal I_j\subseteq\mathcal T_1}\psi_{ij}(\zeta)+\psi_i^{\mathrm{nv}}(\zeta),
\label{supp-eq:zetafull}
\end{align}
with sample roots $\widehat\zeta_{\mathrm{obs}}$ and $\widehat\zeta_{\mathrm{full}}$, whose difference estimates the shift that the working weights induce in WOV.
With the corrected base estimator $\widehat\theta_{\mathrm{DRB}}=\widehat{\theta}_{\WOV}-(\widehat\zeta_{\mathrm{obs}}-\widehat\zeta_{\mathrm{full}})$, the DR-VA-PPI estimator is
\begin{equation}
\widehat\theta_{\mathrm{DR\mbox{-}VA\mbox{-}PPI},\ell}
=\widehat\theta_{\mathrm{DRB}}-\widehat W_{\mathrm{DR},\ell}\widehat\Delta_\ell.
\label{supp-eq:dr-vappi}
\end{equation}
where $\widehat W_{\mathrm{DR},\ell}$ is a $d\times dK$ augmentation coefficient matrix, whose optimal choice differs from that of VA-PPI because the correction changes the influence function.
Let $\theta_{\mathrm w}^\star$ be the root of $\EE\{\Psi_i^{\mathrm{WOV}}(\theta,\alpha^\star)\}=0$, the WOV population equation \eqref{eq:wov} with $p_{it}^{\mathrm w}$ in place of $p_{it}$; it equals $\theta_0$ when $p_{it}^{\mathrm w}=p_{it}$.
Similarly, let $\zeta_{\mathrm{obs}}^\star$ and $\zeta_{\mathrm{full}}^\star$ be the roots of $\EE\{Q_i^{\mathrm{obs}}(\zeta)\}=0$ and $\EE\{Q_i^{\mathrm{full}}(\zeta)\}=0$ with $\widehat w_{ij}^{\mathrm{obs,w}}$ and $\widehat q_{ij}$ replaced by their limits $w_{ij}^{\mathrm{obs,w}}$ and $q_{ij}$.

\paragraph{Calibrated predictions.}
For a masking rule $\mathfrak r\in\mathfrak M$ and a visit set with $\mathfrak r_j\in\mathcal R_j$, we call the predictions in $\widetilde\psi_{ij}^{(\mathfrak r_j)}$ calibrated if they use only $\mathcal G_{ij}$ and
\begin{equation}
\EE\{\widetilde\psi_{ij}^{(\mathfrak r_j)}(\gamma_{\mathfrak r,0})\mid\mathcal G_{ij}\}=0.
\label{supp-eq:supp-calibration}
\end{equation}
For working-independence GEE whose coefficients are $\mathcal G_{it}$-measurable, for example, \eqref{supp-eq:supp-calibration} holds if $\EE(\widetilde Y_{it}\mid\mathcal G_{it})=\mu_{it}(\gamma)$ for some $\gamma$.
It is needed because, with misspecified working probabilities, the three reference equations weight the subjects differently given $\mathcal G_{ij}$, and the contrasts remain centered only if the masked contributions have conditional mean zero given $\mathcal G_{ij}$, whatever the weights.
Unlike under Assumption~\ref{assump:prediction-inputs}, calibrated predictions may not use the outcomes observed under $\br$ at or after the first partially observed visit of $\mathcal I_j$.
Section~\ref{supp-sec:supp-dr-simulation-estimators} constructs calibrated predictions in the DR simulation.

\begin{theorem}[Double robustness of DR-VA-PPI; full version of Theorem~\ref{thm:dr-vappi}]
\label{supp-thm:supp-dr-formal}
Suppose Assumptions~\ref{def:seq_mar} and~\ref{assump:prediction-inputs} and the integrability requirements of Lemmas~\ref{lem:ipw} and~\ref{lem:centered-contrasts} hold, $\theta_0$ uniquely solves the full-data population estimating equation, all required population roots are identified, and $\widehat W_{\mathrm{DR},\ell}\xrightarrow{p} W_{\mathrm{DR},\ell}\in\R^{d\times dK}$.
If either of the following conditions holds, the estimator \eqref{supp-eq:dr-vappi} is consistent for $\theta_0$ under the conditions of Lemma~\ref{supp-lem:z-estimation-nuisance}(a) for each component of the joint estimating system, and asymptotically normal under those of Lemma~\ref{supp-lem:z-estimation-nuisance}(b).
\begin{enumerate}
\item\label{supp-cond:supp-dr-p} \textbf{Correct observation probabilities.}
For every $t\in\mathcal T_*$, $p_{it}^{\mathrm w}=p_{it}$ almost surely.
The model $q$ may be misspecified, and the predictions need not be calibrated.
\item\label{supp-cond:supp-dr-q} \textbf{Correct conditional-mean model and calibrated predictions.}
For any visit set $\mathcal I_j$ that contains a partially observed visit, (i) $p_{it}$ and $p_{it}^{\mathrm w}$ are $\mathcal G_{ij}$-measurable for every $t\in\mathcal I_j$, (ii) $q_{ij}(\mathcal G_{ij};\zeta)=\EE\{\psi_{ij}(\zeta)\mid\mathcal G_{ij}\}$ for every $\zeta$, and (iii) for every $\mathfrak r\in\mathfrak M$ with $\mathfrak r_j\in\mathcal R_j$, the predictions in $\widetilde\psi_{ij}^{(\mathfrak r_j)}$ are calibrated.
The working observation probabilities may be misspecified.
\end{enumerate}
\end{theorem}
Under Condition~\ref{supp-cond:supp-dr-p}, WOV is already consistent and the correction vanishes in the limit.
Under Condition~\ref{supp-cond:supp-dr-q}, the correction removes the shift in WOV, and the calibrated predictions keep the contrasts centered.
Condition~\ref{supp-cond:supp-dr-q}(i) must hold for every visit set that contains a visit $t$, so $p_{it}$ may depend only on information before the first partially observed visit of each such visit set, which can be well before $t$.
This is stronger than Assumption~\ref{def:seq_mar}, under which $p_{it}$ may depend on the whole observed history $\mathcal H_{it}^{\mathrm{obs}}$, so such $\mathcal G_{ij}$ cannot be constructed for every sequentially MAR observation process.
Under single-visit additivity, the condition adds no restriction, whereas under the whole trajectory, observation may depend only on information observed for every subject.
The next paragraph explains where this condition enters the proof.

\paragraph{Weighting with working observation probabilities given $\mathcal G_{ij}$.}
Fix a visit set $\mathcal I_j$ that contains a partially observed visit, and let $u_j$ be its first partially observed visit; the visits of $\mathcal I_j$ before $u_j$ are structurally observed.
Since $\mathcal G_{ij}$ contains only information observed before $u_j$, every $\mathcal G_{ij}$-measurable quantity is $\mathcal F_{iu}$-measurable for $u\ge u_j$, with $\mathcal F_{iu}$ as in Section~\ref{supp-sec:supp-recovery}.

For $a\in\{\mathrm{obs},\mathrm F,\mathrm M\}$ and $\br\in\mathcal R_j$, let $w_{ij,a}=\prod_{t\in\mathcal I_j}f_{it}^{a}$ be the weights of Section~\ref{supp-sec:supp-reference-construction}: $w_{ij,\mathrm{obs}}=w_{ij}^{\mathrm{obs}}$, $w_{ij,\ell}=w_{ij,\ell}^{(\br)}$ for $\ell\in\{\mathrm F,\mathrm M\}$, and $f_{it}^{a}\in\{R_{it}/p_{it},\,(1-R_{it})/(1-p_{it}),\,1\}$.
Let $w_{ij,a}^{\mathrm w}$ be the same weight with $p_{it}^{\mathrm w}$ in place of $p_{it}$, so that $w_{ij,\mathrm{obs}}^{\mathrm w}=w_{ij}^{\mathrm{obs,w}}$.
Each of its factors is $\rho_{it}^{a}f_{it}^{a}$, where $\rho_{it}^{a}$ is the ratio of the true to the working probability in that factor:
\[
\rho_{it}^{a}=
\begin{cases}
p_{it}/p_{it}^{\mathrm w}, & f_{it}^{a}=R_{it}/p_{it},\\[2pt]
(1-p_{it})/(1-p_{it}^{\mathrm w}), & f_{it}^{a}=(1-R_{it})/(1-p_{it}),\\[2pt]
1, & f_{it}^{a}=1.
\end{cases}
\]
Hence
\[
w_{ij,a}^{\mathrm w}=\rho_{ij,a}\,w_{ij,a},
\qquad
\rho_{ij,a}=\prod_{t\in\mathcal I_j}\rho_{it}^{a}.
\]
Under Condition~\ref{supp-cond:supp-dr-p} of Theorem~\ref{supp-thm:supp-dr-formal}, $\rho_{ij,a}=1$; under Condition~\ref{supp-cond:supp-dr-q}(i), $\rho_{ij,a}$ is $\mathcal G_{ij}$-measurable.
In both cases, for any integrable, $\mathcal F_{iu_j}$-measurable $\xi_i$, removing the factors $f_{it}^{a}$ by \eqref{supp-eq:supp-factor-removal} from the latest visit of $\mathcal I_j$ down to $u_j$, as in Section~\ref{supp-sec:supp-reference-construction}, and then conditioning on $\mathcal G_{ij}$ give
\begin{equation}
\EE\bigl(w_{ij,a}^{\mathrm w}\xi_i\bigr)
=\EE\bigl(\rho_{ij,a}\xi_i\bigr)
=\EE\bigl\{\rho_{ij,a}\EE(\xi_i\mid\mathcal G_{ij})\bigr\}.
\label{supp-eq:dr-response-compatibility}
\end{equation}
This applies to $\psi_{ij}(\zeta)$, a function of $(\bY_i,\Xb_i)$; to $q_{ij}(\mathcal G_{ij};\zeta)$; and to $\widetilde\psi_{ij}^{(\br)}(\gamma)$ when its predictions use only $\mathcal G_{ij}$, since it evaluates $\psi_{ij}$ at components of $\bY_i$ and at these predictions.

The removal of the factors is where $\mathcal G_{ij}$ is needed.
Removing $f_{iu}^{a}$ requires all remaining terms, including $\rho_{ij,a}$, to be $\mathcal F_{iu}$-measurable.
Under Assumption~\ref{def:seq_mar} alone, $p_{it}$ at a later visit $t\in\mathcal I_j$ may depend on $\mathcal H_{it}^{\mathrm{obs}}$, which contains $R_{iu}$ for the earlier visits $u\in\mathcal I_j$; then $\rho_{it}^{a}$ is not $\mathcal F_{iu}$-measurable, and $f_{iu}^{a}$ cannot be removed.
Requiring $\rho_{ij,a}$ to depend only on $\mathcal G_{ij}$ avoids this.
The issue does not arise with the true probabilities, where $\rho_{ij,a}=1$, or under single-visit additivity, where $\mathcal I_t=\{t\}$ has a single factor and $\mathcal G_{it}$ may be taken as $\mathcal H_{it}^{\mathrm{obs}}$.

\paragraph{Proof of Theorem~\ref{supp-thm:supp-dr-formal}.}
\begin{proof}\label{supp-proof:dr-vappi}
The nuisance parameters of each component estimator, namely those of the working observation model and of $q$, are estimated from the same subjects. By Lemma~\ref{supp-lem:z-estimation-nuisance}(a), each component converges to the root of its population equation at the nuisance limits. Since $\widehat W_{\mathrm{DR},\ell}\xrightarrow{p}W_{\mathrm{DR},\ell}$, it suffices to show that $\zeta_{\mathrm{obs}}^\star-\zeta_{\mathrm{full}}^\star=\theta_{\mathrm w}^\star-\theta_0$ and that, for each $\mathfrak r\in\mathfrak M$, the three reference equations share a root.

\emph{Condition~\ref{supp-cond:supp-dr-p}.} Here $p_{it}^{\mathrm w}=p_{it}$, so $\theta_{\mathrm w}^\star=\theta_0$ by Proposition~\ref{prop:wov}, and for each $\mathfrak r$ the reference equations share the root $\gamma_{\mathfrak r,0}$ by Lemma~\ref{lem:centered-contrasts}. Since $q_{ij}$ is a function of $\mathcal G_{ij}$, \eqref{supp-eq:dr-response-compatibility} with $\rho_{ij,\mathrm{obs}}=1$ gives $\EE\{w_{ij}^{\mathrm{obs,w}}q_{ij}(\mathcal G_{ij};\zeta)\}=\EE\{q_{ij}(\mathcal G_{ij};\zeta)\}$ for every $\zeta$, whether or not $q$ is correctly specified. Hence $\EE\{Q_i^{\mathrm{obs}}(\zeta)\}=\EE\{Q_i^{\mathrm{full}}(\zeta)\}$ and $\zeta_{\mathrm{obs}}^\star=\zeta_{\mathrm{full}}^\star$.

\emph{Condition~\ref{supp-cond:supp-dr-q}.} By parts (ii) and (iii) of this condition, for every $\zeta$,
\begin{equation}
q_{ij}(\mathcal G_{ij};\zeta)=\EE\{\psi_{ij}(\zeta)\mid\mathcal G_{ij}\},
\qquad \mathcal I_j\not\subseteq\mathcal T_1,
\label{supp-eq:dr-target-q}
\end{equation}
and the predictions use only $\mathcal G_{ij}$ and satisfy
\begin{equation}
\EE\{\widetilde\psi_{ij}^{(\mathfrak r_j)}(\gamma_{\mathfrak r,0})\mid\mathcal G_{ij}\}=0,
\qquad \mathfrak r\in\mathfrak M,\ \mathfrak r_j\in\mathcal R_j.
\label{supp-eq:dr-surrogate-calibration}
\end{equation}
For every $\mathcal I_j\not\subseteq\mathcal T_1$, \eqref{supp-eq:dr-response-compatibility} and \eqref{supp-eq:dr-target-q} give
\[
\EE\bigl\{w_{ij}^{\mathrm{obs,w}}\psi_{ij}(\zeta)\bigr\}
=\EE\bigl[\rho_{ij,\mathrm{obs}}\EE\{\psi_{ij}(\zeta)\mid\mathcal G_{ij}\}\bigr]
=\EE\bigl\{w_{ij}^{\mathrm{obs,w}}q_{ij}(\mathcal G_{ij};\zeta)\bigr\}.
\]
The other terms of the WOV function and $Q_i^{\mathrm{obs}}$ coincide, so the two population equations agree and $\zeta_{\mathrm{obs}}^\star=\theta_{\mathrm w}^\star$. Also $\EE\{q_{ij}(\mathcal G_{ij};\zeta)\}=\EE\{\psi_{ij}(\zeta)\}$, so $\EE\{Q_i^{\mathrm{full}}(\zeta)\}=\EE\{\Psi_i(\zeta)\}$ and $\zeta_{\mathrm{full}}^\star=\theta_0$. For the reference equations of a rule $\mathfrak r$, \eqref{supp-eq:dr-response-compatibility} and \eqref{supp-eq:dr-surrogate-calibration} give, for every visit set with $\mathfrak r_j\in\mathcal R_j$ and every $a\in\{\mathrm{obs},\mathrm F,\mathrm M\}$,
\[
\EE\bigl\{w_{ij,a}^{\mathrm w}\widetilde\psi_{ij}^{(\mathfrak r_j)}(\gamma_{\mathfrak r,0})\bigr\}
=\EE\bigl[\rho_{ij,a}\EE\{\widetilde\psi_{ij}^{(\mathfrak r_j)}(\gamma_{\mathfrak r,0})\mid\mathcal G_{ij}\}\bigr]=0,
\]
so the masked terms of all three equations vanish at $\gamma_{\mathfrak r,0}$. The filtered-reference population equation under the true probabilities also vanishes there, so the unweighted terms common to the three equations have mean zero at $\gamma_{\mathfrak r,0}$. Hence $\gamma_{\mathfrak r,0}$ is a root of all three reference equations.

In both cases, $\widehat\theta_{\mathrm{DRB}}\xrightarrow{p}\theta_{\mathrm w}^\star-(\theta_{\mathrm w}^\star-\theta_0)=\theta_0$ and $\widehat\Delta_\ell\xrightarrow{p}0$, which proves consistency. Under the conditions of Lemma~\ref{supp-lem:z-estimation-nuisance}(b) for every component, the joint expansion and the central limit theorem give asymptotic normality.
\end{proof}

\paragraph{When the additional correction is unnecessary.}
\label{supp-sec:supp-dr-zero-score}
When the true and working observation probabilities depend only on fully observed information, we can take $\mathcal G_{ij}=\Xb_i$. If also $\EE\{\psi_{ij}(\theta_0)\mid\Xb_i\}=0$, the correct conditional-mean model vanishes at $\theta_0$, and WOV remains consistent without the correction; so does VA-PPI if its predictions are calibrated given $\Xb_i$, in which case VA-PPI itself is doubly robust. This holds, for example, for working-independence GEE with $\EE(Y_{it}\mid\Xb_i)=\mu_{it}(\theta_0)$. To see this, suppose that, for every $\mathcal I_j\not\subseteq\mathcal T_1$, $p_{it}$ and $p_{it}^{\mathrm w}$ are $\mathcal G_{ij}$-measurable for $t\in\mathcal I_j$ and $\EE\{\psi_{ij}(\theta_0)\mid\mathcal G_{ij}\}=0$. By \eqref{supp-eq:dr-response-compatibility},
\[
\EE\bigl\{w_{ij}^{\mathrm{obs,w}}\psi_{ij}(\theta_0)\bigr\}
=\EE\bigl[\rho_{ij,\mathrm{obs}}\EE\{\psi_{ij}(\theta_0)\mid\mathcal G_{ij}\}\bigr]=0,
\]
and likewise $\EE\{\psi_{ij}(\theta_0)\}=0$. Since $\EE\{\Psi_i(\theta_0)\}=0$, the remaining contributions also have mean zero at $\theta_0$, so $\theta_0$ solves $\EE\{\Psi_i^{\mathrm{WOV}}(\theta,\alpha^\star)\}=0$. If this equation identifies $\theta_0$, as in Proposition~\ref{prop:wov}, then $\theta_{\mathrm w}^\star=\theta_0$, and WOV is consistent without the correction, that is, with $q\equiv0$ and no $\zeta$ roots estimated. Under the measurability and calibration requirements of Condition~\ref{supp-cond:supp-dr-q}, the prediction contrasts converge to zero, so VA-PPI also remains consistent.
For the working-independence GEE example, $\mathcal G_{ij}=\Xb_i$ and $\psi_{it}(\theta)=\{\partial\mu_{it}(\theta)/\partial\theta\}A_{it}(\theta)^{-1}\{Y_{it}-\mu_{it}(\theta)\}$ has coefficients that depend only on $\Xb_i$, so $\EE(Y_{it}\mid\Xb_i)=\mu_{it}(\theta_0)$ gives $\EE\{\psi_{it}(\theta_0)\mid\Xb_i\}=0$.
Section~\ref{supp-sec:supp-dr-simulation} examines this case and its failure when observation also depends on past observed outcomes.

\paragraph{Influence functions and efficiency.}
\label{supp-sec:supp-dr-if}
Each component influence function follows from Lemma~\ref{supp-lem:z-estimation-nuisance}(b) at its limiting root, with nuisance-estimation terms for all parameters fitted in the sample, including those of $q$. If the working observation model is misspecified, these terms are evaluated at its limit $\alpha^\star$, with $\varphi_{i,\alpha}=-(\mathcal J^\star)^{-1}\mathcal S_i(\alpha^\star)$ and $\mathcal J^\star=\EE\{\partial_\alpha\mathcal S_i(\alpha^\star)\}$. Under either condition of Theorem~\ref{thm:dr-vappi},
\[
\varphi_{i,\mathrm{DRB}}
=\varphi_{i,\theta}-\varphi_{i,\zeta_{\mathrm{obs}}}
+\varphi_{i,\zeta_{\mathrm{full}}},
\qquad
\varphi_{i,\mathrm{DR\mbox{-}VA\mbox{-}PPI},\ell}
=\varphi_{i,\mathrm{DRB}}-W_{\mathrm{DR},\ell}\varphi_{i,\Delta_\ell},
\]
where $\varphi_{i,\Delta_\ell}$ stacks over $\mathfrak r\in\mathfrak M$ the differences of the corresponding reference influence functions. The simplification \eqref{supp-eq:supp-contrast-if} does not apply, because under Condition~\ref{supp-cond:supp-dr-q} the reference population equations need not share a Jacobian. As in Corollary~\ref{cor:optimalW}, the optimal matrix
\[
W_{\mathrm{DR},\ell}^\star
=\Sigma_{\mathrm{DRB}\Delta,\ell}\Sigma_{\Delta\Delta,\ell}^{-1},
\qquad
\Sigma_{\mathrm{DRB}\Delta,\ell}
=\EE(\varphi_{i,\mathrm{DRB}}\varphi_{i,\Delta_\ell}^\top),
\]
gives an asymptotic covariance no greater than that of $\widehat\theta_{\mathrm{DRB}}$; Remark~\ref{supp-rem:singular-augmentation} covers a singular $\Sigma_{\Delta\Delta,\ell}$. These quantities are estimated as in Section~\ref{supp-sec:supp-covariance-estimation}, with $\widehat\varphi_{i,\mathrm{DRB}}$ in place of $\widehat\varphi_{i,\theta}$.

\section{Additional remarks}
\label{supp-sec:supp-additional-remarks}

\subsection{Detailed walkthrough of Figure~\ref{fig:vappi-workflow}}
\label{supp-sec:supp-schematic}

Figure~\ref{fig:vappi-workflow} provides a schematic of the proposed framework with three subjects over three visits with incomplete outcome trajectories. For illustrative purposes, this example assumes the estimating function $\Psi_i$ is additive with respect to each visit (i.e., singleton visit sets; see general Definition \ref{def:visit_additive}).
The construction applies the three ingredients referred to in Section~\ref{sec:intro} in two steps.
The first, decomposition and weighting, is to use as much of the observed data as possible.
A complete-case analysis would discard all three subjects, although subjects 1 and 2 are each observed at two visits (Figure~\ref{fig:vappi-workflow}(a)).
To allow each observed outcome's contribution, we view the data as one row per visit (Figure~\ref{fig:vappi-workflow}(b)), with subjects remaining the independent units; Section~\ref{sec:ass} generalizes this to contributions that involve sets of visits.
Weighting the observed contributions by inverse observation probabilities gives the weighted observed visit-set (WOV) estimator $\widehat\theta_{\WOV}$ (Figure~\ref{fig:vappi-workflow}(c), left), our base estimator, which is consistent for $\theta_0$ without solely relying on complete trajectories.

The second step, augmentation, is to use the predictions available at every visit but of unknown quality to construct a correlated control variate.
Specifically, we evaluate and solve the same estimating function $\Psi$ empirically over a subset of rows in the long format (three options: all, observed, missed visits), with predictions in place of masked outcomes, weighted by inverse probabilities (parameterized by $\alpha$) to recover the same full-data distribution (Figure~\ref{fig:vappi-workflow}(c): ``Filtered'', ``Observed'', ``Missing-exact'' reference).
We call the solution of such a prediction-based estimating equation a reference estimator, because it estimates a quantity that depends on the predictions and is of no interest in itself, and serves only as a technical device.
Because the three resulting reference estimators target the same quantity, possibly different from the original target $\theta_0$, the filtered-reference contrast $\widehat\Delta_{\mathrm F}$ and missing-exact-reference contrast $\widehat\Delta_{\mathrm M}$ both converge to zero whatever the quality of the predictions (Figure~\ref{fig:vappi-workflow}(d)).
Because the observed reference uses the same visits and weights as WOV, $\widehat\Delta_{\mathrm F}$ and $\widehat\Delta_{\mathrm M}$ correlate with $\widehat\theta_{\WOV}$.
The proposed estimator is defined by \(
\widehat\theta_{\VAPPI}=\widehat\theta_{\WOV}-\widehat W\widehat\Delta,
\)
where $\widehat\Delta$ is either $\widehat\Delta_{\mathrm F}$ or $\widehat\Delta_{\mathrm M}$; and $\widehat W$ is a coefficient or weight matrix. $\widehat\theta_{\VAPPI}$ is a difference between $\widehat\theta_{\WOV}$ and a correlated estimate of zero $\widehat\Delta$, which therefore preserves the target of $\widehat\theta_{\WOV}$ and can reduce the variance with optimally chosen $\widehat W$.

\subsection{Further examples of visit-set additivity}
\label{supp-sec:supp-examples}
We give the details of the examples mentioned at the end of Section~\ref{sec:examples}. They illustrate a nonsmooth visit contribution, a non-visit contribution that involves no data, and a non-visit contribution that depends on subject-level data.

\paragraph{Quantile regression.}
For continuous outcomes and a fixed level $\tau\in(0,1)$, suppose $Q_\tau(Y_{it}\mid\bX_{it})=\bX_{it}^{\top}\theta$, where $Q_\tau$ is the conditional $\tau$th quantile.
The contribution $\psi_{it}(\theta)=\bX_{it}\{\tau-\II(Y_{it}\leq\bX_{it}^{\top}\theta)\}$ depends only on $Y_{it}$ and $\bX_{it}$, so $\Psi_i(\theta)=\sum_{t\in\mathcal T}\psi_{it}(\theta)$ is single-visit additive with $\psi_i^{\mathrm{nv}}=0$.
Because $\psi_{it}$ is a step function of $\theta$, its Jacobian is defined through the population estimating function (Section~\ref{supp-sec:supp-regularity}).

\paragraph{Smooth penalized estimation.}
Suppose $\theta$ minimizes $L_n(\theta)=n^{-1}\sum_{i=1}^n\sum_{t\in\mathcal T}\ell_{it}(\theta)+\lambda P(\theta)$, where each loss $\ell_{it}$ depends on $Y_{it}$ and fully observed information, $\lambda\ge0$ is fixed, and $P$ is a smooth penalty, such as $P(\theta)=\|\theta\|_2^2/2$ for ridge regularization.
Then $\Psi_i(\theta)=\sum_{t\in\mathcal T}\nabla\ell_{it}(\theta)+\lambda\nabla P(\theta)$, with $\psi_{it}=\nabla\ell_{it}$ and $\psi_i^{\mathrm{nv}}=\lambda\nabla P$.
The penalty could instead be attached to the contribution of a fixed visit $t^\dagger\in\mathcal T$, with $\psi_i^{\mathrm{nv}}=0$; this gives the same $\Psi_i$. If $t^\dagger\in\mathcal T_1$, the two WOV equations coincide; if $t^\dagger\in\mathcal T_*$, WOV multiplies the penalty by $R_{it^\dagger}/p_{it^\dagger}$, which leaves the population equation unchanged but changes the sample equation.
Treating the penalty as non-visit avoids weighting a term that involves no outcome.

\paragraph{Joint estimation of outcome and covariate means.}
Suppose we jointly estimate the visit-specific outcome means $\mu_t=\EE(Y_{it})$ and the mean $\mu_U=\EE(U_i)$ of a fully observed covariate $U_i$, so that $\theta=(\mu_1,\ldots,\mu_T,\mu_U)^\top$ and $\Psi_i(\theta)=(Y_{i1}-\mu_1,\ldots,Y_{iT}-\mu_T,U_i-\mu_U)^\top$.
The contribution $\psi_{it}(\theta)$ of visit $t$ keeps the entry $Y_{it}-\mu_t$ and sets the others to zero, and the non-visit contribution $\psi_i^{\mathrm{nv}}(\theta)$ keeps the last entry $U_i-\mu_U$, which uses every subject's $U_i$ without observation weighting.
Because $\psi_i^{\mathrm{nv}}$ enters the three reference equations identically, the coordinate of $\widehat\Delta_\ell$ for $\mu_U$ is exactly zero, and $\Sigma_{\Delta\Delta,\ell}$ is singular (Remark~\ref{supp-rem:singular-augmentation}).

\subsection{Comparison of the filtered and missing-exact reference contrasts}
\label{supp-sec:supp-augmentation-remarks}
Under single-visit additivity and MCAR with a constant, known observation probability, VA-PPI-F and VA-PPI-M are first-order equivalent, as stated in Section~\ref{sec:variance}; under MAR, neither dominates in general, as an example with a single visit shows. The two contrasts can also be used jointly.

\paragraph{Equivalence under MCAR with singleton visit sets.}
\label{supp-proof:mcar-equivalence}
\begin{proof}
Under single-visit additivity, $\mathcal R=\{(0)\}$ and $K=1$, and we drop the index $\br=(0)$ and write $\gamma_0=\gamma_{(0),0}$. With known $p_{it}=p$, the nuisance-estimation term in \eqref{supp-eq:supp-contrast-if} is omitted and $D_{i,\ell}=\sum_{t\in\mathcal T_*}u_{\ell,it}\widetilde\psi_{it}(\gamma_0)$, where
\[
u_{\mathrm F,it}=\frac{R_{it}}{p}-1,
\qquad
u_{\mathrm M,it}=\frac{R_{it}}{p}-\frac{1-R_{it}}{1-p}
=\frac{R_{it}-p}{p(1-p)}
=\frac{u_{\mathrm F,it}}{1-p}.
\]
Hence $\varphi_{i,\Delta_{\mathrm M}}=(1-p)^{-1}\varphi_{i,\Delta_{\mathrm F}}$. Rescaling a contrast by a nonzero constant rescales $W_\ell^\star$ inversely, so $W_{\mathrm M}^\star\varphi_{i,\Delta_{\mathrm M}}=W_{\mathrm F}^\star\varphi_{i,\Delta_{\mathrm F}}$, and the two optimally augmented estimators have the same influence function and asymptotic covariance. With fitted probabilities, the nuisance-estimation terms differ and the equivalence need not hold.
\end{proof}

\paragraph{No uniform ordering under MAR.}
\label{supp-rem:no-ordering}
When the observation probabilities vary, neither contrast dominates. We give an example with a single partially observed visit. Consider the mean $\theta_0=\EE(Y_i)$ with $\psi_i(\theta)=Y_i-\theta$, and known observation probabilities depending on a covariate $X_i\in\{1,2\}$, with $\Prb(X_i=k)=1/2$ and $p_i=p_k\in(0,1)$. Let $Y_i\mid X_i\sim N(0,\sigma^2)$, so $\theta_0=0$, and let $\widetilde Y_i=Y_i$ if $X_i=2$ and $\widetilde Y_i=\epsilon_i\sim N(0,\tau^2)$, independent of $(Y_i,R_i)$, if $X_i=1$; thus $\gamma_0=0$ and the predictions are informative only in stratum $2$. Here $\mathcal A_\theta=\mathcal A_\gamma=-1$, $\varphi_{i,\theta}=R_iY_i/p_i$, and, by \eqref{supp-eq:supp-contrast-if}, $\varphi_{i,\Delta_\ell}=u_{\ell,i}\widetilde Y_i$ with $u_{\ell,i}$ as in the proof of the MCAR equivalence above, with $p_i$ in place of $p$. Conditioning on $(X_i,Y_i,\widetilde Y_i)$ gives
\[
\begin{aligned}
\Sigma_{\theta\Delta,\mathrm F}&=\EE\Big\{\frac{1-p_i}{p_i}Y_i\widetilde Y_i\Big\},&
\Sigma_{\Delta\Delta,\mathrm F}&=\EE\Big\{\frac{1-p_i}{p_i}\widetilde Y_i^2\Big\},\\
\Sigma_{\theta\Delta,\mathrm M}&=\EE\Big\{\frac{Y_i\widetilde Y_i}{p_i}\Big\},&
\Sigma_{\Delta\Delta,\mathrm M}&=\EE\Big\{\frac{\widetilde Y_i^2}{p_i(1-p_i)}\Big\}.
\end{aligned}
\]
By Corollary~\ref{cor:optimalW}, the variance reduction relative to WOV is $G_\ell=\Sigma_{\theta\Delta,\ell}^2/\Sigma_{\Delta\Delta,\ell}$, and a direct calculation gives
\[
\frac{G_{\mathrm F}}{G_{\mathrm M}}
=\frac{\tau^2(1-p_2)^2/\{p_1(1-p_1)\}+\sigma^2(1-p_2)/p_2}{\tau^2(1-p_1)/p_1+\sigma^2(1-p_2)/p_2}.
\]
Hence VA-PPI-F is more efficient if $p_2<p_1$ and VA-PPI-M if $p_2>p_1$; that is, VA-PPI-M is preferred when the predictions are informative where outcomes are more often observed. The two coincide when $p_1=p_2$, in agreement with the MCAR equivalence above.

\paragraph{Joint use of the two contrasts.}
\label{supp-rem:joint-contrasts}
The filtered and missing-exact reference contrasts may also be stacked and assigned a joint optimal augmentation matrix. Because this class contains either contrast alone, its optimal asymptotic covariance is no greater than that of either VA-PPI-F or VA-PPI-M. We report the two versions separately to avoid estimating a larger, possibly ill-conditioned contrast covariance.

\subsection{Extension to structurally missing visits}
\label{supp-sec:supp-structurally-missing}

The preceding results take $\mathcal T_0=\varnothing$. Here $\mathcal T=\mathcal T_*\cup\mathcal T_1\cup\mathcal T_0$ is a disjoint partition with $R_{it}=p_{it}=0$ almost surely for $t\in\mathcal T_0$, and Assumption~\ref{def:seq_mar} holds on $\mathcal T_*\cup\mathcal T_1$. The full-data estimating function and the target $\theta_0$ still include all visit sets, but a visit set that contains a structurally missing visit is never observed. The WOV function \eqref{eq:wov} therefore omits its contribution, and no probability on $\mathcal T_0$ is estimated or inverted. Write
\[
c(\theta)=\EE\Big\{\sum_{j:\,\mathcal I_j\cap\mathcal T_0\neq\varnothing}\psi_{ij}(\theta)\Big\}
\]
for the expected omitted contribution.

\paragraph{WOV target and consistency.}
\label{supp-sec:supp-t0-wov}

\begin{proposition}[WOV with structurally missing visits]
\label{supp-prop:supp-t0-wov-consistency}
Under the conditions of Proposition~\ref{prop:wov} for the visit sets contained in $\mathcal T_*\cup\mathcal T_1$,
\begin{equation}
\EE\{\Psi_i^{\mathrm{WOV}}(\theta,\alpha_0)\}
=\EE\{\Psi_i(\theta)\}-c(\theta).
\label{supp-eq:supp-t0-target-recovery}
\end{equation}
If, in addition,
\begin{equation}
c(\theta_0)=0,
\label{supp-eq:supp-wov-omitted-centering}
\end{equation}
$\theta_0$ is the identified root of the WOV population equation, and $\Psi_i^{\mathrm{WOV}}$ satisfies conditions~\ref{supp-cond:nuis-consistency}--\ref{supp-cond:nuis-continuity} of Lemma~\ref{supp-lem:z-estimation-nuisance} with $\eta=\alpha$, then $\widehat\theta_{\WOV}\xrightarrow{p}\theta_0$.
\end{proposition}
\begin{proof}
As in the proof of Proposition~\ref{prop:wov}, Lemma~\ref{lem:ipw} applied to each visit set contained in $\mathcal T_*\cup\mathcal T_1$ and visit-set additivity \eqref{eq:visit-additivity} give \eqref{supp-eq:supp-t0-target-recovery}. By \eqref{supp-eq:supp-wov-omitted-centering}, its right side vanishes at $\theta_0$, and Lemma~\ref{supp-lem:z-estimation-nuisance}(a) gives consistency.
\end{proof}

Condition~\eqref{supp-eq:supp-wov-omitted-centering} holds when every visit-set contribution has mean zero at $\theta_0$, as under a correctly specified marginal mean model. It can fail under misspecification; for example, the slope of a linear time trend fitted to a nonlinear mean trajectory depends on which visits are used.

Condition~\eqref{supp-eq:supp-wov-omitted-centering} makes $\theta_0$ a root of the WOV population equation, but not necessarily the unique one. For example, in the joint-means example of Section~\ref{supp-sec:supp-examples}, no WOV term involves $\mu_{t_0}$ for $t_0\in\mathcal T_0$, so every value of $\mu_{t_0}$ solves the equation; predictions cannot recover $\mu_{t_0}$, because its prediction terms cancel from the contrasts. The consistency in Proposition~\ref{supp-prop:supp-t0-wov-consistency} and the asymptotics in Proposition~\ref{supp-prop:supp-t0-vappi} therefore additionally assume that $\theta_0$ is the identified root of the WOV population equation.

\paragraph{Prediction-based reference equations.}
\label{supp-sec:supp-t0-references}
Predictions remain available at every visit, including $\mathcal T_0$. For a visit set that contains a structurally missing visit, no pattern can be used, so we set $\mathcal R_j=\varnothing$. Under every masking rule, its fully predicted contribution $\widetilde\psi_{ij}(\gamma)$ then enters all three reference functions \eqref{eq:set-references} without weighting, like the other visit sets with inadmissible $\mathfrak r_j$, and the reference functions keep the form \eqref{eq:set-references}.

\begin{proposition}[Centered contrasts with structurally missing visits]
\label{supp-prop:supp-t0-centered-contrasts}
Suppose the conditions of Lemma~\ref{lem:centered-contrasts} hold for the masked contributions of the visit sets contained in $\mathcal T_*\cup\mathcal T_1$, and the contributions $\widetilde\psi_{ij}$ of the visit sets that contain a structurally missing visit and the non-visit contribution are integrable. Then, for each $\mathfrak r\in\mathfrak M$, the three reference population estimating functions coincide for every $\gamma$, and the conclusions of Lemma~\ref{lem:centered-contrasts} hold.
\end{proposition}
\begin{proof}
The unweighted terms, including those of the visit sets that contain a structurally missing visit, are common to the three functions and cancel from their differences, which are again \eqref{supp-eq:supp-score-contrast-full}--\eqref{supp-eq:supp-score-contrast-missing}. The proof of Lemma~\ref{lem:centered-contrasts} then applies unchanged.
\end{proof}
Unlike \eqref{supp-eq:supp-wov-omitted-centering} for WOV, no condition on the means of the prediction terms of the visit sets that contain $\mathcal T_0$ is needed, because these terms cancel from the contrasts. They cancel only because they enter all three references identically, so they must be included in all three or omitted from all three.

\paragraph{Asymptotics.}
\label{supp-sec:supp-t0-inference}

\begin{proposition}[VA-PPI with structurally missing visits]
\label{supp-prop:supp-t0-vappi}
Suppose the conditions of Propositions~\ref{supp-prop:supp-t0-wov-consistency} and~\ref{supp-prop:supp-t0-centered-contrasts} hold, and the conditions of Theorem~\ref{thm:vappi} hold for the extended system. Then, for $\ell\in\{\mathrm F,\mathrm M\}$, $\widehat\theta_{\mathrm{VA\mbox{-}PPI},\ell}\xrightarrow{p}\theta_0$ and $\sqrt n(\widehat\theta_{\mathrm{VA\mbox{-}PPI},\ell}-\theta_0)\rightsquigarrow N_d\{0,\Sigma_\ell(W_\ell)\}$, with $\Sigma_\ell(W)$ as in \eqref{supp-eq:var-general}, where two Jacobians change: the WOV Jacobian is $\mathcal A_\theta=A_{\mathrm{full}}-\partial_\theta c(\theta_0)$, the derivative of \eqref{supp-eq:supp-t0-target-recovery} at $\theta_0$, and the reference Jacobian $\mathcal A_{\gamma_{\mathfrak r}}$ is the derivative of the filtered-reference population function at $\gamma_{\mathfrak r,0}$, which includes the prediction terms of the visit sets that contain $\mathcal T_0$. Corollary~\ref{cor:optimalW} holds as stated.
\end{proposition}
\begin{proof}
Propositions~\ref{supp-prop:supp-t0-wov-consistency} and~\ref{supp-prop:supp-t0-centered-contrasts} give $\widehat\theta_{\WOV}\xrightarrow{p}\theta_0$ and $\widehat\Delta_\ell\xrightarrow{p}0$. The expansions \eqref{eq:if-nuisance} hold with the Jacobians above. The prediction terms of the visit sets that contain $\mathcal T_0$ cancel from $D_{i,\mathfrak r,\ell}$, so \eqref{supp-eq:supp-contrast-if} is unchanged. The proofs of Theorem~\ref{thm:vappi} and Corollary~\ref{cor:optimalW} in Section~\ref{supp-sec:supp-vappi-proof} then apply.
\end{proof}

\paragraph{DR extension.}
The correction functions \eqref{supp-eq:zetaobs}--\eqref{supp-eq:zetafull} contain no term for the visit sets that contain a structurally missing visit, and the reference functions are those above. Assume \eqref{supp-eq:supp-wov-omitted-centering} and that $\theta_0$ is the identified root of \eqref{supp-eq:supp-t0-target-recovery}. Under Condition~\ref{supp-cond:supp-dr-p}, Proposition~\ref{supp-prop:supp-t0-wov-consistency} replaces Proposition~\ref{prop:wov} and gives $\theta_{\mathrm w}^\star=\theta_0$. Under Condition~\ref{supp-cond:supp-dr-q}, the argument in the proof of Theorem~\ref{thm:dr-vappi} now gives
\[
\EE\{Q_i^{\mathrm{full}}(\zeta)\}
=\EE\{\Psi_i(\zeta)\}-c(\zeta),
\]
the right side of \eqref{supp-eq:supp-t0-target-recovery}, instead of $\EE\{\Psi_i(\zeta)\}$; its root is still $\theta_0$, so $\zeta_{\mathrm{full}}^\star=\theta_0$. For each $\mathfrak r$, the reference equations share the root $\gamma_{\mathfrak r,0}$ as before, because the prediction terms of these visit sets are common to all three. The remainder of the proof is unchanged.

\subsection{Relation to PS-PPI}
\label{supp-sec:supp-psppi}
PS-PPI \citep{chen2025} augments a WCC estimator with one contrast for each incomplete response pattern.
With the whole trajectory as the only visit set, $\mathfrak r^\circ$ either coincides with the rule of $\underline{\br}_1$ or is inadmissible, so $\mathfrak M$ consists of one rule for each pattern in $\mathcal R_1$ and $K=|\mathcal R_1|$.
Hence, when $\mathcal R_1$ is the set of incomplete patterns used by PS-PPI, VA-PPI-M with the whole trajectory is PS-PPI, as shown below. Here $J=1$, $\mathcal I_1=\mathcal T$, and $\psi_{i1}=\Psi_i$, with $\psi_i^{\mathrm{nv}}$ absorbed.

For a response pattern $\br\in\{0,1\}^T$, let $\pi_i(\br)=\prod_{t\in\mathcal T}p_{it}^{r_t}(1-p_{it})^{1-r_t}$, with each $p_{it}$ evaluated on the history whose response indicators follow $\br$; by Assumption~\ref{def:seq_mar}, $\pi_i(\br)=\Prb(\bR_i=\br\mid\bY_i,\Xb_i)$, and $\br=\mathbf 1_T$, the $T$-vector of ones, is the complete pattern. Each product below is nonzero only when $\bR_i$ equals the corresponding pattern, so
\[
w_{i1}^{\mathrm{obs}}=\prod_{t\in\mathcal T}\frac{R_{it}}{p_{it}}=\frac{\II(\bR_i=\mathbf 1_T)}{\pi_i(\mathbf 1_T)},
\qquad
w_{i1,\mathrm M}^{(\br)}=\prod_{t\in\mathcal T}\left(\frac{R_{it}}{p_{it}}\right)^{r_t}\left(\frac{1-R_{it}}{1-p_{it}}\right)^{1-r_t}=\frac{\II(\bR_i=\br)}{\pi_i(\br)},
\]
the complete-case and pattern weights of PS-PPI. Hence the WOV equation \eqref{eq:wov} is the WCC equation, and, for each $\br\in\mathcal R$, the observed and missing-exact reference equations in \eqref{eq:set-references} are
\[
\sum_{i=1}^n\frac{\II(\bR_i=\mathbf 1_T)}{\widehat\pi_i(\mathbf 1_T)}\widetilde\psi_{i1}^{(\br)}(\gamma)=0
\qquad\text{and}\qquad
\sum_{i=1}^n\frac{\II(\bR_i=\br)}{\widehat\pi_i(\br)}\widetilde\psi_{i1}^{(\br)}(\gamma)=0,
\]
the pair of equations that PS-PPI contrasts for pattern $\br$. Since every visit belongs to $\mathcal I_1$, the predictions for the visits masked under $\br$ may use every variable observed under $\br$, as in PS-PPI. Thus $\widehat\Delta_{\mathrm M}$ stacks the PS-PPI contrasts, and with the optimal $\widehat W_{\mathrm M}$ of Corollary~\ref{cor:optimalW}, VA-PPI-M is PS-PPI; its properties, including the effect of estimating $\alpha$ on every pattern weight, follow from Sections~\ref{sec:va-ppi} and \ref{sec:variance}.

\begin{remark}[Estimated working correlation]
\label{supp-rem:whole-trajectory-working-correlation}
For a GEE, $\Psi_i(\theta;\rho)$ and $\widetilde\psi_{i1}^{(\br)}(\gamma;\rho)$ depend on a working correlation matrix $R(\rho)$ through the working covariance $\Lambda_i^{1/2}R(\rho)\Lambda_i^{1/2}$, where $\Lambda_i$ is the diagonal matrix of working variances. A common $\widehat\rho$ estimated from residuals converges to some $\rho_0$, not necessarily the true correlation, and treating it as fixed adds no first-order error. For WCC, a correct marginal mean model gives $\EE\{\Psi_i(\theta_0;\rho)\}=0$ for every $\rho$, so the derivative in $\rho$ vanishes and Lemma~\ref{supp-lem:z-estimation-nuisance}(b) contributes no $\widehat\rho$ term \citep{liang1986}. For each contrast, the two reference equations use the same $\widehat\rho$ and, by \eqref{supp-eq:surrogate-recovery}, have the same population estimating function for every $\rho$, so their $\widehat\rho$ terms cancel.
\end{remark}

\section{Simulation specifications and additional results}
\label{supp-sec:supp-simulation-application}
This section first gives implementation details shared by all simulation studies, then the specifications of Simulations~I and~II, with additional results for Simulation~I, and finally an additional simulation on the DR extension under misspecified observation models.

\subsection{Common setup}
\label{supp-sec:supp-simulation-designs}
All studies use $1{,}000$ Monte Carlo replications and report the average 95\% interval width, empirical coverage, and relative bias defined in Section~\ref{sec:simulations}, with the oracle full-data analysis, which uses the outcomes before masking, as a benchmark. Observation probabilities are estimated by visit-specific logistic regressions fitted by maximum likelihood to all subjects. They are correctly specified except in the DR simulation (Section~\ref{supp-sec:supp-dr-simulation}), where misspecification is introduced deliberately. Analytic intervals include the nuisance-estimation term for the observation-model coefficients.

\paragraph{Predictions.}
In Simulations~I and~II, rather than training prediction models, we generate predictions by adding random noise to the full outcomes, together with a systematic covariate-dependent bias in some scenarios of Simulation~I. This controls prediction quality directly, so that performance can be compared across known levels of prediction error and bias. The prediction errors are generated independently of the outcomes, the covariates, and the random variables that generate the response indicators. Conditioning additionally on the prediction-error vector $\boldsymbol e_i$ therefore leaves $\EE(R_{it}\mid \mathcal F_{it},\boldsymbol e_i)=p_{it}$ unchanged, and the argument in the proof of Lemma~\ref{lem:ipw} shows that the weights preserve the expectations of the prediction contributions, including those with covariate-dependent shifts. Hence these predictions satisfy Assumption~\ref{assump:prediction-inputs}, although they are not available in practice. In the DR simulation, the predictions are instead adjusted using conditional means fitted to an independent external cohort, as described in Section~\ref{supp-sec:supp-dr-simulation-estimators}.

\paragraph{Variance estimation.}
Each method combines several estimators, each solving its own estimating equation: a base estimator (WOV or the corrected DR base estimator) and the prediction-based reference estimators. Their influence functions are estimated by plug-in, as in \eqref{supp-eq:sample-component-if}, including the nuisance-estimation term for $\widehat\alpha$. Augmentation matrices and final covariances use uncentered cross-products, as in \eqref{supp-eq:empirical-covariances}--\eqref{supp-eq:estimated-variance-ci}, information and contrast cross-product matrices are inverted by Moore--Penrose inverses, and intervals use $z_{0.975}$.

The simulations differ only in their small-sample corrections. In Simulation~I and the DR simulation, whose estimating equations are Gaussian, the Mancl--DeRouen correction \citep{mancl2001} is applied to the residuals of each estimator before they are combined. For a given estimator, let $\mathbb D_i$ be the design matrix of its contributing visits, $V_i$ its working covariance, equal to the identity under working independence, $\Omega_i$ its diagonal observation-weight matrix, and $r_i$ its residual vector. The corrected score is
\begin{align*}
M&=\frac1n\sum_i\mathbb D_i^{\top}V_i^{-1}\Omega_i\mathbb D_i,\\
H_i&=\mathbb D_i(nM)^+\mathbb D_i^{\top}V_i^{-1}\Omega_i,\\
U_i^{\mathrm{MD}}&=\mathbb D_i^{\top}V_i^{-1}\Omega_i(I-H_i)^{-1}r_i.
\end{align*}
The estimated influence function of the estimator is $M^+\{U_i^{\mathrm{MD}}+\widehat{\mathcal B}\widehat\varphi_{i,\alpha}\}$, where $\widehat{\mathcal B}$ is computed from the uncorrected residuals and the observation-model estimating contributions are not corrected. The final covariance is $n^{-2}\sum_i\widehat\varphi_i\widehat\varphi_i^{\top}$, without a degrees-of-freedom multiplier. In Simulation~II, whose estimating equation is not Gaussian, no Mancl--DeRouen correction is applied, and the final covariance is multiplied by $n/(n-d)$ with $d=3$.

\paragraph{Multiple imputation.}
\label{supp-sec:supp-mi}
Simulations~I and~II include two MI comparators: MICE with predictive mean matching (PMM) and a correctly specified model-based MI. Both use $M_{\mathrm{MI}}=20$ imputations and ignore the predictions, so their results are shared across prediction scenarios with the same outcome and missingness distributions. MICE with PMM imputes in wide format with five chained-equation iterations. Each visit outcome is imputed from the other visit outcomes, the fully observed covariates, and the realized response pattern; because the pattern includes the missingness status of the outcome being imputed, some pattern levels have no observed outcomes in that conditional model and are dropped. The correctly specified MI draws the missing outcomes from their posterior predictive distribution under the outcome model of the simulation; because each imputation uses a different posterior draw, the completed datasets reflect uncertainty in both the missing outcomes and the model parameters. Each completed dataset is analyzed by the full-data procedure of the corresponding simulation. With $\widehat\theta^{(m)}$ and $\widehat V^{(m)}$ the estimate and covariance from imputation $m$, Rubin's rules give
\[
\overline\theta_{\mathrm{MI}}=\frac{1}{M_{\mathrm{MI}}}\sum_{m=1}^{M_{\mathrm{MI}}}\widehat\theta^{(m)},\qquad
\widehat V_{\mathrm{MI}}=\frac{1}{M_{\mathrm{MI}}}\sum_{m=1}^{M_{\mathrm{MI}}}\widehat V^{(m)}+
\frac{1+M_{\mathrm{MI}}^{-1}}{M_{\mathrm{MI}}-1}\sum_{m=1}^{M_{\mathrm{MI}}}(\widehat\theta^{(m)}-\overline\theta_{\mathrm{MI}})(\widehat\theta^{(m)}-\overline\theta_{\mathrm{MI}})^{\top}.
\]
In Simulation~I, the $95\%$ MI intervals use the $t$ reference distribution of \citet{rubin1987multiple}: for coefficient $k$, $\overline\theta_{\mathrm{MI},k}\pm t_{\nu_k,0.975}\{(\widehat V_{\mathrm{MI}})_{kk}\}^{1/2}$ with $\nu_k=(M_{\mathrm{MI}}-1)/\lambda_k^2$ and $\lambda_k=(1+M_{\mathrm{MI}}^{-1})B_{kk}/(\widehat V_{\mathrm{MI}})_{kk}$, where $B$ is the between-imputation covariance and the complete-data degrees of freedom are taken as infinite. In Simulation~II, MI intervals use $z_{0.975}$.
The covariates, imputation models, priors, and samplers of each simulation are given in Sections~\ref{supp-sec:supp-simulation1} and~\ref{supp-sec:supp-simulation2}.

\subsection{Simulation I}
\label{supp-sec:supp-simulation1}
\paragraph{Design.}
The outcomes are generated as in Section~\ref{sec:sim1}. With $d_{it}=(1,t,X_{it}^{(1)},X_{it}^{(2)})^\top$, we write the outcome model as
\begin{equation}
Y_{it}=d_{it}^\top\theta_0
+b_i+\varepsilon_{it},
\label{supp-eq:supp-sim1-dgp}
\end{equation}
with $\theta_0=(0.5,0.4,1,-0.7)^\top$, and with $b_i$ and $\boldsymbol\varepsilon_i$ as specified there. The marginal mean is $\mu_{it}(\theta)=d_{it}^\top\theta$, which WOV and VA-PPI fit by the working-independence GEE of Section~\ref{sec:examples}.

Missingness is generated sequentially from the observed history. Let $\bar X_{it}^{(k)}=t^{-1}\sum_{s=1}^tX_{is}^{(k)}$ be the running mean of covariate $k$, and let $L_{it}=\II\{\sum_{s<t}R_{is}>0\}$ indicate whether any earlier outcome is observed. Write $Y_{it}^{\mathrm{last}}$ for the most recent outcome observed strictly before visit $t$, set to zero when $L_{it}=0$. The observation model is
\begin{align}
\operatorname{logit}(p_{it})={}&\alpha_t^{\mathrm{int}}+0.20X_{it}^{(1)}+0.15X_{it}^{(2)}
+0.05\bar X_{it}^{(1)}+0.05\bar X_{it}^{(2)}\nonumber\\
&+L_{it}\{-0.12+0.20Y_{it}^{\mathrm{last}}
+0.06X_{it}^{(1)}-0.04X_{it}^{(2)}\},
\label{supp-eq:supp-sim1-missing}
\end{align}
with visit-specific intercepts \((\alpha_1^{\mathrm{int}},\ldots,\alpha_5^{\mathrm{int}})=(1.30,0.50,0.10,-0.40,-0.80)\).

We consider two prediction-error scenarios while holding the outcome and missingness models fixed. In the random-noise scenario, the prediction is
\[
\widetilde Y_{it}=Y_{it}+e_{it}^{\mathrm{pred}},
\qquad e_{it}^{\mathrm{pred}}\sim N(0,\sigma_{\mathrm{pred}}^2),
\]
with independent prediction noise and $\sigma_{\mathrm{pred}}\in\{0,0.2,0.5,1,2,3,4,5\}$. In the conditional-bias scenario, the prediction-noise standard deviation is fixed at $0.5$ and
\[
\widetilde Y_{it}
=Y_{it}+\lambda\{2\II(X_{it}^{(1)}>0)-1\}+e_{it}^{\mathrm{pred}},
\qquad e_{it}^{\mathrm{pred}}\sim N(0,0.5^2),
\]
with independent prediction noise and $\lambda\in\{0,0.1,0.2,0.5,1,1.5,2,3,4,5\}$. For $\lambda>0$, the prediction overestimates the outcome by $\lambda$ when $X_{it}^{(1)}>0$ and underestimates it by $\lambda$ otherwise. This shift is not linear in $d_{it}$, so it changes the prediction-based target $\gamma_0$, mainly its coefficient of $X_{it}^{(1)}$, whereas $\theta_0$ is unchanged.

The same random-number stream is used across prediction scenarios.

\paragraph{Multiple imputation.}
MICE uses the full $X^{(1)}$ and $X^{(2)}$ trajectories as covariates. The correctly specified MI uses the Gaussian outcome model
\[
\bY_i\mid \mathbb D_i\sim N_T\{\mu_i,\Sigma(\nu)\},\qquad \mu_i=\mathbb D_i\beta,
\qquad \Sigma(\nu)=\sigma_{\mathrm{within}}^2 I_T+\tau_{\mathrm{between}}^2\mathbf 1_T\mathbf 1_T^{\top},
\]
where $\mathbb D_i$ has rows $d_{it}^\top$ and $\mathbf 1_T$ is the $T$-vector of ones. Let $\mathcal O_i$ and $\mathcal M_i$ denote the observed and missing visits of subject $i$. Under MAR, the missingness mechanism can be ignored, and integrating the missing outcomes out of the Gaussian model gives the observed-data likelihood
\[
\prod_{i:\,\mathcal O_i\neq\varnothing}
N\big\{\bY_{i,\mathcal O_i};\,\mu_{i,\mathcal O_i},\Sigma_{\mathcal O_i\mathcal O_i}(\nu)\big\}.
\]
The coefficients have independent $N(0,5^2)$ priors, and $\sigma_{\mathrm{within}}$ and $\tau_{\mathrm{between}}$ have $N(0,1)$ priors restricted to $(0.05,5)$. The posterior of $(\beta,\nu)$ is sampled in Stan with four chains of 500 warm-up and 500 sampling iterations each and target acceptance probability $0.95$. From the combined output, $M_{\mathrm{MI}}$ draws $(\beta^{(m)},\nu^{(m)})$ spaced across the chains are retained. For the $m$th draw, write $\mu_i^{(m)}=\mathbb D_i\beta^{(m)}$ and $\Sigma^{(m)}=\Sigma(\nu^{(m)})$; the missing outcomes of each subject are then drawn jointly from the conditional Gaussian distribution
\[
\bY_{i,\mathcal M_i}\mid\bY_{i,\mathcal O_i}
\sim N\Big\{\mu^{(m)}_{i,\mathcal M_i}+\Sigma^{(m)}_{\mathcal M_i\mathcal O_i}\big(\Sigma^{(m)}_{\mathcal O_i\mathcal O_i}\big)^{-1}\big(\bY_{i,\mathcal O_i}-\mu^{(m)}_{i,\mathcal O_i}\big),\;
\Sigma^{(m)}_{\mathcal M_i\mathcal M_i}-\Sigma^{(m)}_{\mathcal M_i\mathcal O_i}\big(\Sigma^{(m)}_{\mathcal O_i\mathcal O_i}\big)^{-1}\Sigma^{(m)}_{\mathcal O_i\mathcal M_i}\Big\}.
\]
A subject with no observed outcome contributes no likelihood term, and its whole trajectory is drawn from $N_T(\mu_i^{(m)},\Sigma^{(m)})$.
The completed datasets, like the oracle full-data benchmark, are analyzed by Gaussian GEE with exchangeable working correlation and the subject-level Mancl--DeRouen correction.

\paragraph{Whole-trajectory estimators.}
\label{supp-sec:supp-sim1-whole-trajectory}
With $T=5$ visits, the whole-trajectory decomposition has up to $2^T-1=31$ incomplete response patterns, many of them sparsely represented, so the stacked contrast $\widehat\Delta_\ell$ has dimension $4\times31=124$, whereas its base estimator, the WCC estimator, uses only the $5.5\%$ of subjects with complete trajectories. We fitted whole-trajectory VA-PPI-F and VA-PPI-M under working independence and under exchangeable working correlation, accounting for the fitted observation probabilities in the influence functions. For the exchangeable fits, the base estimator and all reference equations shared the working correlation estimated from the weighted complete cases (Remark~\ref{supp-rem:whole-trajectory-working-correlation}). All four versions returned estimates in all $1{,}000$ replications at every setting.

Across both grids and working correlations, the maximum absolute relative bias was $8.28\%$ for whole-trajectory VA-PPI-F and $5.40\%$ for VA-PPI-M. The analytic intervals fell below nominal coverage: $76.5$--$94.8\%$ on the noise grid and $70.2$--$89.7\%$ on the bias grid for VA-PPI-F, and $82.8$--$91.5\%$ and $79.7$--$90.4\%$ for VA-PPI-M. At the setting common to both grids ($\sigma_{\mathrm{pred}}=0.5$, $\lambda=0$), coverage was $84.9$--$89.7\%$ for VA-PPI-F and $85.7$--$90.4\%$ for VA-PPI-M, and the mean analytic variance was $62.2$--$71.4\%$ and $68.1$--$73.3\%$ of the Monte Carlo variance, respectively, across coefficients and working correlations.

This shortfall reflects the dimension of the contrast relative to the number of complete cases. The augmentation matrix $\widehat W_\ell$ is estimated from a $124\times124$ contrast covariance, and the same small set of complete cases enters the observed side of every contrast, so $\widehat W_\ell$ is unstable. The first-order variance treats $\widehat W_\ell$ as fixed and does not reflect this variability, which is negligible only when the number of complete cases is large relative to the contrast dimension.

\begin{figure}[p]
\centering
\includegraphics[width=\textwidth,alt={Line plots of average 95 percent confidence interval width, empirical coverage, and relative bias for the time slope and covariate effects against the magnitude of covariate-dependent prediction bias in Simulation I, comparing VA-PPI-F, VA-PPI-M, WOV, two multiple imputation methods, and the full-data oracle.}]{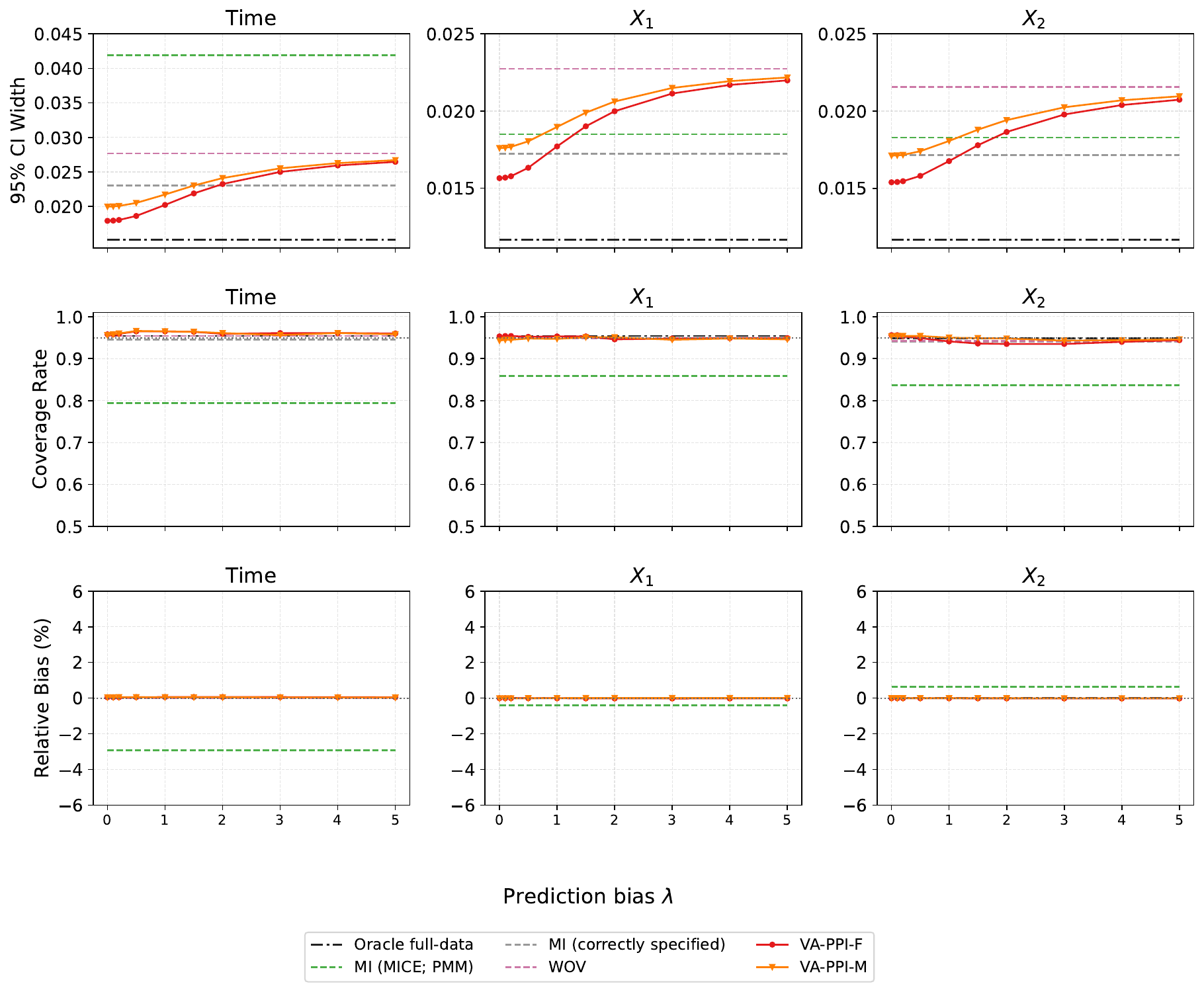}
\caption{Simulation~I results by covariate-dependent prediction bias ($\lambda$), with $\sigma_{\mathrm{pred}}=0.5$. Rows show average $95\%$ CI width, empirical coverage, and relative bias; methods that do not use predictions appear as horizontal lines.}
\label{supp-fig:va-bias}
\end{figure}

\paragraph{Conditionally biased predictions.}
\label{supp-sec:supp-sim1-bias}
Figure~\ref{supp-fig:va-bias} reports the conditional-bias scenario. Both VA-PPI estimators maintain negligible relative bias and near-nominal $95\%$ coverage across the examined values of $\lambda$. Thus, with correctly specified observation models, valid inference is maintained even when predictions do not reproduce the conditional outcome mean given the observed history. As $\lambda$ increases, the efficiency gains diminish, and the CI widths of both VA-PPI estimators become closer to those of WOV while remaining smaller throughout the examined settings.

\begin{figure}[p]
\centering
\includegraphics[width=\textwidth,alt={Line plots of average 95 percent confidence interval width, empirical coverage, and relative bias against sample size from 100 to 5000 in Simulation I, for VA-PPI-F and VA-PPI-M at two prediction-noise levels and for methods that do not use predictions.}]{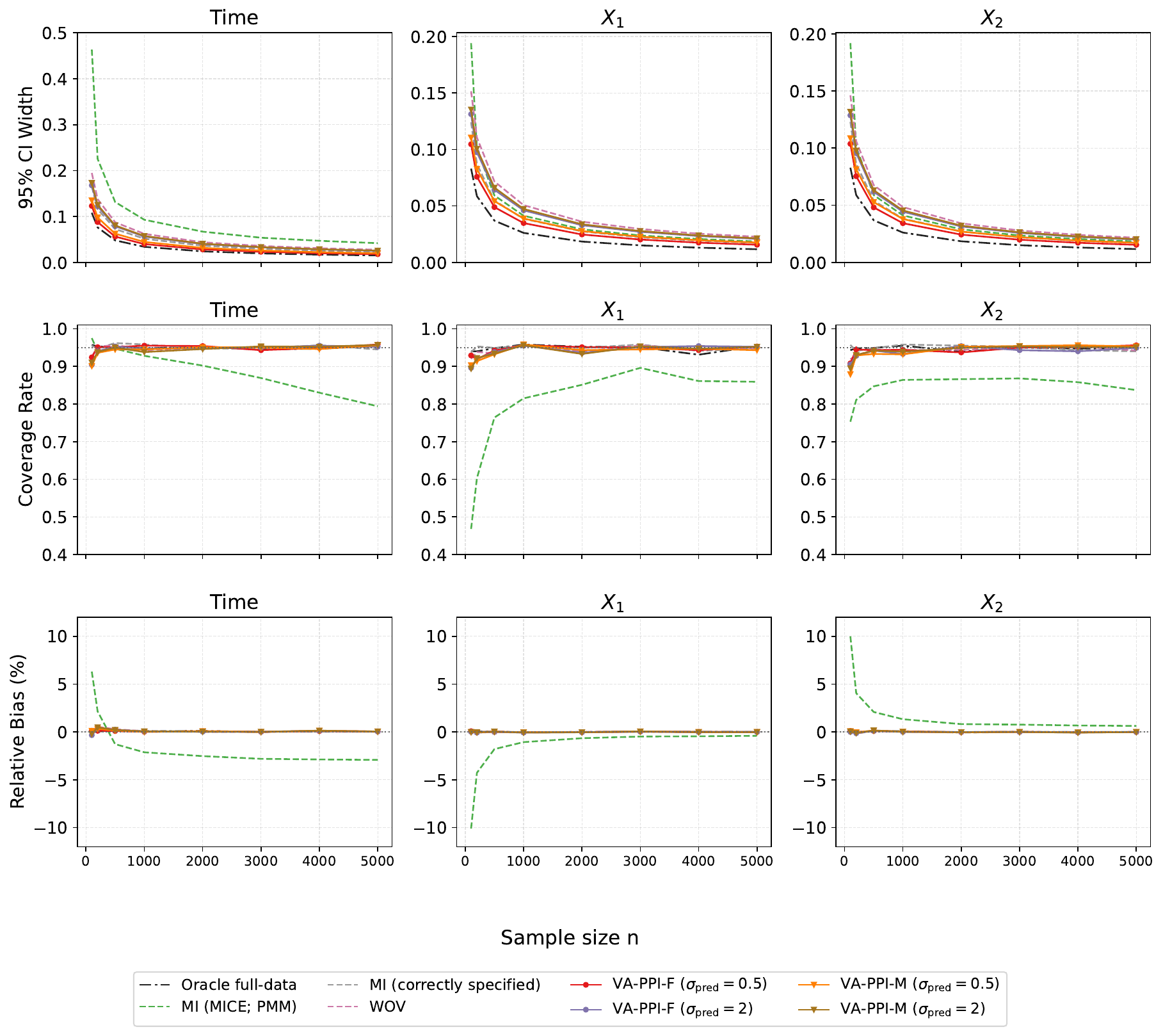}
\caption{Sample-size sensitivity in Simulation~I, with sample sizes from $100$ to $5{,}000$. Solid curves denote VA-PPI-F and VA-PPI-M with $\sigma_{\mathrm{pred}}\in\{0.5,2\}$; dashed and dash-dotted curves denote methods that do not use predictions.}
\label{supp-fig:va-n}
\end{figure}

\paragraph{Sample-size sensitivity.}
\label{supp-sec:supp-n-sensitivity}
The sample-size sensitivity analysis uses the random-noise scenario with $\sigma_{\mathrm{pred}}\in\{0.5,2\}$, $n\in\{100,200,500,1000,2000,3000,4000,5000\}$, and $1{,}000$ replications at each sample size; all other settings are as above.
Figure~\ref{supp-fig:va-n} shows that interval widths decrease at the expected $n^{-1/2}$ rate. At $n=100$, some VA-PPI intervals have appreciable undercoverage, with coverage as low as about $88\%$; WOV also falls below nominal coverage for some coefficients. From $n=500$ onward, coverage for WOV and both VA-PPI estimators is generally close to $95\%$, and the precision gains of VA-PPI persist through $n=5{,}000$. The two prediction-noise levels differ mainly in interval width; coverage approaches the nominal level at a similar rate under both.

\subsection{Simulation II}
\label{supp-sec:supp-simulation2}

\paragraph{Design.}
\label{supp-sec:supp-simulation2-design}
The design is described in Section~\ref{sec:sim2}. The baseline measurement at $t=1$ is observed by design, so $R_{i1}=p_{i1}=1$. With $\bm x_i=(1,A_i,Z_i)^\top$, the outcomes follow
\begin{equation}
Y_{it}=90-5Z_i+(t-1)\bm x_i^\top\theta_0+b_i+\varepsilon_{it},
\qquad
\theta_0=(-2,0.8,-0.5)^\top,
\qquad
b_i\sim N(0,5^2).
\label{supp-eq:sim2-dgp}
\end{equation}

The errors follow a contaminated normal model: conditional on $b_i$, they are independent across visits with
\begin{equation}
M_{it}^{\mathrm{mix}}\sim\operatorname{Bernoulli}(0.05),
\qquad
\varepsilon_{it}\mid M_{it}^{\mathrm{mix}}=g\sim N(0,\sigma_g^2),
\qquad
\sigma_1=4\sigma_0,
\label{supp-eq:sim2-contamination}
\end{equation}
so that about $5\%$ of the errors have four times the standard deviation of the others. The marginal residual variance is fixed at 16, giving $\sigma_0=3.024$ and $\sigma_1=12.095$.

At follow-up $t$, let $L_{it}$ indicate at least one earlier observed follow-up. Let $\bar Y_{i,t-1}^{\mathrm{obs},c}$ be the mean eGFR of those observed follow-ups, centered at 90 and divided by 10, with value zero when $L_{it}=0$. Define $D_{it}^{\mathrm{prev}}=R_{i,t-1}$ for $t\ge3$ and $D_{i2}^{\mathrm{prev}}=0$. Let $Y_{it}^{\mathrm{last}}$ denote the most recent observed eGFR before $t$, using the baseline value when no earlier follow-up was observed. For $t=2,\ldots,5$, we use
\begin{equation}
\operatorname{logit}(p_{it})
=\alpha_t^{\mathrm{int}}+0.20A_i+0.20Z_i
-0.15\bar Y_{i,t-1}^{\mathrm{obs},c}
+0.10L_{it}+0.25D_{it}^{\mathrm{prev}}
+\log(2)\,\mathbf{1}\{Y_{it}^{\mathrm{last}}<85\},
\label{supp-eq:sim2-missing}
\end{equation}
with $(\alpha_2^{\mathrm{int}},\ldots,\alpha_5^{\mathrm{int}})=(1.35,0.40,-0.30,-1.00)$. The threshold represents closer monitoring after a low eGFR measurement. Holding the other predictors fixed, a most recent eGFR below 85 doubles the odds of attending the next visit. The mechanism depends only on observed history and satisfies sequential MAR. We fit a separate logistic regression with these predictors at each follow-up.

The prediction is $\widetilde Y_{it}=Y_{it}+e_{it}^{\mathrm{pred}}$ with independent $e_{it}^{\mathrm{pred}}\sim N(0,\sigma_{\mathrm{pred}}^2)$. The prediction-noise grid is $\sigma_{\mathrm{pred}}\in\{0,0.2,0.5,1,2,\ldots,8\}$.

\paragraph{Robust slope estimator.}
For visits $t<s$, the within-subject pairwise slope is $S_{its}=(Y_{is}-Y_{it})/(s-t)=\bm x_i^\top\theta_0+(\varepsilon_{is}-\varepsilon_{it})/(s-t)$, in which the patient-specific level $90-5Z_i+b_i$ cancels. We estimate $\theta_0$ by a smoothed median regression of $S_{its}$ on $\bm x_i$,
\begin{equation}
\sum_{i=1}^n\Psi_i^{\mathrm{med}}(\theta)=0,
\qquad
\Psi_i^{\mathrm{med}}(\theta)
=\sum_{t<s}\bm x_i
\left[2\Phi\left\{\frac{S_{its}-\bm x_i^\top\theta}{h_{\mathrm{bw}}}\right\}-1\right],
\label{supp-eq:sim2-score}
\end{equation}
where $\Phi$ is the standard-normal distribution function and $h_{\mathrm{bw}}>0$ is a fixed bandwidth; this is the median case of the convolution-smoothed quantile regression of \citet{fernandes2021} with a Gaussian kernel. Because the errors are symmetric, $S_{its}-\bm x_i^\top\theta_0$ is symmetric about zero given $\bm x_i$, so each term has conditional mean zero at $\theta_0$ and the population root is $\theta_0$ for every $h_{\mathrm{bw}}$. We use $h_{\mathrm{bw}}=0.75$ on the annualized-eGFR scale, which is small relative to the spread of the pairwise slopes, so each term behaves nearly like a sign and an aberrant measurement changes it by a bounded amount.

\paragraph{Decompositions.}
The estimating function \eqref{supp-eq:sim2-score} is visit-set additive with the ten pairs of visits as visit sets. Under the whole trajectory, all $15$ incomplete patterns retain the baseline. For a pair containing the baseline, the patterns that mask the baseline are not in $\mathcal R_j^*$, so the corresponding rules are inadmissible there and the pair enters all three reference equations unweighted, with both outcomes predicted (Section~\ref{sec:augmentation}).
The pairwise estimators also use $\mathfrak r^\circ$, which assigns $(1,0)$ to the pairs containing the baseline and $(0,0)$ to the other pairs, so $K=4$; under the whole trajectory, $\mathfrak r^\circ$ coincides with the rule of the pattern that retains only the baseline, so $K=15$.
The variance calculation is described in Section~\ref{supp-sec:supp-simulation-designs}.

\paragraph{Multiple imputation.}
MICE uses treatment and baseline risk as covariates. For the correctly specified MI, the outcome model \eqref{supp-eq:sim2-dgp}--\eqref{supp-eq:sim2-contamination} is not Gaussian, and the conditional distribution of the missing outcomes given the observed ones is not available in closed form. Given the random intercept and the mixture indicators, however, the outcomes are Gaussian, so we use data augmentation: a Gibbs sampler alternates between drawing the model parameters given these latent variables and the observed outcomes, and drawing the latent variables given the parameters and the observed outcomes. Under each retained draw, the missing outcomes are generated from the outcome model given the sampled parameters and latent variables. For a subject with no observed outcome, the random intercept is drawn from its population distribution, and such subjects do not enter the parameter updates. The model has fixed-effect regressors $(1,Z_i,t-1,(t-1)A_i,(t-1)Z_i)$, a Gaussian random intercept, and a two-component, zero-mean Gaussian residual mixture. The regression coefficients have independent $N(0,100^2)$ priors. Each variance has prior density proportional to $v^{-3}\exp(-2/v)$, with the contamination variance constrained to exceed the ordinary residual variance, and the contamination probability is uniform on $(0,0.5)$. After 200 burn-in iterations, every tenth iteration is retained.
The completed datasets, like the oracle full-data benchmark, are analyzed by \eqref{supp-eq:sim2-score}, with the multiplier $n/(n-d)$ applied to the within-imputation covariances.

\subsection{Additional simulation: DR extension}
\label{supp-sec:supp-dr-simulation}

\subsubsection{Simulation design}
\label{supp-sec:supp-dr-simulation-design}

This study applies the DR construction of Section~\ref{supp-sec:supp-dr} to the setting of Simulation~I, which uses singleton visit sets; we write $\mathcal G_{it}$ and $q_{it}$ for $\mathcal G_{ij}$ and $q_{ij}$ with $\mathcal I_j=\{t\}$, and then asks when the additional correction can be omitted. The outcomes and covariates are generated as in \eqref{supp-eq:supp-sim1-dgp}, with $n=5{,}000$ subjects and $T=5$ visits. The estimating contribution is $\psi_{it}(\theta)=d_{it}(Y_{it}-d_{it}^\top\theta)$, with $d_{it}$ and $\theta_0$ as in Simulation~I. Predictions start from $S_{it}=Y_{it}+e_{it}^{\mathrm{pred}}$, $e_{it}^{\mathrm{pred}}\sim N(0,0.5^2)$, independent of all other variables, and are calibrated or perturbed as described in Section~\ref{supp-sec:supp-dr-simulation-estimators}.

\paragraph{Observation mechanisms.}
Let $\bar X_{it}^{(k)}=t^{-1}\sum_{s=1}^tX_{is}^{(k)}$, $L_{it}=\II\{\sum_{s<t}R_{is}>0\}$, and let $Y_{it}^{\mathrm{last}}$ be the most recent observed outcome strictly before visit $t$, set to zero when $L_{it}=0$. Define
\begin{align}
\eta_{it}^{(1)}
&=\alpha_t^{\mathrm{int}}+0.20X_{it}^{(1)}+0.15X_{it}^{(2)}
+0.05\bar X_{it}^{(1)}+0.05\bar X_{it}^{(2)},\nonumber\\
\eta_{it}^{(2)}
&=\eta_{it}^{(1)}
+L_{it}(-0.12+0.20Y_{it}^{\mathrm{last}}
+0.06X_{it}^{(1)}-0.04X_{it}^{(2)}),
\label{supp-eq:supp-dr-sim-response}
\end{align}
with $(\alpha_1^{\mathrm{int}},\ldots,\alpha_5^{\mathrm{int}})=(1.30,0.50,0.10,-0.40,-0.80)$. The primary mechanism is that of Simulation~I, $p_{it}=\operatorname{expit}(\eta_{it}^{(2)})$, under which observation depends on past observed outcomes. The second mechanism, $p_{it}=\operatorname{expit}(\eta_{it}^{(1)})$, removes this dependence, so that observation depends only on fully observed covariates. Under each mechanism, the fitted observation model is either correctly specified, using the corresponding logistic predictor, or misspecified, using an intercept-only logistic regression at each visit.

\paragraph{Conditioning histories.}
The outcome law \eqref{supp-eq:supp-sim1-dgp} can be written as
\[
Y_{it}=d_{it}^\top\theta_0+u_i+v_{it},\qquad
u_i\sim N(0,\tau_u^2),\quad v_{it}\sim N(0,\sigma_v^2),
\qquad \tau_u^2=0.50,\quad\sigma_v^2=0.75,
\]
with $u_i$ and the visit errors $v_{it}$ independent; the shared variance $0.50$ combines $\Var(b_i)=0.25$ and the shared component $0.25$ of $\boldsymbol\varepsilon_i$. Write $\bX_{i,1:t}=(\bX_{i1},\ldots,\bX_{it})$ and $R_{i,1:t-1}=(R_{i1},\ldots,R_{i,t-1})$. The two mechanisms use the conditioning histories
\[
\mathcal G_{it}^{(1)}=\sigma\{\bX_{i,1:t},R_{i,1:t-1}\},
\qquad
\mathcal G_{it}^{(2)}=\sigma\{\bX_{i,1:t},R_{i,1:t-1},(R_{is}Y_{is})_{s<t}\},
\]
under which the true and working probabilities of the corresponding mechanism are measurable. Under the primary mechanism, as in Simulation~I, $\mathcal G_{it}^{(2)}$ includes the past observed outcomes. Let $\mathcal O_{it}=\{s<t:R_{is}=1\}$ and $k_{it}=|\mathcal O_{it}|$. The past observed outcomes are informative about $u_i$, whereas $v_{it}$ is independent of $\mathcal G_{it}^{(2)}$, so
\begin{equation}
\EE(Y_{it}-d_{it}^\top\theta_0\mid\mathcal G_{it}^{(2)})
=\EE(u_i\mid\mathcal G_{it}^{(2)})
=a_{it},
\qquad
a_{it}=\frac{\tau_u^2}{\sigma_v^2+k_{it}\tau_u^2}\sum_{s\in\mathcal O_{it}}(Y_{is}-d_{is}^\top\theta_0),
\label{supp-eq:supp-dr-sim-a}
\end{equation}
with $a_{it}=0$ when $\mathcal O_{it}$ is empty, including at baseline. Here $a_{it}$ is the posterior mean of $u_i$ given the past observed residuals; under sequential MAR the response path does not depend on $u_i$ given the observed history, so it does not enter this posterior. Thus $\EE\{\psi_{it}(\theta_0)\mid\mathcal G_{it}^{(2)}\}=d_{it}a_{it}\ne0$ whenever an earlier outcome is observed, a misspecified observation model shifts the WOV root, and the additional correction is needed. Because the prediction errors are independent of all other variables, they can be included in $\mathcal F_{iu}$ (Section~\ref{supp-sec:supp-recovery}), so \eqref{supp-eq:dr-response-compatibility} applies to the prediction contributions.

Under the second mechanism, the residual $Y_{it}-d_{it}^\top\theta_0=u_i+v_{it}$ is independent of the covariates, and the response indicators $R_{i,1:t-1}$ are then functions of the covariates and of independent uniform variables only. The residual is therefore independent of $\mathcal G_{it}^{(1)}$, and
\begin{equation}
\EE(Y_{it}\mid\mathcal G_{it}^{(1)})=d_{it}^\top\theta_0,
\qquad
\EE\{\psi_{it}(\theta_0)\mid\mathcal G_{it}^{(1)}\}=0.
\label{supp-eq:supp-dr-sim-x-centering}
\end{equation} The zero-correction case of Section~\ref{supp-sec:supp-dr-zero-score} therefore applies: the correction is omitted ($q=0$), the estimators reduce to ordinary WOV and VA-PPI, and ordinary VA-PPI is itself doubly robust, being consistent if either the observation model is correct or the predictions are calibrated.

\subsubsection{Estimators}
\label{supp-sec:supp-dr-simulation-estimators}

\paragraph{External mean and covariance estimates.}
The conditional mean $d_{it}^\top\theta_0+a_{it}$, used by the correctly specified $q$ and by the calibrated predictions, depends on $\theta_0$, $\tau_u^2$, and $\sigma_v^2$. These are estimated once from an independent fully observed cohort of size $n_{\mathrm{ext}}=200{,}000$ and held fixed across target-sample replications. The external least-squares fit gives $\widehat\mu_{D,it}=d_{it}^\top\widehat\beta_D$; $\widehat\tau_u^2$ is the average within-subject cross-product of residuals at distinct visits, and $\widehat\sigma_v^2$ is the average squared residual minus $\widehat\tau_u^2$. Substituting these estimates into \eqref{supp-eq:supp-dr-sim-a} gives
\begin{equation}
\widehat a_{it}
=\frac{\widehat\tau_u^2}
{\widehat\sigma_v^2+k_{it}\widehat\tau_u^2}
\sum_{s\in\mathcal O_{it}}(Y_{is}-\widehat\mu_{D,is}),
\qquad
\widehat\mu_{H,it}=\widehat\mu_{D,it}+\widehat a_{it},
\label{supp-eq:supp-dr-sim-history-update}
\end{equation}
which equals $\EE(Y_{it}\mid\mathcal G_{it}^{(2)})$ at the population nuisance limit.

\paragraph{Conditional estimating-function model.}
When $q$ is correctly specified, it uses the conditional mean based on the observed history:
\[
\widehat q_{it}^{\mathrm C}(\mathcal G_{it}^{(2)};\zeta)
=d_{it}(\widehat\mu_{H,it}-d_{it}^\top\zeta).
\]
At the population nuisance limit, this satisfies \eqref{supp-eq:dr-target-q} for every $\zeta$. Its two roots define the additional correction in \eqref{supp-eq:dr-vappi}.

For comparison, we also omit the additional correction ($q=0$), in which case the estimators and their estimated covariances coincide with ordinary WOV and VA-PPI.

\paragraph{Prediction calibration.}
When observation depends only on fully observed information, the calibrated prediction is $\widetilde Y_{it}^{\mathrm C}=S_{it}$. When observation also depends on past observed outcomes, it is
\begin{equation}
\widetilde Y_{it}^{\mathrm C}
=\widehat\mu_{D,it}+S_{it}-\widehat\mu_{H,it}
=S_{it}-\widehat a_{it}.
\label{supp-eq:supp-dr-sim-calibration}
\end{equation}
The same calibration is used whether $q$ is correctly specified or omitted. At the population nuisance limit, $\EE(\widetilde Y_{it}^{\mathrm C}\mid\mathcal G_{it})=d_{it}^\top\theta_0$ for the corresponding history in either mechanism. Thus the linear prediction contribution satisfies \eqref{supp-eq:dr-surrogate-calibration} at $\gamma_0=\theta_0$.

Under both observation mechanisms, the uncalibrated prediction adds the same quadratic error:
\begin{equation}
\widetilde Y_{it}^{\mathrm W}
=\widetilde Y_{it}^{\mathrm C}+h_{it},
\qquad h_{it}=\frac12\left(\frac{\{X_{it}^{(1)}\}^2+\{X_{it}^{(2)}\}^2}{4}-2\right).
\label{supp-eq:supp-dr-sim-prediction-bias}
\end{equation}
Since the two covariates are independent $N(0,4)$ variables, $h_{it}\sim(\chi_2^2-2)/2$, with $\EE(h_{it})=0$ and $\Var(h_{it})=1$. This error introduces conditional prediction bias with zero marginal mean.

At the population nuisance limit,
\[
\EE(\widetilde Y_{it}^{\mathrm W}\mid\mathcal G_{it})
=d_{it}^\top\theta_0+h_{it}.
\]
Because the regression design contains no quadratic terms, no fixed $\gamma$ can represent this conditional mean as $d_{it}^\top\gamma$. Thus the conditional calibration condition fails. Nevertheless, symmetry of the covariates gives $\EE(d_{it}h_{it})=0$, so the filtered-reference population root remains $\gamma_0=\theta_0$. Thus the uncalibrated predictions fail conditional calibration without changing the filtered-reference target.

\paragraph{Simulation comparisons.}
Under the primary mechanism, each observation-model specification is combined with four settings:
\begin{center}
\begin{tabular}{@{}ll@{}}
\toprule
Additional correction & Prediction specification \\
\midrule
$q$ correctly specified & Calibrated \\
$q=0$: correction omitted & Calibrated \\
$q$ correctly specified & Uncalibrated \\
$q=0$: correction omitted & Uncalibrated \\
\bottomrule
\end{tabular}
\end{center}
Under the second mechanism, the correction is omitted throughout, and correct and intercept-only observation models are combined with calibrated and uncalibrated predictions. By Theorem~\ref{thm:dr-vappi}, all methods are consistent under correct observation probabilities. Under a misspecified observation model, the corrected base estimator requires a correctly specified $q$, and DR-VA-PPI-F/M additionally require calibrated predictions; under the second mechanism, WOV remains consistent and VA-PPI-F/M require calibrated predictions.

\paragraph{Analytic variance estimation.}
Variances follow Section~\ref{supp-sec:supp-simulation-designs} under working independence. The $q$ estimators are treated like the reference estimators, with the fitted conditional mean in place of the outcome, and the differences of their influence functions give that of the additional correction; augmentation matrices use the influence function of the corrected base estimator. When a contrast has a nonzero population limit, the first-order variance omits the estimation of the augmentation matrix, so coverage in those settings is descriptive.

\subsubsection{Results}
\label{supp-sec:supp-dr-simulation-results}

\begin{figure}[p]
\centering
\includegraphics[width=\textwidth,height=0.80\textheight,keepaspectratio,alt={Grid of panels showing relative bias, empirical coverage, and interval width of WOV, VA-PPI-F, and VA-PPI-M and their doubly robust versions when observation depends on fully observed information and past observed outcomes, across correctly specified or misspecified observation models, correctly specified or omitted conditional-mean corrections, and calibrated or uncalibrated predictions.}]{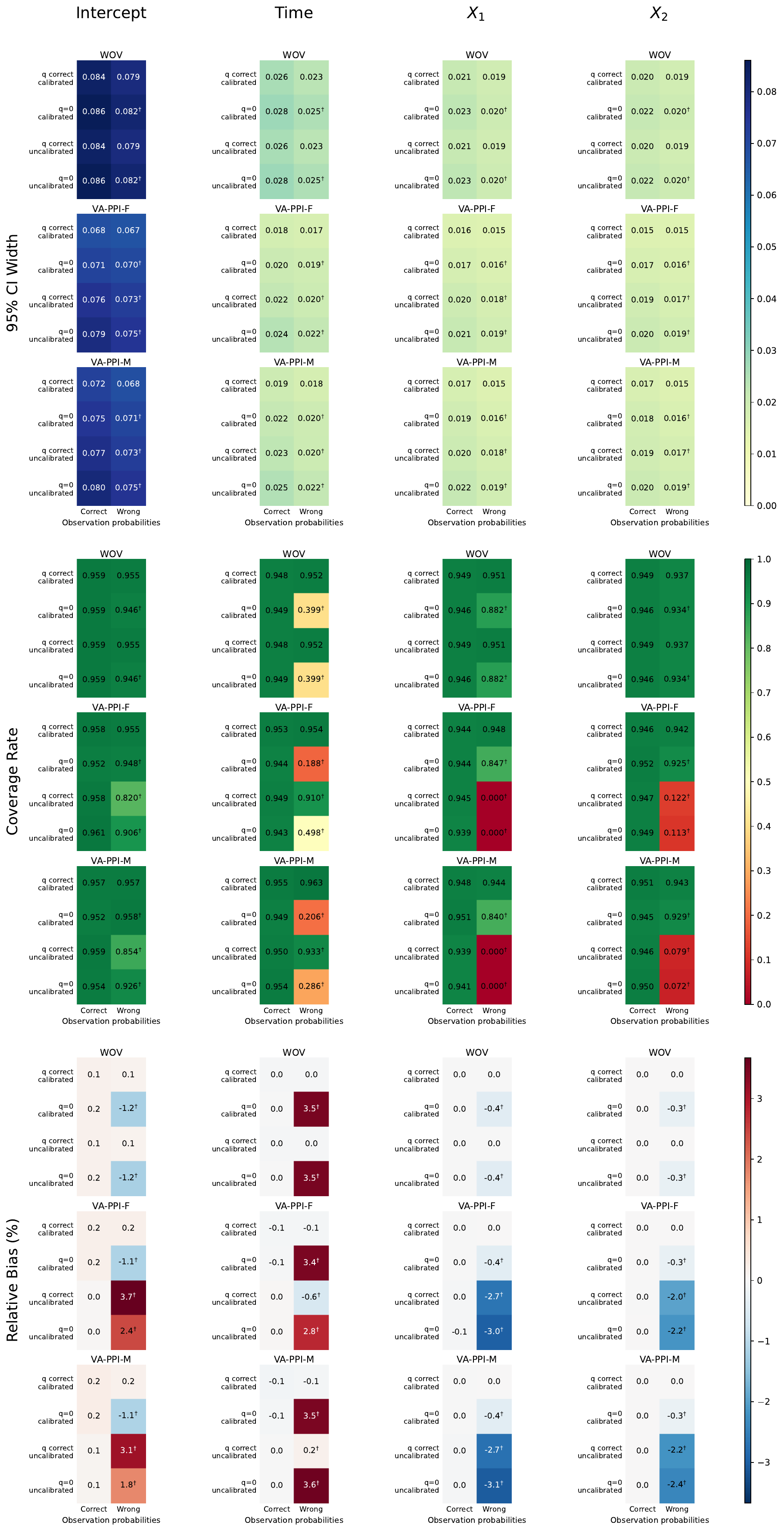}
\caption{Observation depends on fully observed information and past observed outcomes ($n=5{,}000$, $1{,}000$ replications; nominal coverage $95\%$). Columns indicate observation-model specification; rows combine correctly specified $q$ or an omitted correction ($q=0$) with calibrated or uncalibrated predictions. ``WOV'' denotes the corrected base estimator when $q$ is correctly specified and ordinary WOV when the correction is omitted; VA-PPI-F/M likewise denote DR or ordinary estimators. A dagger indicates a setting outside the stated theoretical guarantees; its analytic coverage is descriptive.}
\label{supp-fig:dr-xy-main}
\end{figure}

\begin{figure}[p]
\centering
\includegraphics[width=\textwidth,height=0.80\textheight,keepaspectratio,alt={Grid of panels showing relative bias, empirical coverage, and interval width of WOV, VA-PPI-F, and VA-PPI-M when observation depends only on fully observed information and the conditional-mean correction is omitted, across correct or misspecified observation probabilities and calibrated or uncalibrated predictions.}]{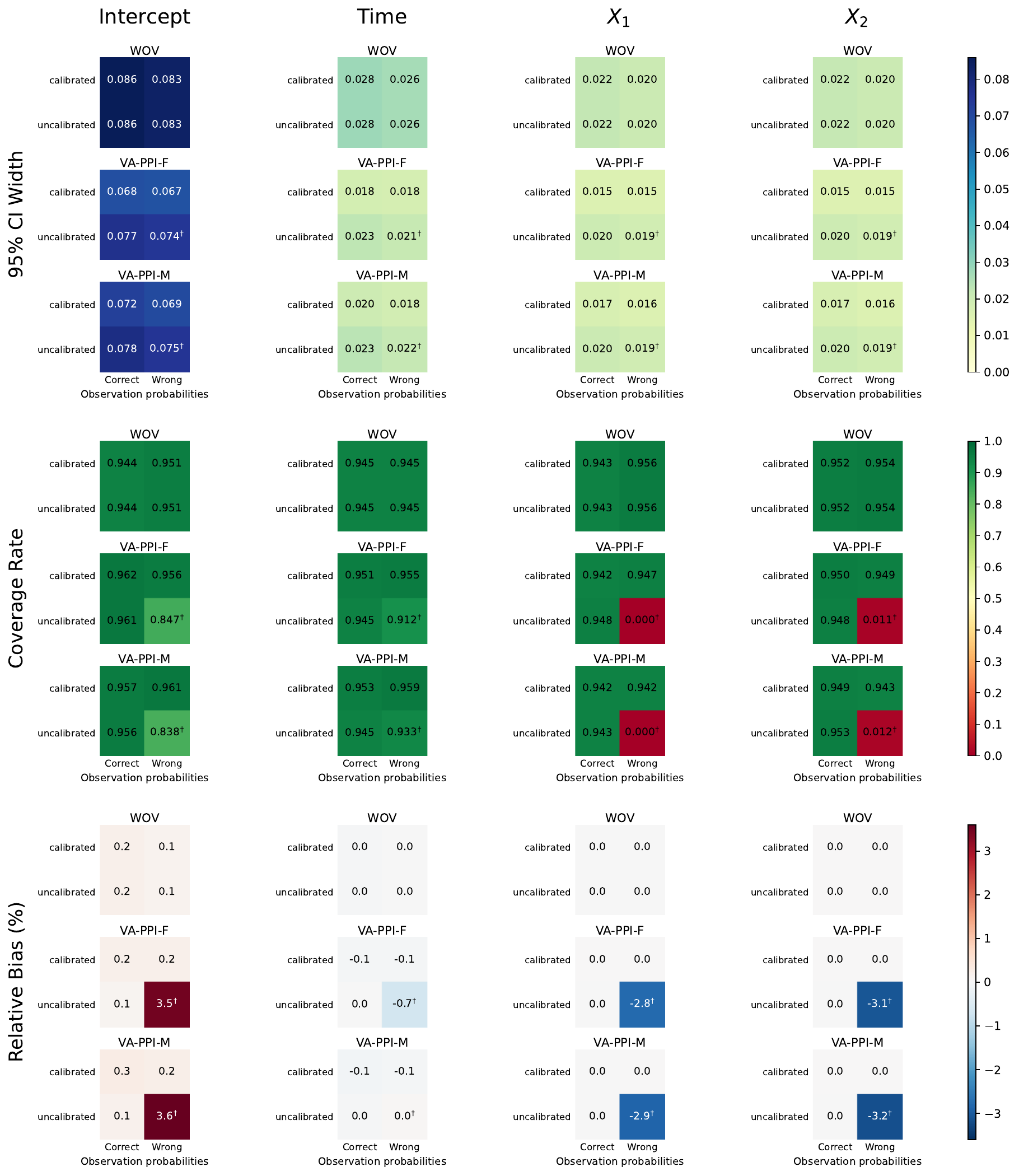}
\caption{Observation depends only on fully observed information, with the additional correction omitted ($q=0$; $n=5{,}000$, $1{,}000$ replications; nominal coverage $95\%$). Within each estimator subpanel, columns indicate correct or misspecified observation probabilities and rows indicate calibrated or uncalibrated predictions. ``WOV'' and VA-PPI-F/M denote the ordinary estimators, since the additional correction is omitted. A dagger indicates a setting outside the stated theoretical guarantees; its analytic coverage is descriptive.}
\label{supp-fig:dr-x-only-main}
\end{figure}

Figures~\ref{supp-fig:dr-xy-main} and \ref{supp-fig:dr-x-only-main} report the primary and second mechanisms, respectively. Color scales are shared within each metric in a figure, but width and bias scales differ between the two figures, so cross-figure comparisons should use the printed values.

\paragraph{Observation depends on past observed outcomes.}
Figure~\ref{supp-fig:dr-xy-main} shows that, with a correctly specified observation model, all methods have negligible relative bias and near-nominal coverage, regardless of whether $q$ is correctly specified or the predictions are calibrated.
Under the misspecified observation model, a misspecified $q$ (here $q=0$) leaves the base estimator biased, and calibrated predictions do not remove this bias: WOV and both VA-PPI estimators undercover, most visibly for the time coefficient, with coverage below $40\%$.
With a correctly specified $q$, the corrected base estimator has negligible bias and near-nominal coverage whether or not the predictions are calibrated.
Both DR-VA-PPI estimators are valid when, in addition, the predictions are calibrated, and their intervals are about $14$--$31\%$ shorter than those of the corrected base estimator.
With uncalibrated predictions, the prediction-based augmentation introduces bias in the covariate coefficients, even though the corrected base estimator remains valid.
Thus, a correctly specified $q$ protects the base estimator against observation-model misspecification, and calibrated predictions are additionally needed for the augmentation.

\paragraph{Observation depends only on covariates.}
In this setting the correction is unnecessary by \eqref{supp-eq:supp-dr-sim-x-centering}, and Figure~\ref{supp-fig:dr-x-only-main} shows that WOV has negligible relative bias and near-nominal coverage under both the correct and the intercept-only observation model.
Both VA-PPI estimators remain valid whenever the observation model is correct or the predictions are calibrated; with calibrated predictions, their intervals are about $16$--$36\%$ shorter than those of WOV.
They are biased only when the observation model is misspecified and the predictions are uncalibrated, with coverage near zero for the covariate coefficients.
Thus, when observation does not depend on past outcomes, ordinary VA-PPI is already doubly robust.

These patterns agree with the sufficient conditions in Theorem~\ref{thm:dr-vappi}. All results are conditional on the fixed external nuisance fit.

\section{Additional details for the Intern Health Study analysis}
\label{supp-sec:supp-real-data}

This section gives the data, models, and implementation details for the analysis in Section~\ref{sec:real-data}.

\subsection{Data and response patterns}
\label{supp-sec:supp-real-data-patterns}
Table~\ref{supp-tab:supp-real-data-visits} reports the response rates by visit, and Table~\ref{supp-tab:supp-real-data-patterns} the response patterns; 27 of the 32 possible patterns occur.
For the whole-trajectory VA-PPI estimators, $\mathcal R_1$ consists of the three incomplete patterns with at least 40 participants.
Participants in the other incomplete patterns enter no missing-exact reference of the whole-trajectory estimators, but they enter the filtered references when they can be masked to a retained pattern, and they contribute to the single-visit estimators.

\begin{table}[ht]
\centering
\caption{Intern Health Study: scheduled and observed PHQ-9 measurements by visit.}
\label{supp-tab:supp-real-data-visits}
\begin{tabular}{@{}lrrr@{}}
\toprule
Visit & Scheduled & Observed & Response rate (\%)\\
\midrule
BL & 910 & 806 & 88.6\\
Q1 & 910 & 602 & 66.2\\
Q2 & 910 & 485 & 53.3\\
Q3 & 910 & 460 & 50.5\\
Q4 & 910 & 396 & 43.5\\
\midrule
Total & 4{,}550 & 2{,}749 & 60.4\\
\bottomrule
\end{tabular}
\end{table}

\begin{table}[ht]
\centering
\caption{Intern Health Study: response patterns in BL--Q4 order. Patterns marked with an asterisk are used by the whole-trajectory VA-PPI estimators.}
\label{supp-tab:supp-real-data-patterns}
\begin{tabular}{@{}lrr@{}}
\toprule
Pattern & Participants & Proportion (\%)\\
\midrule
$11111$ (complete) & 290 & 31.9\\
$10000^{*}$ & 241 & 26.5\\
$11000^{*}$ & 81 & 8.9\\
$11110^{*}$ & 60 & 6.6\\
$00000$ (no outcome observed) & 32 & 3.5\\
Other incomplete patterns (22 patterns) & 206 & 22.6\\
\midrule
Total & 910 & 100.0\\
\bottomrule
\end{tabular}
\end{table}

\subsection{Observation model}
\label{supp-sec:supp-real-data-observation}
At each visit, the observation probability is modeled by ridge logistic regression.
The inputs are the baseline covariates of the analysis model, a baseline early-family-environment score, the observed PHQ-9 and response history, earlier survey and passive data, and current-quarter passive mood and sleep summaries.
The PHQ-9 response history consists of the number of previously observed assessments, the preceding response indicator, the most recent and mean observed scores, and the time since the last response.
The earlier survey and passive data cover work hours, medical errors, anxiety, survey-reported sleep, passive mood, and wearable sleep, together with previous-quarter stress and cannabis use; each enters with its availability and recency.
Score histories enter linearly and through hinge terms.
Numeric inputs are standardized, and missing values are set to the mean and flagged by availability indicators.
The ridge penalty is $300\|\alpha_{-0}\|_2^2/2$, with the intercept unpenalized.
The fitted observation probabilities range from 0.030 to 0.903, and none are truncated.
The largest single-visit weights are 16.1 for observed visits and 10.0 for missing visits. For the whole-trajectory estimators, the largest weight is 24.3 in the missing-exact references and 8.6 in the filtered references.

\subsection{Prediction model}
\label{supp-sec:supp-real-data-prediction}
PHQ-9 predictions for the 2024 cohort come from histogram gradient-boosting models trained on the 2021--2023 cohorts (4{,}034 subjects; 9{,}330 observed follow-up assessments).
The baseline model uses the baseline covariates and the early-family-environment score.
A single follow-up model for Q1--Q4 additionally uses the baseline PHQ-9 (observed when available and otherwise predicted), the previous-quarter PHQ-9, survey, and passive measures, and the current-quarter passive mood and sleep summaries.
Missing inputs are handled natively by the boosting models.
The single-visit estimators use predictions computed from each subject's actual observed history. For the whole-trajectory estimators, both VA-PPI-F and VA-PPI-M use predictions recomputed for each retained pattern from the history masked to that pattern; for example, a complete case masked to a pattern with both Q1 and Q2 missing does not use its observed Q1 PHQ-9 score to predict its Q2 score. A complete case therefore receives different predictions for the same visit under different patterns.
Hyperparameters are selected by five-fold cross-validation on the 2021--2023 data, with folds formed by subject (baseline model: learning rate 0.03, 250 iterations, 15 leaves, minimum leaf size 25, $\ell_2$ penalty 1; follow-up model: 0.03, 250, 7, 60, and 3).
No 2024 outcome is used for fitting or tuning; observed 2024 baseline and previous-quarter outcomes enter only as prediction inputs.
On the observed 2024 outcomes, the predictions have root mean squared error 3.25 and $R^2=0.43$, with $R^2$ between 0.26 and 0.46 across visits.

\subsection{Estimators and inference}
\label{supp-sec:supp-real-data-inference}
All methods fit the marginal linear mean model of Section~\ref{sec:real-data}.
The single-visit estimators use the fitted visit probabilities and working independence.
The whole-trajectory estimators use the pattern probabilities implied by the visit-specific observation models (Section~\ref{supp-sec:supp-psppi}) and an exchangeable working correlation, fixed at the WCC estimate $\widehat\rho=0.460$ in the base and all reference equations; its estimation adds no first-order term (Remark~\ref{supp-rem:whole-trajectory-working-correlation}).
MICE with PMM imputes each PHQ-9 outcome from the other visit outcomes, the baseline covariates, and the response indicators at the other visits.
After five burn-in cycles, the 20 completed datasets are analyzed by Gaussian GEE with exchangeable working correlation and robust covariance, and combined by Rubin's rules.
For the other methods, covariances are computed from centered subject-level influence functions.
They account for estimation of the observation model through its ridge-logistic estimating functions, whose information matrix includes the penalty Hessian divided by $n$.
Augmentation matrices use a Moore--Penrose inverse (Remark~\ref{supp-rem:singular-augmentation}).

\subsection{Coefficient estimates and subgroup shifts}
\label{supp-sec:supp-real-data-results}
\begin{figure}[p]
\centering
\includegraphics[width=\textwidth,alt={Point estimates and 95 percent confidence intervals of all marginal mean coefficients except the intercept in the Intern Health Study analysis, for MICE with predictive mean matching and for WOV, VA-PPI-F, and VA-PPI-M under the whole trajectory and singleton visit sets.}]{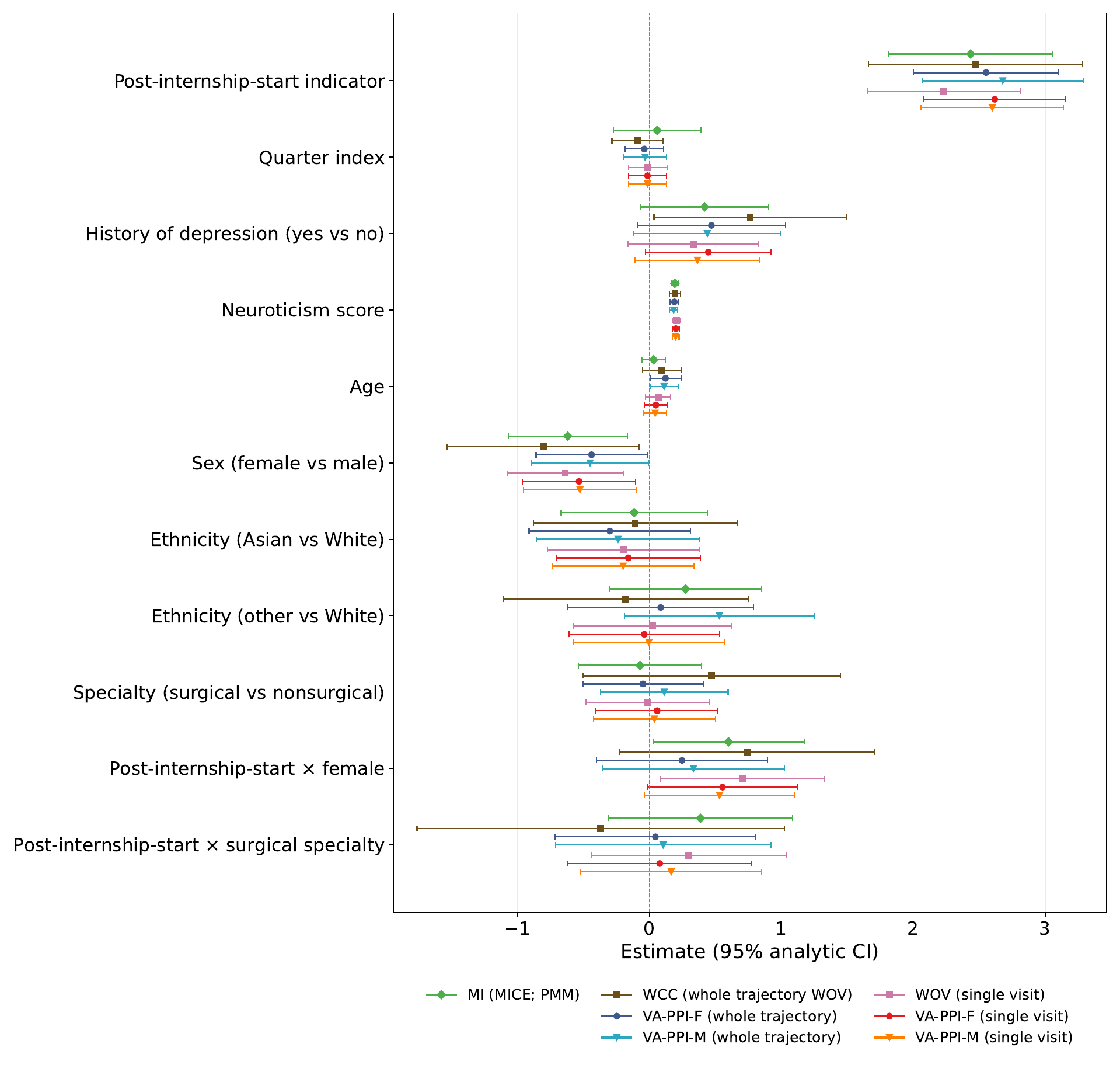}
\caption{Intern Health Study: marginal mean coefficient estimates and analytic 95\% confidence intervals, excluding the intercept, for MICE with PMM and for WOV, VA-PPI-F, and VA-PPI-M under the whole trajectory and singleton visit sets; under the whole trajectory, WOV is the WCC estimator. The post-internship-start indicator equals 0 at baseline and 1 at Q1--Q4; quarter index is coded 0--4 for BL--Q4.}
\label{supp-fig:real-data-coefficients}
\end{figure}

Table~\ref{supp-tab:supp-real-data-coef} and Figure~\ref{supp-fig:real-data-coefficients} report the coefficient estimates of the marginal mean model, from which the adjusted post-internship-start level shifts in Table~\ref{supp-tab:supp-real-data-subgroup} are formed. Female interns have lower adjusted PHQ-9 scores at baseline, by $0.4$--$0.8$ points across methods ($0.5$ under the single-visit VA-PPI estimators), and a positive post-internship-start-by-sex interaction, $0.25$--$0.74$, so their increase after internship start is larger and their mean after internship start is close to that of male interns. The interaction interval excludes zero only under single-visit WOV and MICE with PMM, and narrowly includes zero under the single-visit VA-PPI estimators, so the evidence for a sex difference in the post-internship-start level shift is modest. The quarter-index coefficient is close to zero, indicating no further linear change across Q1--Q4 beyond the post-internship-start level shift. Each additional point of baseline neuroticism is associated with about $0.2$ additional PHQ-9 points. History of depression has positive estimates, $0.3$--$0.8$ points, but is statistically significant only under WCC. Age, ethnicity, specialty, and the post-internship-start-by-specialty interaction show no significant association under the single-visit VA-PPI estimators; the age interval narrowly excludes zero under both whole-trajectory VA-PPI estimators.

The methods agree closely. For every coefficient, each VA-PPI interval contains the point estimates of all four VA-PPI estimators and, with one exception, those of all seven methods; the exception is the specialty coefficient, whose WCC estimate lies just outside the whole-trajectory VA-PPI-F interval. For the post-internship-start level shifts in Table~\ref{supp-tab:supp-real-data-subgroup}, every interval contains the point estimates of all seven methods. The methods differ mainly in precision. For the eleven non-intercept coefficients, the single-visit VA-PPI intervals are $1$--$9\%$ narrower than those of single-visit WOV, $3$--$20\%$ narrower than those of whole-trajectory VA-PPI-M, and $25$--$53\%$ narrower than those of WCC. They are also narrower than those of whole-trajectory VA-PPI-F for nine coefficients, by up to $26\%$, and at most $2\%$ wider for the sex and specialty coefficients. Relative to MICE with PMM, the reduction is about $14\%$ for the post-internship-start indicator and $56\%$ for the quarter index, and at most $7\%$ for the other coefficients.

\begin{table}[p]
\centering
\scriptsize
\setlength{\tabcolsep}{1pt}
\caption{Intern Health Study: coefficient estimates with analytic 95\% confidence intervals in parentheses. Under the whole trajectory, WOV is the WCC estimator. Post-start denotes the post-internship-start indicator, equal to 0 at BL and 1 at Q1--Q4; the quarter index is coded 0--4 for BL--Q4. Neuroticism estimates are reported to three decimals.}
\label{supp-tab:supp-real-data-coef}
\begin{tabular}{@{}lccccccc@{}}
\toprule
 & & \multicolumn{3}{c}{Whole trajectory} & \multicolumn{3}{c}{Single visit}\\
\cmidrule(lr){3-5}\cmidrule(l){6-8}
Coefficient & MICE (PMM) & WOV (WCC) & VA-PPI-F & VA-PPI-M & WOV & VA-PPI-F & VA-PPI-M\\
\midrule
Intercept & $-$2.28 & $-$4.12 & $-$4.74 & $-$4.45 & $-$3.39 & $-$2.97 & $-$2.74\\
 & ($-$4.96, 0.41) & ($-$8.52, 0.27) & ($-$8.20, $-$1.27) & ($-$7.65, $-$1.25) & ($-$6.25, $-$0.54) & ($-$5.54, $-$0.41) & ($-$5.33, $-$0.15)\\
\addlinespace[2pt]
Post-start & 2.43 & 2.47 & 2.55 & 2.68 & 2.23 & 2.62 & 2.60\\
 & (1.81, 3.06) & (1.66, 3.28) & (2.00, 3.10) & (2.07, 3.29) & (1.65, 2.81) & (2.08, 3.16) & (2.06, 3.14)\\
\addlinespace[2pt]
Quarter index & 0.06 & $-$0.09 & $-$0.04 & $-$0.03 & $-$0.01 & $-$0.01 & $-$0.01\\
 & ($-$0.27, 0.39) & ($-$0.28, 0.10) & ($-$0.18, 0.11) & ($-$0.20, 0.13) & ($-$0.16, 0.13) & ($-$0.16, 0.13) & ($-$0.16, 0.13)\\
\addlinespace[2pt]
\multicolumn{8}{@{}l}{History of depression (ref = no)}\\
\quad Yes & 0.42 & 0.77 & 0.47 & 0.44 & 0.33 & 0.45 & 0.37\\
 & ($-$0.07, 0.90) & (0.04, 1.50) & ($-$0.09, 1.03) & ($-$0.12, 1.00) & ($-$0.16, 0.83) & ($-$0.03, 0.92) & ($-$0.11, 0.84)\\
\addlinespace[2pt]
Neuroticism score & 0.194 & 0.195 & 0.191 & 0.185 & 0.207 & 0.202 & 0.200\\
 & (0.166, 0.222) & (0.153, 0.238) & (0.160, 0.222) & (0.153, 0.216) & (0.179, 0.235) & (0.175, 0.228) & (0.174, 0.226)\\
\addlinespace[2pt]
Age & 0.03 & 0.09 & 0.12 & 0.11 & 0.07 & 0.05 & 0.04\\
 & ($-$0.06, 0.12) & ($-$0.05, 0.24) & (0.01, 0.24) & (0.01, 0.22) & ($-$0.03, 0.16) & ($-$0.04, 0.14) & ($-$0.04, 0.13)\\
\addlinespace[2pt]
\multicolumn{8}{@{}l}{Sex (ref = male)}\\
\quad Female & $-$0.62 & $-$0.80 & $-$0.44 & $-$0.45 & $-$0.64 & $-$0.53 & $-$0.52\\
 & ($-$1.07, $-$0.17) & ($-$1.53, $-$0.08) & ($-$0.86, $-$0.02) & ($-$0.89, $-$0.01) & ($-$1.08, $-$0.20) & ($-$0.96, $-$0.10) & ($-$0.95, $-$0.10)\\
\addlinespace[2pt]
\multicolumn{8}{@{}l}{Ethnicity (ref = White)}\\
\quad Asian & $-$0.11 & $-$0.11 & $-$0.30 & $-$0.24 & $-$0.19 & $-$0.16 & $-$0.20\\
 & ($-$0.67, 0.44) & ($-$0.88, 0.66) & ($-$0.91, 0.31) & ($-$0.86, 0.38) & ($-$0.77, 0.38) & ($-$0.70, 0.39) & ($-$0.73, 0.34)\\
\quad Other & 0.28 & $-$0.18 & 0.09 & 0.53 & 0.03 & $-$0.04 & $-$0.00\\
 & ($-$0.30, 0.85) & ($-$1.11, 0.75) & ($-$0.62, 0.79) & ($-$0.19, 1.25) & ($-$0.57, 0.62) & ($-$0.61, 0.53) & ($-$0.58, 0.57)\\
\addlinespace[2pt]
\multicolumn{8}{@{}l}{Specialty (ref = nonsurgical)}\\
\quad Surgical & $-$0.07 & 0.47 & $-$0.05 & 0.11 & $-$0.01 & 0.06 & 0.04\\
 & ($-$0.54, 0.40) & ($-$0.50, 1.45) & ($-$0.50, 0.41) & ($-$0.37, 0.60) & ($-$0.48, 0.46) & ($-$0.40, 0.52) & ($-$0.42, 0.50)\\
\addlinespace[2pt]
\multicolumn{8}{@{}l}{Post-start $\times$}\\
\quad Female & 0.60 & 0.74 & 0.25 & 0.34 & 0.71 & 0.56 & 0.53\\
 & (0.03, 1.17) & ($-$0.23, 1.71) & ($-$0.40, 0.90) & ($-$0.35, 1.02) & (0.09, 1.33) & ($-$0.02, 1.13) & ($-$0.04, 1.10)\\
\quad Surgical & 0.39 & $-$0.37 & 0.05 & 0.11 & 0.30 & 0.08 & 0.17\\
 & ($-$0.31, 1.09) & ($-$1.76, 1.02) & ($-$0.72, 0.81) & ($-$0.71, 0.92) & ($-$0.44, 1.04) & ($-$0.62, 0.77) & ($-$0.52, 0.85)\\
\bottomrule
\end{tabular}
\end{table}

\begin{table}[p]
\centering
\caption{Intern Health Study: adjusted post-internship-start level shifts by sex and specialty, with analytic 95\% confidence intervals and their widths.}
\label{supp-tab:supp-real-data-subgroup}
\begin{tabular}{@{}llccc@{}}
\toprule
Subgroup & Method & Estimate & 95\% CI & Width\\
\midrule
Male, nonsurgical & MICE (PMM) & 2.43 & (1.81, 3.06) & 1.25\\
 & WOV (WCC), whole trajectory & 2.47 & (1.66, 3.28) & 1.62\\
 & VA-PPI-F, whole trajectory & 2.55 & (2.00, 3.10) & 1.10\\
 & VA-PPI-M, whole trajectory & 2.68 & (2.07, 3.29) & 1.22\\
 & WOV, single visit & 2.23 & (1.65, 2.81) & 1.16\\
 & VA-PPI-F, single visit & 2.62 & (2.08, 3.16) & 1.08\\
 & VA-PPI-M, single visit & 2.60 & (2.06, 3.14) & 1.08\\
\addlinespace
Male, surgical & MICE (PMM) & 2.82 & (1.88, 3.76) & 1.88\\
 & WOV (WCC), whole trajectory & 2.10 & (0.55, 3.65) & 3.10\\
 & VA-PPI-F, whole trajectory & 2.60 & (1.81, 3.39) & 1.57\\
 & VA-PPI-M, whole trajectory & 2.78 & (1.90, 3.67) & 1.77\\
 & WOV, single visit & 2.53 & (1.73, 3.34) & 1.61\\
 & VA-PPI-F, single visit & 2.70 & (1.94, 3.45) & 1.51\\
 & VA-PPI-M, single visit & 2.77 & (2.02, 3.52) & 1.50\\
\addlinespace
Female, nonsurgical & MICE (PMM) & 3.04 & (2.43, 3.64) & 1.20\\
 & WOV (WCC), whole trajectory & 3.21 & (2.41, 4.02) & 1.61\\
 & VA-PPI-F, whole trajectory & 2.80 & (2.28, 3.32) & 1.04\\
 & VA-PPI-M, whole trajectory & 3.01 & (2.43, 3.59) & 1.16\\
 & WOV, single visit & 2.94 & (2.43, 3.44) & 1.01\\
 & VA-PPI-F, single visit & 3.17 & (2.68, 3.66) & 0.98\\
 & VA-PPI-M, single visit & 3.13 & (2.64, 3.62) & 0.98\\
\addlinespace
Female, surgical & MICE (PMM) & 3.42 & (2.52, 4.33) & 1.81\\
 & WOV (WCC), whole trajectory & 2.85 & (1.55, 4.14) & 2.59\\
 & VA-PPI-F, whole trajectory & 2.85 & (2.10, 3.59) & 1.49\\
 & VA-PPI-M, whole trajectory & 3.12 & (2.33, 3.91) & 1.59\\
 & WOV, single visit & 3.24 & (2.50, 3.98) & 1.48\\
 & VA-PPI-F, single visit & 3.25 & (2.55, 3.95) & 1.40\\
 & VA-PPI-M, single visit & 3.30 & (2.61, 3.99) & 1.38\\
\bottomrule
\end{tabular}
\end{table}

\begin{thebibliography}{}

\bibitem[Abbaspourazad et~al.(2024)]{abbas2024iclr}
Abbaspourazad, S., Elachqar, O., Miller, A.~C., Emrani, S., Nallasamy, U., and
  Shapiro, I. (2024).
\newblock Large-scale training of foundation models for wearable biosignals.
\newblock In {\em ICLR}.

\bibitem[Angelopoulos et~al.(2023a)]{angelopoulos2023ppi}
Angelopoulos, A.~N., Bates, S., Fannjiang, C., Jordan, M.~I., and Zrnic, T.
  (2023a).
\newblock Prediction-powered inference.
\newblock {\em Science}, 382(6671):669--674.

\bibitem[Angelopoulos et~al.(2023b)]{angelopoulos2023ppipp}
Angelopoulos, A.~N., Duchi, J.~C., and Zrnic, T. (2023b).
\newblock {PPI}++: Efficient prediction-powered inference.
\newblock {\em arXiv preprint arXiv:2311.01453}.

\bibitem[Bae et~al.(2018)]{bae2018mobile}
Bae, S., Chung, T., Ferreira, D., Dey, A.~K., and Suffoletto, B. (2018).
\newblock Mobile phone sensors and supervised machine learning to identify
  alcohol use events in young adults: implications for just-in-time adaptive
  interventions.
\newblock {\em Addictive Behaviors}, 83:42--47.

\bibitem[Bang and Robins(2005)]{bang2005}
Bang, H. and Robins, J.~M. (2005).
\newblock Doubly robust estimation in missing data and causal inference models.
\newblock {\em Biometrics}, 61(4):962--973.

\bibitem[Chaudhuri and Guilkey(2016)]{chaudhuri2016gmm}
Chaudhuri, S. and Guilkey, D.~K. (2016).
\newblock {GMM} with multiple missing variables.
\newblock {\em Journal of Applied Econometrics}, 31(4):678--706.

\bibitem[Chen et~al.(2025)]{chen2025}
Chen, X., McCormick, T.~H., Mukherjee, B., and Wu, Z. (2025).
\newblock A unified framework for inference with general missingness patterns
  and machine learning imputation.
\newblock {\em arXiv preprint arXiv:2508.15162}.

\bibitem[Czyz et~al.(2023)]{czyz2023ecological}
Czyz, E.~K., King, C.~A., Al-Dajani, N., Zimmermann, L., Hong, V., and
  Nahum-Shani, I. (2023).
\newblock Ecological momentary assessments and passive sensing in the
  prediction of short-term suicidal ideation in young adults.
\newblock {\em JAMA Network Open}, 6(8):e2328005.

\bibitem[Fang et~al.(2022)]{fang2022}
Fang, Y., Bohnert, A. S.~B., Pereira-Lima, K., Cleary, J., Frank, E., Zhao, Z.,
  Dempsey, W., and Sen, S. (2022).
\newblock Trends in depressive symptoms and associated factors during
  residency, 2007 to 2019: A repeated annual cohort study.
\newblock {\em Annals of Internal Medicine}, 175(1):56--64.

\bibitem[Fernandes et~al.(2021)]{fernandes2021}
Fernandes, M., Guerre, E., and Horta, E. (2021).
\newblock Smoothing quantile regressions.
\newblock {\em Journal of Business \& Economic Statistics}, 39(1):338--357.

\bibitem[Garnier-Villarreal et~al.(2014)]{garnier2014two}
Garnier-Villarreal, M., Rhemtulla, M., and Little, T.~D. (2014).
\newblock Two-method planned missing designs for longitudinal research.
\newblock {\em International Journal of Behavioral Development},
  38(5):411--422.

\bibitem[Graham et~al.(2006)]{graham2006planned}
Graham, J.~W., Taylor, B.~J., Olchowski, A.~E., and Cumsille, P.~E. (2006).
\newblock Planned missing data designs in psychological research.
\newblock {\em Psychological Methods}, 11(4):323--343.

\bibitem[Gronsbell et~al.(2024)]{gronsbell2024another}
Gronsbell, J., Gao, J., McCaw, Z.~R., Shi, Y., and Cheng, D. (2024).
\newblock Another look at statistical inference with machine learning-imputed
  data.
\newblock {\em arXiv preprint arXiv:2411.19908}.

\bibitem[Hovsepian et~al.(2015)]{hovsepian2015cstress}
Hovsepian, K., al'Absi, M., Ertin, E., Kamarck, T., Nakajima, M., and Kumar, S.
  (2015).
\newblock {cStress}: {T}owards a gold standard for continuous stress assessment
  in the mobile environment.
\newblock In {\em Proceedings of the ACM International Joint Conference on
  Pervasive and Ubiquitous Computing (UbiComp 2015)}, pages 493--504.

\bibitem[Ji et~al.(2025)]{ji2025predictions}
Ji, W., Lei, L., and Zrnic, T. (2025).
\newblock Predictions as surrogates: Revisiting surrogate outcomes in the age
  of {AI}.
\newblock {\em arXiv preprint arXiv:2501.09731}.

\bibitem[Kluger et~al.(2025)]{kluger2025prediction}
Kluger, D.~M., Lu, K., Zrnic, T., Wang, S., and Bates, S. (2025).
\newblock Prediction-powered inference with imputed covariates and nonuniform
  sampling.
\newblock {\em arXiv preprint arXiv:2501.18577}.

\bibitem[Liang and Zeger(1986)]{liang1986}
Liang, K.-Y. and Zeger, S.~L. (1986).
\newblock Longitudinal data analysis using generalized linear models.
\newblock {\em Biometrika}, 73(1):13--22.

\bibitem[Lin et~al.(2004)]{lin2004}
Lin, H., Scharfstein, D.~O., and Rosenheck, R.~A. (2004).
\newblock Analysis of longitudinal data with irregular, outcome-dependent
  follow-up.
\newblock {\em Journal of the Royal Statistical Society: Series B (Statistical
  Methodology)}, 66(3):791--813.

\bibitem[Liu and Zhao(2022)]{liu2022}
Liu, M. and Zhao, Y. (2022).
\newblock Weighted generalized estimating equations and unified estimation for
  longitudinal data with nonmonotone missing data patterns.
\newblock {\em Statistics in Medicine}, 41(7):1148--1156.

\bibitem[Mancl and DeRouen(2001)]{mancl2001}
Mancl, L.~A. and DeRouen, T.~A. (2001).
\newblock A covariance estimator for {GEE} with improved small-sample
  properties.
\newblock {\em Biometrics}, 57(1):126--134.

\bibitem[Miao et~al.(2025)]{miao2023assumption}
Miao, J., Miao, X., Wu, Y., Zhao, J., and Lu, Q. (2025).
\newblock Assumption-lean and data-adaptive post-prediction inference.
\newblock {\em Journal of Machine Learning Research}, 26(179):1--31.

\bibitem[Motwani and Witten(2023)]{motwani2023valid}
Motwani, K. and Witten, D. (2023).
\newblock Revisiting inference after prediction.
\newblock {\em Journal of Machine Learning Research}, 24(394):1--18.

\bibitem[Newey and McFadden(1994)]{newey1994large}
Newey, W.~K. and McFadden, D. (1994).
\newblock Large sample estimation and hypothesis testing.
\newblock In {\em Handbook of Econometrics}, volume~4, pages 2111--2245.
  Elsevier.

\bibitem[Pepe and Anderson(1994)]{pepe1994}
Pepe, M.~S. and Anderson, G.~L. (1994).
\newblock A cautionary note on inference for marginal regression models with
  longitudinal data and general correlated response data.
\newblock {\em Communications in Statistics---Simulation and Computation},
  23(4):939--951.

\bibitem[Robins and Gill(1997)]{robins1997non}
Robins, J.~M. and Gill, R.~D. (1997).
\newblock Non-response models for the analysis of non-monotone ignorable
  missing data.
\newblock {\em Statistics in Medicine}, 16(1):39--56.

\bibitem[Robins et~al.(1994)]{robins1994estimation}
Robins, J.~M., Rotnitzky, A., and Zhao, L.~P. (1994).
\newblock Estimation of regression coefficients when some regressors are not
  always observed.
\newblock {\em Journal of the American Statistical Association},
  89(427):846--866.

\bibitem[Robins et~al.(1995)]{robins1995analysis}
Robins, J.~M., Rotnitzky, A., and Zhao, L.~P. (1995).
\newblock Analysis of semiparametric regression models for repeated outcomes in
  the presence of missing data.
\newblock {\em Journal of the American Statistical Association},
  90(429):106--121.

\bibitem[Rubin(1976)]{rubin1976inference}
Rubin, D.~B. (1976).
\newblock Inference and missing data.
\newblock {\em Biometrika}, 63(3):581--592.

\bibitem[Rubin(1987)]{rubin1987multiple}
Rubin, D.~B. (1987).
\newblock {\em Multiple {I}mputation for {N}onresponse in {S}urveys}.
\newblock Wiley Series in Probability and Mathematical Statistics. Wiley, New
  York.

\bibitem[Salerno et~al.(2026)]{salerno2026spatially}
Salerno, S., Wu, Z., and McCormick, T. (2026).
\newblock Spatially robust inference with predicted and missing at random
  labels.
\newblock {\em arXiv preprint arXiv:2603.11368}.

\bibitem[Schafer(1997)]{schafer1997}
Schafer, J.~L. (1997).
\newblock {\em Analysis of Incomplete Multivariate Data}.
\newblock Chapman \& Hall, London.

\bibitem[Sen et~al.(2010)]{sen2010}
Sen, S., Kranzler, H.~R., Krystal, J.~H., Speller, H., Chan, G., Gelernter, J.,
  and Guille, C. (2010).
\newblock A prospective cohort study investigating factors associated with
  depression during medical internship.
\newblock {\em Archives of General Psychiatry}, 67(6):557--565.

\bibitem[Sun and Tchetgen~Tchetgen(2018)]{sun2018inverse}
Sun, B. and Tchetgen~Tchetgen, E.~J. (2018).
\newblock On inverse probability weighting for nonmonotone missing at random
  data.
\newblock {\em Journal of the American Statistical Association},
  113(521):369--379.

\bibitem[Tsiatis(2006)]{tsiatis2006semiparametric}
Tsiatis, A.~A. (2006).
\newblock {\em Semiparametric Theory and Missing Data}.
\newblock Springer.

\bibitem[Van~Buuren and Groothuis-Oudshoorn(2011)]{van2011mice}
Van~Buuren, S. and Groothuis-Oudshoorn, K. (2011).
\newblock mice: Multivariate imputation by chained equations in {R}.
\newblock {\em Journal of Statistical Software}, 45:1--67.

\bibitem[{v}an~der Vaart(2000)]{van2000asymptotic}
{v}an~der Vaart, A.~W. (2000).
\newblock {\em Asymptotic Statistics}.
\newblock Cambridge University Press.

\bibitem[Wang et~al.(2020)]{wang2020methods}
Wang, S., McCormick, T.~H., and Leek, J.~T. (2020).
\newblock Methods for correcting inference based on outcomes predicted by
  machine learning.
\newblock {\em Proceedings of the National Academy of Sciences},
  117(48):30266--30275.

\bibitem[Wong et~al.(2021)]{wong2021external}
Wong, A., Otles, E., Donnelly, J.~P., Krumm, A., McCullough, J.,
  DeTroyer-Cooley, O., Pestrue, J., Phillips, M., Konye, J., Penoza, C., Ghous,
  M., and Singh, K. (2021).
\newblock External validation of a widely implemented proprietary sepsis
  prediction model in hospitalized patients.
\newblock {\em JAMA Internal Medicine}, 181(8):1065--1070.

\bibitem[Xu et~al.(2025)]{xu2025ray}
Xu, Q., Testa, L., Lei, J., and Roeder, K. (2025).
\newblock Towards efficient inference under nonmonotone missingness with
  general imputation.
\newblock {\em arXiv preprint arXiv:2509.24158}.

\bibitem[Zhao and Cand{\`e}s(2025)]{zhao2025ipi}
Zhao, S. and Cand{\`e}s, E. (2025).
\newblock Imputation-powered inference.
\newblock {\em arXiv preprint arXiv:2509.13778}.

\bibitem[Zrnic and Cand{\`e}s(2024a)]{zrnic2024active}
Zrnic, T. and Cand{\`e}s, E. (2024a).
\newblock Active statistical inference.
\newblock In {\em Proceedings of the 41st International Conference on Machine
  Learning}, volume 235 of {\em Proceedings of Machine Learning Research},
  pages 62993--63010.

\bibitem[Zrnic and Cand{\`e}s(2024b)]{zrnic2024cross}
Zrnic, T. and Cand{\`e}s, E.~J. (2024b).
\newblock Cross-prediction-powered inference.
\newblock {\em Proceedings of the National Academy of Sciences},
  121(15):e2322083121.

\end{thebibliography}
\end{document}